\documentclass[11pt,a4paper]{article}
\usepackage{mathtools,mathrsfs,booktabs,tabularx,microtype,xcolor,lmodern}
\usepackage{jheppub}
\definecolor{jhepblue}{RGB}{18,62,138}
\hypersetup{
  pdftitle={Integrable Boundary Overlaps and Bethe Norms in Spin Chains with Broken U(1) Symmetry},
  pdfauthor={Xin Qian},
  linkcolor=jhepblue,citecolor=jhepblue,urlcolor=jhepblue
}

\allowdisplaybreaks[2]

\newcommand{\eps}{\mathfrak q}
\newcommand{\tr}{\operatorname{tr}}

\newcommand{\bu}{\bar u}\newcommand{\cY}{\mathcal Y}\newcommand{\cP}{\mathcal P}
\newcommand{\FF}{\mathcal F}\newcommand{\HH}{\mathcal H}
\newcommand{\vct}[1]{\boldsymbol{#1}}
\newcommand{\x}{\vct x}
\newcommand{\y}{\vct y}
\newcommand{\Xop}{\vct{\mathsf X}}

\newcommand{\cL}{\mathcal L}

\title{\boldmath Integrable Boundary Overlaps and Bethe Norms\\
  in Spin Chains with Broken \(U(1)\) Symmetry}

\author{Xin Qian}
\affiliation{School of Physics and Shing-Tung Yau Center,\\
  Southeast University, Nanjing 210096, China}
\emailAdd{xinqian@seu.edu.cn}

\abstract{
We derive exact finite-size determinant formulas for boundary overlaps
in two integrable spin-$\tfrac12$ chains with broken $U(1)$ symmetry,
namely the anti-periodic $XXZ$ chain with twist $\sigma_x$ and the
periodic $XYZ$ chain. For both even and odd lengths, we determine the
polynomial dependence of the overlaps on the boundary parameters and
fix their overall normalization by evaluating a suitably chosen
reference matrix element. The resulting overlap formulas exhibit a
factorized structure consisting of a boundary-dependent prefactor and
a ratio of determinants. For the anti-periodic $XXZ$ chain, the
reflection symmetry of the transfer-matrix eigenvalue allows us to
decompose the Bethe norm determinant into even and odd blocks without
imposing a pairing condition on the Bethe roots. For the even periodic
$XYZ$ chain at rational anisotropy, we determine the overall scalar in
the Gaudin norm and derive the two-site overlap formula in the zero
Fourier sector for regular configurations of reflection pairs and
reflection-fixed roots. For the odd periodic $XYZ$ chain at arbitrary
anisotropy, we combine separation of variables with a $TQ$ equation to
obtain the one-site overlap weights for both spin parities of a regular
isolated doublet directly from its transfer-matrix eigenvalue. In the
regular trigonometric limit, both $XYZ$ overlap formulas reproduce
their periodic $XXZ$ counterparts.
}


\begin{document}
\setcounter{tocdepth}{3}
\maketitle

%======================================================================
\section{Introduction}\label{sec:intro}
%======================================================================

Integrable boundary states have attracted considerable attention in
recent years, owing to their applications in both condensed matter
physics and high-energy physics. In the study of quantum quenches in
integrable systems, the overlaps between the initial state and the
eigenstates of the post-quench Hamiltonian play a central role in
understanding nonequilibrium dynamics~\cite{CauxEssler,PiroliQuench}.
Together with the corresponding form factors, these overlaps provide
access to the time evolution of local observables and correlation
functions~\cite{CalabreseCardyQuench,CalabreseEsslerFagottiIsing}.
They also enter the computation of dynamical quantities such as the
Loschmidt echo.
In the context of the AdS/CFT correspondence, one-point functions in
defect conformal field theories can be expressed in terms of overlaps
between Bethe states and matrix product states~\cite{deLeeuwKristjansenZarembo,BuhlMortensen}.

A remarkable feature shared by many exact overlap formulas is their
factorized structure, consisting of a boundary-dependent prefactor and
a ratio of Gaudin-like determinants~\cite{jiang,gombor,Brockmann,PozsgayXXZ,deLeeuwTwistedYangian}.
Considerable progress has been made in understanding the algebraic
origin of this structure and its connection to boundary integrability.
In particular, the $KT$ relation introduced in~\cite{gombor}
provides a systematic approach to constructing integrable boundary
states and deriving their overlaps with Bethe states.

Recently, the construction of integrable boundary states was
generalized to $XXZ$ and $XYZ$ spin chains with periodic and twisted
boundary conditions, including chains of both even and odd
lengths~\cite{qianzhang}. The corresponding $KT$ relation imposes a
necessary selection rule on the transfer-matrix eigenvalue $\Lambda(u)$
for a nonvanishing overlap,
\begin{equation}\label{eq:intro-selection}
  \Lambda(-u)=\varepsilon\Lambda(u),
  \qquad \varepsilon=\pm1,
\end{equation}
where the sign $\varepsilon$ is determined by the boundary state.
While explicit overlap formulas were obtained for the $U(1)$-symmetric
cases, their derivation in the absence of $U(1)$ symmetry was left
open~\cite{qianzhang}.

In this work, we derive exact boundary overlaps for two integrable
spin chains with broken $U(1)$ symmetry, namely the anti-periodic
$XXZ$ chain with twist $\sigma_x$ and the periodic $XYZ$ chain.

Our derivation follows a common strategy. For a fixed eigenstate,
the product structure of the boundary state implies that the overlap
is a polynomial in the boundary parameters. We determine this
polynomial up to an overall multiplicative constant, which is
subsequently fixed by evaluating the overlap with a suitably chosen
reference state or a reference matrix element of the spectral
projector. This separates the boundary dependence from the spectral
contribution and leads to factorized overlap formulas involving
ratios of determinants.

For the anti-periodic $XXZ$ chain, we employ the off-diagonal Bethe
ansatz~\cite{odba1,qiao}. At even length, the action of the transfer
matrix on the two families of integrable boundary states yields a
homogeneous difference equation that uniquely determines the monic
boundary polynomial under a nonresonance condition. The remaining
normalization is fixed by the singlet and triplet dimer overlaps,
which we evaluate using the determinant representation of the
six-vertex partition function with a reflecting end~\cite{tsuchiya,pozsgay}.
At odd length, a similar construction gives a recurrence relation for
the boundary polynomial, with the N\'eel state serving as the reference
state. In both cases, the reflection symmetry of the transfer-matrix
eigenvalue allows the Bethe norm determinant to be decomposed into
even and odd blocks without imposing a pairing condition on the
Bethe roots.

Turning to the periodic $XYZ$ chain of even length, we consider
rational anisotropy $\eta=2P/Q$ within the generalized algebraic
Bethe ansatz~\cite{SZZ,TakhtajanFaddeev}. We first determine the
overall proportionality factor in the scalar-product formula of by evaluating a reference scalar product. We then
derive the overlap formula for general integrable two-site boundary
states in the zero Fourier sector. The dependence on the boundary
parameters is determined by the zeros of the overlap polynomial
associated with reflection pairs and reflection-fixed Bethe roots.
Through the vertex--face correspondence~\cite{BaxterSOS}, an alternating
height configuration in the solid-on-solid (SOS) model provides the
two-site reference state. The corresponding reference overlap admits
an elliptic reflecting-end determinant representation, whose reduction
to the even Gaudin block establishes the factorized overlap formula
for the regular root configurations considered here.

For the periodic $XYZ$ chain of odd length, we derive the overlap
formula at arbitrary anisotropy using separation of
variables~\cite{NiccoliTerras}. The anticommutation of the two global
spin-flip operators gives rise to a doublet structure of the
transfer-matrix spectrum. For each regular isolated doublet
satisfying the selection rules, we reconstruct the boundary polynomial
from a $TQ$ equation and determine the normalization for both spin
parities from a single matrix element of the spectral projector
between boundary states with reciprocal parameters. The evaluation
of this matrix element relies on the vertex--IRF
correspondence~\cite{BaxterSOS}, which relates the odd periodic
eight-vertex model to the antiperiodic dynamical six-vertex
model~\cite{NiccoliOddXYZ}. The resulting overlap formula involves a
ratio of two Jacobian determinants constructed directly from the
homogeneous spectral equations.

For the $XXZ$ chain, we normalize the boundary amplitudes by the square
root of the Bethe norm. For the $XYZ$ chain, we consider the product
of the left and right boundary amplitudes divided by the bilinear
Bethe pairing. In both models, we retain the normalization of the
boundary states. We further show that the even- and odd-length $XYZ$
overlap formulas reproduce their periodic $XXZ$ counterparts in the
regular trigonometric limit.

The paper is organized as follows. Sections~\ref{sec:conventions}
and~\ref{sec:exact} present the overlap formulas and their derivation
for the even anti-periodic $XXZ$ chain, while Section~\ref{sec:xxz-odd}
extends the analysis to odd length. Sections~\ref{sec:xyz-conventions}
and~\ref{sec:xyz-odd} are devoted to the even and odd periodic $XYZ$
chains, respectively. Section~\ref{sec:conclusion} summarizes our
results and discusses possible extensions. Appendices~\ref{app:even-xyz}
and~\ref{app:odd-xyz} collect the supporting derivations and the
corresponding trigonometric limits.

%======================================================================
\section{The even anti-periodic \texorpdfstring{$XXZ$}{XXZ} chain}\label{sec:conventions}
%======================================================================

In this section, we introduce the Bethe-vector and boundary-state conventions for the homogeneous anti-periodic $XXZ$ chain, then state the Bethe norm and determinant formulas for the boundary overlaps. We then express the norm-normalized overlap in terms of these quantities. Section~\ref{sec:exact} derives the overlap formulas and the factorization of the norm.

\subsection{Six-vertex model and off-diagonal Bethe ansatz}\label{sec:xxz-odba}

We consider the homogeneous spin-$1/2$ $XXZ$ chain of even length $L=2n$ with anisotropy parameter $\Delta=\cosh\eta$ and anti-periodic boundary twist $G=\sigma_x$~\cite{niekamp}. Throughout our analysis, we set $c=\eta/2$ and assume that $\sinh\eta\ne 0$. In the standard two-spin basis, the six-vertex $R$-matrix carries the weights $a_R(u)=\sinh(u+\eta)/\sinh\eta$, $b_R(u)=\sinh u/\sinh\eta$, and $c_R(u)=1$, which are normalized such that $R(0)=P$ is the two-spin permutation operator. The monodromy matrix can be built from the $R$ matrix and the $\sigma_x$-twisted transfer matrix take the form
\begin{equation}\label{eq:monodromy}
\begin{aligned}
 T_0(u)&=R_{0,L}(u-c)\cdots R_{0,1}(u-c)
 =\begin{pmatrix}A(u)&B(u)\\C(u)&D(u)\end{pmatrix},\\ t(u)&=\operatorname{tr}_0[\sigma_xT_0(u)]=B(u)+C(u).
\end{aligned}
\end{equation}
In the shift by $-c$ convention, the boundary selection rule is expressed through the reflection $u\mapsto-u$, and paired Bethe roots take the form $\{\lambda_j,-\lambda_j\}$ modulo $i\pi$.

Because the twist matrix $\sigma_x$ exchanges the auxiliary spin states, the transfer matrix $t(u)=B(u)+C(u)$ breaks $U(1)$ spin conservation, and its spectrum is described by the off-diagonal Bethe ansatz (ODBA)~\cite{odba1,qiao}. We use the right Bethe vector of~\cite{ZhangODBA} up to normalization. For $L$ roots $\boldsymbol\lambda=(\lambda_1,\ldots,\lambda_L)$ and a gauge-rotated reference state $|\Omega\rangle$, the right and left Bethe states read
\begin{equation}\label{eq:states}
\begin{aligned}
 |\boldsymbol\lambda\rangle_D
   &=\prod_{j=1}^{L}D(\lambda_j)|\Omega\rangle,\\
 {}_A\langle\boldsymbol\lambda|
   &=\langle\widetilde\Omega|A(\lambda_L)\cdots A(\lambda_1),
 \qquad \langle\widetilde\Omega|=(|\Omega\rangle)^{\mathsf T}.
\end{aligned}
\end{equation}
To specify the reference state $|\Omega\rangle$ explicitly in the homogeneous limit, let $|S\rangle$ denote the computational basis state with down spins located at the subset of sites $S\subset\{1,\ldots,L\}$ and up spins elsewhere, and write $m=|S|$ for the number of down spins. The reference ket is then given by the weighted sum
\begin{equation}\label{eq:reference}
\begin{aligned}
 |\Omega\rangle&=\sum_{S\subset\{1,\ldots,L\}}\omega(S)|S\rangle,\\
 \omega(S)&=\exp\left[\eta\left(mL-\sum_{j\in S}j-\frac{m(m-1)}2\right)\right].
\end{aligned}
\end{equation}
Notice that in \eqref{eq:states} the dual reference bra $\langle\widetilde\Omega|$ is defined via ordinary matrix transposition $\mathsf{T}$ without complex conjugation of the rapidities or anisotropy parameter; consequently, all algebraic pairings in our $XXZ$ analysis are bilinear in the state components.

For a given set of $L$ ODBA roots $\boldsymbol\lambda$, it is convenient to introduce the vacuum polynomials, the Baxter polynomial $Q(u)$, and the vacuum overlap products
\begin{equation}\label{eq:qdata}
\begin{aligned}
 a_L(u)&=\left[\frac{\sinh(u+c)}{\sinh\eta}\right]^L,
 &d_L(u)&=\left[\frac{\sinh(u-c)}{\sinh\eta}\right]^L,\\
 Q(u)&=\prod_{j=1}^{L}\frac{\sinh(u-\lambda_j)}{\sinh\eta},\\
 A_0&=\prod_{j=1}^{L}a_L(\lambda_j),
 &D_0&=\prod_{j=1}^{L}d_L(\lambda_j).
\end{aligned}
\end{equation}
Because the diagonal monodromy entries $A(u)$ and $D(u)$ conserve the total number of down spins $m$ and act on the all-up state $|0\rangle$ ($S=\varnothing$, $\omega(\varnothing)=1$) with eigenvalues $a_L(u)$ and $d_L(u)$, respectively, the products $A_0$ and $D_0$ directly record the polarized vacuum components of the Bethe vectors, namely $A_0={}_A\langle\boldsymbol\lambda|0\rangle$ and $D_0=\langle 0|\boldsymbol\lambda\rangle_D$. On shell, the transfer-matrix eigenvalue $\Lambda(u)$ and the Baxter polynomial $Q(u)$ obey the centered inhomogeneous $TQ$ relation~\cite{qianzhang,odba1,qiao}
\begin{equation}\label{eq:odba-tq}
\begin{aligned}
 \Lambda(u)Q(u)&=e^{u-c}a_L(u)Q(u-\eta)
 -e^{-u-c}d_L(u)Q(u+\eta)-\gamma(u)a_L(u)d_L(u),\\
 \gamma(u)&=e^{u-(L+1)c-\sum_j\lambda_j}
           -e^{-u-(L+1)c+\sum_j\lambda_j}.
\end{aligned}
\end{equation}
Regularity of the transfer eigenvalue $\Lambda(u)$ at the zeros of $Q(u)$ requires the right-hand side of \eqref{eq:odba-tq} to vanish at each $u=\lambda_j$. The resulting $L$ off-diagonal Bethe equations are
\begin{equation}\label{eq:odba-bethe-equations}
\begin{aligned}
0={}&e^{\lambda_j-c}a_L(\lambda_j)
 \prod_{\substack{k=1\\k\ne j}}^{L}
 \frac{\sinh(\lambda_j-\lambda_k-\eta)}{\sinh\eta}+e^{-\lambda_j-c}d_L(\lambda_j)
 \prod_{\substack{k=1\\k\ne j}}^{L}
 \frac{\sinh(\lambda_j-\lambda_k+\eta)}{\sinh\eta}\\
+&\gamma(\lambda_j)a_L(\lambda_j)d_L(\lambda_j),
 \qquad j=1,\ldots,L.
\end{aligned}
\end{equation}
Here $\gamma(u)$ and the vacuum functions $a_L(u)$ and $d_L(u)$ are defined in \eqref{eq:odba-tq} and \eqref{eq:qdata}, respectively.

\subsection{Integrable boundary states and selection rules}\label{sec:xxz-families}

The integrable two-site product boundary states of the $\sigma_x$-twisted $XXZ$ chain were classified in~\cite{qianzhang}. They fall into two two-parameter families, which we denote by $|\Psi_{+,e}(a,b)\rangle$ and $|\Psi_{-,e}(a,b)\rangle$:
\begin{equation}\label{eq:families}
\begin{aligned}
 |\Psi_{+,e}(a,b)\rangle&=(a|+_x,-_x\rangle+b|-_x,+_x\rangle)^{\otimes n},\\
 |\Psi_{-,e}(a,b)\rangle&=(a|+_x,+_x\rangle+b|-_x,-_x\rangle)^{\otimes n},\\
 |\pm_x\rangle&=\frac{|\uparrow\rangle\pm|\downarrow\rangle}{\sqrt2},
\end{aligned}
\end{equation}
where the boundary parameters $a,b\in\mathbb{C}$ are arbitrary complex numbers, the subscript $e$ denotes the even chain length $L=2n$. By construction, they satisfy the boundary integrability condition
\begin{equation}\label{eq:additional-001}
 [t(u)-\varepsilon t(-u)]|\Psi_{\varepsilon,e}(a,b)\rangle=0,\qquad \varepsilon=\pm 1.
\end{equation}
Contracting this operator identity from the left with an on-shell transfer eigenstates ${}_A\langle\boldsymbol\lambda|$ immediately yields the necessary selection rule for a non-vanishing overlap:
\begin{equation}\label{eq:selection}
 \Lambda(-u)=\varepsilon\Lambda(u),\qquad \varepsilon=\pm1.
\end{equation}
We should emphasize that our overlap formulas below rely only on the eigenvalue reflection symmetry \eqref{eq:selection} and do not require imposing a rigid root-pairing ansatz on the individual ODBA roots $\lambda_j$ (although the $\varepsilon=-1$ sector can still exhibit the paired root patterns).

Within the two families \eqref{eq:families}, a distinguished role is played by the singlet and triplet dimer states,
\begin{equation}\label{eq:dimers}
\begin{aligned}
 |D_s\rangle&=\left[\frac{|\uparrow\downarrow\rangle-|\downarrow\uparrow\rangle}{\sqrt2}\right]^{\otimes n}
 =|\Psi_{+,e}(-1/\sqrt2,1/\sqrt2)\rangle,\\
 |D_t\rangle&=\left[\frac{|\uparrow\downarrow\rangle+|\downarrow\uparrow\rangle}{\sqrt2}\right]^{\otimes n}
 =|\Psi_{-,e}(1/\sqrt2,-1/\sqrt2)\rangle,
\end{aligned}
\end{equation}
which correspond to $a+b=0$ in each sector and serve as our reference boundary states for fixing the absolute normalization of the overlaps.

\subsection{Bethe norm and boundary overlap formulas}\label{sec:xxz-even-results}

Let us now state our determinant formulas for the boundary overlaps and the Bethe norm. To construct the derivative matrices, we introduce the Baxter ratio $r(u)$ and the column-generating functions $h_p(u)$:
\begin{equation}\label{eq:h}
 r(u)=e^{c-u}\frac{Q(u)}{Q(u-\eta)},\qquad
 h_p(u)=\frac{e^{pu}}{r(u)}+r(u)e^{p(u-\eta)}.
\end{equation}
Evaluating the even and odd derivatives of $h_{2k-1}(u)$ at the regular point $u=c$, we define the two $n\times n$ matrices $E$ and $O$ with entries ($j,k=1,\ldots,n$)
\begin{equation}\label{eq:eo}
\begin{aligned}
 E_{jk}&=\left.\partial_u^{2j-2}h_{2k-1}(u)\right|_{u=c},\\
 O_{jk}&=\left.\partial_u^{2j-1}h_{2k-1}(u)\right|_{u=c}.
\end{aligned}
\end{equation}
For direct evaluation from the ODBA roots, we expand about $u=c$. With $p=2k-1$, we obtain
\begin{equation}\label{eq:odd-root-coefficients}
\begin{aligned}
 r(u)&=e^{c-u}\prod_{s=1}^{L}
 \frac{\sinh(u-\lambda_s)}{\sinh(u-\eta-\lambda_s)},\\
 O_{jk}&=(2j-1)!\,[(u-c)^{2j-1}]
 \left[\frac{e^{pu}}{r(u)}+r(u)e^{p(u-\eta)}\right],
\end{aligned}
\end{equation}
where $[(u-c)^m]$ extracts the coefficient of $(u-c)^m$ in the Taylor expansion about $u=c$. As we will show in subsection~\ref{sec:paired-overlap-proof}, the odd-derivative matrix $O$ emerges naturally in the homogeneous limit of a paired-inhomogeneity SoV determinant: taking differences between evaluations at $c+\kappa_j$ and $c-\kappa_j$ cancels all even Taylor powers, and dividing by the paired Vandermonde as $\kappa_j\to 0$ extracts the successive odd Taylor coefficients in \eqref{eq:odd-root-coefficients}.

To express the algebraic Bethe norm on equal footing, we define the $L\times L$ derivative matrix $\mathcal{G}$ and the factorial Vandermonde constants $V_L$ and $J_n$:
\begin{equation}\label{eq:g}
\begin{aligned}
 \mathcal G_{jk}&=\left.\partial_u^{j-1}
 \left[e^{p_ku}+r(u)^2e^{p_k(u-\eta)}\right]\right|_{u=c},\\
 p_k&=2k-L-1,\qquad j,k=1,\ldots,L,\\
 V_L&=2^{L(L-1)/2}\prod_{j=1}^{L-1}j!,\qquad
 J_n=\prod_{j=1}^{n}(2j-1)!.
\end{aligned}
\end{equation}
For a nonzero on-shell $A$-bra/$D$-ket pair in the convention of \eqref{eq:states}, with $\sinh\eta\ne0$ and $Q(c)Q(-c)\ne0$, we use the homogeneous bilinear Bethe norm, adapted from the scalar product of~\cite{qiao} to our conventions,
\begin{equation}\label{eq:norm}
 \mathcal N:={}_A\langle\boldsymbol\lambda|\boldsymbol\lambda\rangle_D
 =\frac{A_0D_0}{V_L}\det\mathcal G.
\end{equation}
For an alternative determinant representation of scalar products in the anti-periodic $XXZ$ chain based on separation of variables~\cite{pei}. The norm in Eq.~\eqref{eq:norm} applies at even and odd lengths $L\ge1$, independently of the reflection condition~\eqref{eq:selection}. Its factors $A_0$ and $D_0$ are the vacuum components in \eqref{eq:qdata}. Subsection~\ref{sec:norm-map} factors the norm matrix on the selected even-chain branches.

Whereas the matrix $O$ captures the universal root-dependent part of the overlap, the dependence on the boundary parameters $(a,b)$ is encoded in an auxiliary polynomial of degree $n=L/2$. Let us define the reflection-adapted variables $z_+(u)=\sinh u$ and $z_-(u)=\cosh u$. For a selected eigenstate whose overlap with the corresponding reference dimer $|D_{s,t}\rangle$ is non-vanishing, we introduce the monic degree-$n$ boundary polynomial
\begin{equation}\label{eq:poly}
 P_\varepsilon(z)=\sum_{k=0}^{n}p_{\varepsilon,k}z^k,
 \qquad p_{\varepsilon,n}=1,
\end{equation}
whose coefficients are determined by the homogeneous Baxter-type difference equation
\begin{equation}\label{eq:hom-tq}
\begin{aligned}
 \Lambda(u)P_\varepsilon(z_\varepsilon(u))
 &=a_L(u)P_\varepsilon(z_\varepsilon(u-\eta))
 -d_L(u)P_\varepsilon(z_\varepsilon(u+\eta)).
\end{aligned}
\end{equation}
Notice that, in contrast to the degree-$L$ ODBA $TQ$ relation \eqref{eq:odba-tq}, equation~\eqref{eq:hom-tq} has no inhomogeneous $\gamma(u)$ term and governs a polynomial of degree $n=L/2$ in $z_\varepsilon(u)$. In subsections~\ref{sec:rel-boundary} and \ref{sec:polynomial-uniqueness}, we prove that a solution to \eqref{eq:hom-tq} always exists when the dimer reference amplitude is nonzero and is unique whenever the anisotropy satisfies the nonresonance condition $\sinh(k\eta)\ne 0$ for $k=1,\ldots,n$. Homogenizing $P_\varepsilon(z)$ with respect to the boundary parameters $(a,b)$ then defines the two boundary factors
\begin{equation}\label{eq:pi}
\begin{aligned}
 \Pi_+(a,b)&=\sum_{k=0}^{n}p_{+,k}(a+b)^{n-k}[(b-a)\sinh c]^k,\\
 \Pi_-(a,b)&=\sum_{k=0}^{n}p_{-,k}(a+b)^{n-k}[(a-b)\cosh c]^k.
\end{aligned}
\end{equation}
Written in this form, $\Pi_\pm(a,b)$ remain manifestly regular at the dimer points $a+b=0$, while for $a+b\ne 0$ they reduce to $(a+b)^n P_+\bigl((b-a)\sinh c/(a+b)\bigr)$ and $(a+b)^n P_-\bigl((a-b)\cosh c/(a+b)\bigr)$, respectively.

We are now in a position to state the main overlap result for the anti-periodic $XXZ$ chain. Assume the nonresonance condition $\sinh(k\eta)\ne 0$ for $k=1,\ldots,n$, regular on-shell ODBA roots obeying $A_0D_0Q(c)Q(-c)\ne 0$, and a non-vanishing reference dimer amplitude, with the eigenbra taken on a simple selected joint eigenline (or as a regular analytic homogeneous limit of such a line in the paired model of subsection~\ref{sec:paired-overlap-proof}). Then the raw overlap with $|\Psi_{\varepsilon,e}(a,b)\rangle$ is given by
\begin{equation}\label{eq:main}
 \mathcal S_\varepsilon(a,b):={}_A\langle\boldsymbol\lambda|\Psi_{\varepsilon,e}(a,b)\rangle
 =\frac{A_0\Pi_\varepsilon(a,b)}{2^{n^2}J_n}\det O.
\end{equation}
For the singlet and triplet dimers \eqref{eq:dimers}, monicity gives $\Pi_+(-1/\sqrt2,1/\sqrt2)=(\sqrt2\sinh c)^n$ and $\Pi_-(1/\sqrt2,-1/\sqrt2)=(\sqrt2\cosh c)^n$. Writing $s_+=\sinh c$ and $s_-=\cosh c$, the two reference amplitudes become
\begin{equation}\label{eq:reference-overlap}
 {}_A\langle\boldsymbol\lambda|D_{s,t}\rangle
 =\frac{A_0s_{\pm}^{\,n}}{2^{n^2-n/2}J_n}\det O,
\end{equation}
where the upper sign refers to $|D_s\rangle$ and the lower sign to $|D_t\rangle$.

On a reflection-selected eigenline satisfying $\Lambda(-u)=\varepsilon\Lambda(u)$ in \eqref{eq:selection}, the norm matrix factorizes as
\begin{equation}\label{eq:factorization}
 \det\mathcal G=2^n\det E\,\det O.
\end{equation}
Subsection~\ref{sec:norm-factorization} proves this identity. On the same regular selected branch, $A_0/D_0=(-\varepsilon)^n$. Substituting the factorized norm into the overlap~\eqref{eq:main} and simplifying the factorials gives
\begin{equation}\label{eq:normalized-overlap}
 \frac{\mathcal S_\varepsilon(a,b)}{\sqrt{\mathcal N}}
 =\sqrt{\frac{n!}{2^n(2n)!}}\,
 \Pi_\varepsilon(a,b)\,
 \sqrt{(-\varepsilon)^n\frac{\det O}{\det E}}.
\end{equation}
For $\mathcal N\ne0$, fix $\sqrt{\mathcal N}$ once. Choose the sign of the square root on the right so that at the corresponding dimer point the amplitude equals \eqref{eq:reference-overlap} divided by $\sqrt{\mathcal N}$. Keep this sign for all $(a,b)$.
%======================================================================
\section{Derivation of the even-chain \texorpdfstring{$XXZ$}{XXZ} overlaps}\label{sec:exact}
%======================================================================

We now present the step-by-step derivation of the anti-periodic $XXZ$ results stated in section~\ref{sec:conventions}. First, in subsection~\ref{sec:rel-boundary} we establish a local two-site transfer identity that fixes the relative $(a,b)$-dependence of the overlaps in terms of the boundary polynomial $P_\varepsilon(z)$. In subsection~\ref{sec:polynomial-uniqueness}, we prove the uniqueness of $P_\varepsilon(z)$ and derive its triangular Laurent reconstruction. Subsequently, in subsection~\ref{sec:paired-overlap-proof} we determine the absolute normalization of the dimer reference amplitudes by taking the homogeneous confluent limit of Tsuchiya's reflecting-end determinant with paired inhomogeneities. In subsection~\ref{sec:norm-map}, we use the norm~\eqref{eq:norm} and its even--odd block factorization~\eqref{eq:factorization} to obtain the normalized overlap.

\subsection{Local transfer identity and boundary dependence}\label{sec:rel-boundary}

Motivated by the $KT$-relation construction of~\cite{qianzhang}, we introduce two local two-site auxiliary vectors in the computational basis $(\uparrow\uparrow,\uparrow\downarrow,\downarrow\uparrow,\downarrow\downarrow)$:
\begin{equation}\label{eq:local-v}
\begin{aligned}
 v_+(u)&=(\sinh c,\sinh u,-\sinh u,-\sinh c)^{\mathsf T},\\
 v_-(u)&=(\cosh c,\cosh u,\cosh u,\cosh c)^{\mathsf T}.
\end{aligned}
\end{equation}
Let $M(u)=R_{0,2}(u-c)R_{0,1}(u-c)$ denote the two-site monodromy matrix acting on the auxiliary space $0$ and physical sites $1,2$, and let us rotate its auxiliary space by the Hadamard matrix $H=2^{-1/2}\left(\begin{smallmatrix}1&1\\1&-1\end{smallmatrix}\right)$. Writing $M'(u)=HM(u)H$, a direct calculation reveals that $M'(u)$ acts upper-triangularly on $v_\varepsilon(u)$:
\begin{equation}\label{eq:local-identities}
\begin{aligned}
 M'_{21}(u)v_\varepsilon(u)&=0,\\
 M'_{11}(u)v_\varepsilon(u)&=a_1(u)^2v_\varepsilon(u-\eta),\\
 M'_{22}(u)v_\varepsilon(u)&=d_1(u)^2v_\varepsilon(u+\eta),
\end{aligned}
\end{equation}
where $a_1(u)=\sinh(u+c)/\sinh\eta$ and $d_1(u)=\sinh(u-c)/\sinh\eta$. Passing to the multiplicative variables $x=e^u$ and $y=e^c$, all twelve components of \eqref{eq:local-identities} for each sector $\varepsilon=\pm 1$ reduce to elementary rational identities that hold identically.

Because $M'(u)$ is upper triangular on $v_\varepsilon(u)$ at every pair of sites $(2j-1,2j)$ and the Hadamard rotation converts the twist matrix $\sigma_x$ into $H\sigma_xH=\sigma_z=\operatorname{diag}(1,-1)$, taking the auxiliary trace of the $n$-fold product of $M'(u)$ immediately yields the global vector difference equation
\begin{equation}\label{eq:vector-tq}
\begin{aligned}
 t(u)v_\varepsilon(u)^{\otimes n}
 &=a_L(u)v_\varepsilon(u-\eta)^{\otimes n}
 -d_L(u)v_\varepsilon(u+\eta)^{\otimes n}.
\end{aligned}
\end{equation}
Contracting \eqref{eq:vector-tq} from the left with an on-shell eigenbra ${}_A\langle\boldsymbol\lambda|$ produces a polynomial in $z_\varepsilon(u)$ of degree at most $n$. By inspecting the coefficient of $z_\varepsilon(u)$ in \eqref{eq:local-v}, we see that the leading $z_\varepsilon(u)^n$ coefficient of ${}_A\langle\boldsymbol\lambda|v_\varepsilon(u)^{\otimes n}$ is precisely $2^{n/2}{}_A\langle\boldsymbol\lambda|D_{s,t}\rangle$. Whenever this reference dimer amplitude is nonzero, dividing ${}_A\langle\boldsymbol\lambda|v_\varepsilon(u)^{\otimes n}$ by $2^{n/2}{}_A\langle\boldsymbol\lambda|D_{s,t}\rangle$ defines a monic degree-$n$ polynomial $P_\varepsilon(z_\varepsilon(u))$ that satisfies the homogeneous difference equation~\eqref{eq:hom-tq}.

Furthermore, expanding the local factors of $|\Psi_{\pm,e}(a,b)\rangle$ in \eqref{eq:families} in the computational basis gives
\begin{equation}\label{eq:additional-002}
\begin{aligned}
 a|+_x,-_x\rangle+b|-_x,+_x\rangle&=\frac{1}{2}(a+b,\,b-a,\,-(b-a),\,-(a+b))^{\mathsf T},\\
 a|+_x,+_x\rangle+b|-_x,-_x\rangle&=\frac{1}{2}(a+b,\,a-b,\,a-b,\,a+b)^{\mathsf T},
\end{aligned}
\end{equation}
which coincide with $v_\pm(u)$ up to rescaling once $\sinh u$ is identified with $(b-a)\sinh c/(a+b)$ in the $+$ sector and $\cosh u$ is identified with $(a-b)\cosh c/(a+b)$ in the $-$ sector. Substituting these identifications into ${}_A\langle\boldsymbol\lambda|v_\varepsilon(u)^{\otimes n}$ fixes the exact relative overlap ratios
\begin{equation}\label{eq:relative}
\begin{aligned}
 \frac{\mathcal S_+(a,b)}{{}_A\langle\boldsymbol\lambda|D_s\rangle}
 &=\frac{\Pi_+(a,b)}{(\sqrt2\sinh c)^n},\\
 \frac{\mathcal S_-(a,b)}{{}_A\langle\boldsymbol\lambda|D_t\rangle}
 &=\frac{\Pi_-(a,b)}{(\sqrt2\cosh c)^n}.
\end{aligned}
\end{equation}
Equation~\eqref{eq:relative} reduces the problem of computing $\mathcal{S}_\varepsilon(a,b)$ for arbitrary $(a,b)$ to determining the boundary polynomial $P_\varepsilon(z)$ and the two dimer reference overlaps ${}_A\langle\boldsymbol\lambda|D_{s,t}\rangle$.

\subsection{Reconstruction of the boundary polynomial}\label{sec:polynomial-uniqueness}

Let us now show that the homogeneous difference equation~\eqref{eq:hom-tq} uniquely determines the monic polynomial $P_\varepsilon(z)$ without requiring any knowledge of the Bethe roots or the overlap determinant. In terms of $x=e^u$, $y=e^{\eta/2}$, and $z_\varepsilon(u)=(x-\varepsilon x^{-1})/2$, we impose the sufficient nonresonance condition
\begin{equation}\label{eq:nonresonance}
 \sinh(k\eta)\ne0,\qquad k=1,\ldots,n,
\end{equation}
which holds for all nonzero real anisotropies and excludes the specified root-of-unity anisotropies for a given chain length $L=2n$. Uniqueness at the excluded points requires a separate analysis.

Observe first that every matrix entry of $t(u)=B(u)+C(u)$ is a Laurent polynomial in $x$ with exponents bounded between $-(L-1)$ and $L-1$. Indeed, because of the $\sigma_x$ twist inside the auxiliary trace, any non-vanishing term in $t(u)$ must contain at least one local auxiliary spin flip (which carries constant weight $1$), leaving at most $L-1$ diagonal weights $a_R(u-c)$ or $b_R(u-c)$. Choosing any non-vanishing component of a common eigenvector of the commuting transfer matrices and applying the eigenvalue equation shows that the eigenvalue $\Lambda(u)$ obeys the exact same Laurent-degree bound: its highest power of $x$ is at most $x^{L-1}$.

Now consider the linear difference operator associated with \eqref{eq:hom-tq},
\begin{equation}\label{eq:polynomial-operator}
 \mathscr D[F](u)=\Lambda(u)F(u)-a_L(u)F(u-\eta)+d_L(u)F(u+\eta).
\end{equation}
Suppose $f(z)=b_m z^m+\cdots$ is a nonzero polynomial of degree $m<n$ with leading coefficient $b_m\ne 0$. Because $\Lambda(u)f(z_\varepsilon(u))$ has maximum $x$-degree at most $(L-1)+m$, it cannot contribute to the coefficient of $x^{L+m}$ in $\mathscr{D}[f(z_\varepsilon(u))]$. Extracting the leading $x^{L+m}$ contributions from $-a_L(u)f(z_\varepsilon(u-\eta))$ and $+d_L(u)f(z_\varepsilon(u+\eta))$ gives
\begin{equation}\label{eq:leading-coefficient}
 [x^{L+m}]\,\mathscr D[f(z_\varepsilon(u))]
 =-\frac{2^{1-m}b_m}{(2\sinh\eta)^L}\sinh((n-m)\eta).
\end{equation}
Under the nonresonance condition~\eqref{eq:nonresonance}, $\sinh((n-m)\eta)\ne 0$ for all $0\le m<n$, so $\mathscr{D}[f(z_\varepsilon(u))]$ cannot vanish. Since the difference of any two monic degree-$n$ solutions of \eqref{eq:hom-tq} would be a homogeneous solution of degree $m<n$, it follows immediately that the monic solution $P_\varepsilon(z)$ is unique whenever it exists. Moreover, if the dimer reference amplitude ${}_A\langle\boldsymbol\lambda|D_{s,t}\rangle$ vanishes, the physical contraction ${}_A\langle\boldsymbol\lambda|v_\varepsilon(u)^{\otimes n}$ has degree strictly below $n$ and is therefore forced by \eqref{eq:leading-coefficient} to vanish identically, implying that all overlaps with the corresponding boundary family vanish.

The degree bound~\eqref{eq:leading-coefficient} also provides an explicit, interpolation-free algorithm for reconstructing the coefficients $p_{\varepsilon,k}$ directly from the Laurent coefficients of $\Lambda(u)$. Setting $\Phi_k(x)=\mathscr{D}[z_\varepsilon(u)^k]$ for $0\le k\le n$, we see that for $k<n$ the highest power of $x$ in $\Phi_k(x)$ is $x^{L+k}$ with nonzero coefficient
\begin{equation}\label{eq:triangular-diagonal}
 d_k=-\frac{2^{1-k}\sinh((n-k)\eta)}{(2\sinh\eta)^L}\ne0,
\end{equation}
whereas for $k=n$ the $x^{L+n}$ terms cancel identically, leaving $\Phi_n(x)$ of degree at most $L+n-1$. Starting from $p_{\varepsilon,n}=1$, the remaining coefficients $p_{\varepsilon,k}$ are determined uniquely in descending order by the upper-triangular recursion
\begin{equation}\label{eq:triangular-reconstruction}
 p_{\varepsilon,k}=-\frac{[x^{L+k}]\left(\Phi_n+\sum_{j=k+1}^{n-1}p_{\varepsilon,j}\Phi_j\right)}{d_k},
 \qquad k=n-1,\ldots,0.
\end{equation}
Once $P_\varepsilon(z)$ has been reconstructed from \eqref{eq:triangular-reconstruction}, multiplying the Laurent residual $\mathscr{D}[P_\varepsilon(z_\varepsilon(u))]$ by $x^{L+n}$ produces an ordinary polynomial of degree at most $6n$, whose vanishing coefficients furnish an exact finite algebraic certificate of the homogeneous $TQ$ relation~\eqref{eq:hom-tq}.

\subsection{Dimer reference overlaps}\label{sec:paired-overlap-proof}

Having fixed the relative boundary factor $\Pi_\varepsilon(a,b)$, we now derive the absolute normalization of the dimer reference amplitudes~\eqref{eq:reference-overlap} using the ordinary six-vertex RTT algebra. To regularize the separation-of-variables basis before taking the homogeneous limit, we introduce $n$ pairs of opposite site inhomogeneities, with $\boldsymbol\kappa=(\kappa_1,\ldots,\kappa_n)$,
\begin{equation}\label{eq:paired-inhom}
\begin{aligned}
 \delta_{2j-1}&=-\kappa_j,\qquad \delta_{2j}=\kappa_j,\qquad j=1,\ldots,n,\\
 \theta_i&=c+\delta_i,\qquad i=1,\ldots,2n,
\end{aligned}
\end{equation}
We write $\boldsymbol\theta=(\theta_1,\ldots,\theta_{2n})$ for the full set of site parameters and use the inhomogeneous monodromy matrix $T(u)=R_{0,2n}(u-\theta_{2n})\cdots R_{0,1}(u-\theta_1)$, keeping the local six-vertex normalization $R(0)=P$ with $s=\sinh\eta$ and $c=\eta/2$. The inhomogeneous vacuum functions are
\begin{equation}\label{eq:additional-003}
\begin{aligned}
 a(u)&=\prod_{i=1}^{2n}\frac{\sinh(u-\theta_i+\eta)}s,\qquad
 d(u)=\prod_{i=1}^{2n}\frac{\sinh(u-\theta_i)}s,
\end{aligned}
\end{equation}
and we initially take $\kappa_1,\ldots,\kappa_n$ to be generic so that all denominators, including the Vandermonde factors, are non-vanishing.

\paragraph{Biorthogonal SoV basis and eigenbra wavefunction.}
We employ the standard $D$-diagonal SoV right and left bases~\cite{qiao} labeled by binary strings $\boldsymbol h=(h_1,\ldots,h_{2n})\in\{0,1\}^{2n}$:
\begin{equation}\label{eq:paired-sov-basis}
\begin{aligned}
 |\boldsymbol h\rangle&=\prod_{i=1}^{2n}B(\theta_i)^{h_i}|0\rangle,\qquad
 \langle\boldsymbol h|=\langle0|\prod_{i=1}^{2n}C(\theta_i)^{h_i}.
\end{aligned}
\end{equation}
These bases are mutually biorthogonal, $\langle\boldsymbol h|\boldsymbol h'\rangle=\delta_{\boldsymbol h,\boldsymbol h'}f(\boldsymbol h)$, with norm weight
\begin{equation}\label{eq:paired-sov-measure}
\begin{aligned}
 f(\boldsymbol h)&=\langle\boldsymbol h|\boldsymbol h\rangle=\frac{V_s(\boldsymbol\theta)}{V_s(\boldsymbol\theta-\eta\boldsymbol h)}\prod_{i=1}^{2n}\alpha_i^{h_i},\\
 \alpha_i&=-a(\theta_i)d(\theta_i-\eta),\qquad
 V_s(\boldsymbol x)=\prod_{i<j}\sinh(x_j-x_i),
\end{aligned}
\end{equation}
Here $\boldsymbol x=(x_1,\ldots,x_{2n})$ and $\boldsymbol\theta-\eta\boldsymbol h=(\theta_1-\eta h_1,\ldots,\theta_{2n}-\eta h_{2n})$. Rewriting the exponential Vandermonde as $2^{L(L-1)/2}e^{(L-1)\sum_i x_i}V_s(\boldsymbol x)$ cancels the factor $e^{-\eta(L-1)\sum_i h_i}$ in~\cite{qiao} identically. Because the SoV lowering operator satisfies $C(\theta_i)|\boldsymbol h\rangle=0$ whenever $h_i=0$, the transfer matrix acts as $t(\theta_i)|\boldsymbol h\rangle=B(\theta_i)|\boldsymbol h\rangle$ at any unoccupied node $h_i=0$. For an inhomogeneous left Bethe eigenbra ${}_A\langle\boldsymbol\lambda(\boldsymbol\kappa)|$ with eigenvalue $\Lambda_{\boldsymbol\kappa}(u)$, write $A_0(\boldsymbol\kappa)={}_A\langle\boldsymbol\lambda(\boldsymbol\kappa)|0\rangle$ and assume $A_0(\boldsymbol\kappa)\ne0$, the dependence of the inhomogeneous transfer matrix, vacuum functions and SoV basis on $\boldsymbol\kappa$ is implicit. Iterating from the all-up vacuum $|0\rangle$ gives
\begin{equation}\label{eq:paired-eigenbra-wavefunction}
 {}_A\langle\boldsymbol\lambda(\boldsymbol\kappa)|\boldsymbol h\rangle=A_0(\boldsymbol\kappa)\prod_{i=1}^{2n}\Lambda_{\boldsymbol\kappa}(\theta_i)^{h_i}.
\end{equation}
Inserting the SoV resolution of the identity $\mathbb{I}=\sum_{\boldsymbol h} |\boldsymbol h\rangle\langle\boldsymbol h|/f(\boldsymbol h)$ into the reference overlap with $D_+=D_s$ and $D_-=D_t$ therefore yields
\begin{equation}\label{eq:paired-resolution}
 \frac{{}_A\langle\boldsymbol\lambda(\boldsymbol\kappa)|D_\varepsilon\rangle}{A_0(\boldsymbol\kappa)}
 =\sum_{\boldsymbol h\in\{0,1\}^{2n}}\frac{\langle\boldsymbol h|D_\varepsilon\rangle}{f(\boldsymbol h)}
       \prod_{i=1}^{2n}\Lambda_{\boldsymbol\kappa}(\theta_i)^{h_i}.
\end{equation}

\paragraph{Boundary SoV wavefunction from the Tsuchiya determinant.}
From Eq. (\ref{eq:paired-resolution}), the boundary overlap is switched to the evaluation of matrix elements $\langle\boldsymbol h|D_\varepsilon\rangle$, we relate them to Tsuchiya's reflecting-end partition function~\cite{tsuchiya}. Let us first display the generic off-shell reflecting-end determinant in our exact normalization before taking its SoV pole residues. Introduce the diagonal reflection matrix
\begin{equation}\label{eq:additional-004}
 K(z)=\begin{pmatrix}\sinh(\zeta+z)&0\\0&\sinh(\zeta-z)\end{pmatrix},
\end{equation}
where $\zeta$ is the boundary reflection parameter. For each pair $j$, set $k_j^\pm=\sinh\bigl(\zeta\pm(\kappa_j+c)\bigr)$, the two diagonal entries of $K(\kappa_j+c)$, and define
\begin{equation}\label{eq:additional-005}
 |\psi_{\zeta,j}\rangle=-k_j^+|\uparrow\downarrow\rangle+k_j^-|\downarrow\uparrow\rangle,\qquad |\Psi_\zeta(\boldsymbol\kappa)\rangle=\bigotimes_{j=1}^n|\psi_{\zeta,j}\rangle.
\end{equation} Let us define the $n$ vertical spectral rapidities $u_k=c-\xi_k$ and the function $a_T(z)=\prod_{k=1}^n\sinh(z-\xi_k+\eta)$, where the parameters $\xi_k$ are arbitrary. The off-shell partition function $Z_\zeta=\langle 0|\prod_{k=1}^n C(u_k)|\Psi_\zeta(\boldsymbol\kappa)\rangle$ then takes the determinant form
\begin{equation}\label{eq:paired-generic-tsuchiya}
 Z_\zeta=\frac{(-1)^n}{s^{2n^2}}\frac{U_\kappa U_{\kappa\xi}}{V_\kappa V_\xi}\det I,
\end{equation}
where the prefactor products and the $n\times n$ matrix $I_{jk}$ are given by
\begin{equation}\label{eq:additional-006}
\begin{aligned}
 U_\kappa&=\prod_{j=1}^n a_T(\kappa_j)a_T(-\kappa_j),&
 U_{\kappa\xi}&=\prod_{j,k=1}^n\sinh(\kappa_j+\xi_k)\sinh(\kappa_j-\xi_k),\\
 V_\kappa&=\prod_{j>k}\sinh(\kappa_j-\kappa_k)\sinh(\kappa_j+\kappa_k),&
 V_\xi&=\prod_{j<k}\sinh(\xi_j-\xi_k)\sinh(\xi_j+\xi_k-\eta),
\end{aligned}
\end{equation}
and
\begin{equation}\label{eq:additional-007}
\begin{aligned}
 I_{jk}&=\frac{N_jR_k}{D^{(1)}_{jk}D^{(2)}_{jk}},\qquad
 N_j=s\sinh(-2\kappa_j-\eta),\qquad
 R_k=\sinh(-\zeta-u_k),\\
 D^{(1)}_{jk}&=\sinh(\kappa_j+\xi_k-\eta)\sinh(\kappa_j-\xi_k+\eta),\qquad
 D^{(2)}_{jk}=\sinh(-\kappa_j+\xi_k)\sinh(\kappa_j+\xi_k).
\end{aligned}
\end{equation}
The factors $(-1)^n$ and $s^{-2n^2}$ account for our crossing and $R$-matrix normalization conventions, respectively.

Now let us specialize \eqref{eq:paired-generic-tsuchiya} to the SoV nodes $u_k\in\{\theta_1,\ldots,\theta_{2n}\}$ and to the dimer boundary parameters $\zeta=i\pi/2$ and $\zeta=0$, the corresponding full-chain boundary states are $|\Psi_{i\pi/2}(\boldsymbol\kappa)\rangle=(-i\sqrt2)^n\prod_{j=1}^n\cosh(\kappa_j+c)|D_s\rangle$ and $|\Psi_0(\boldsymbol\kappa)\rangle=(-\sqrt2)^n\prod_{j=1}^n\sinh(\kappa_j+c)|D_t\rangle$. 

Notice that the matrix entries $I_{jk}$ have simple poles via $D_{jk}^{(2)}$ whenever $\xi_k=\pm\kappa_j$, while the prefactor $U_{\kappa\xi}$ vanishes at all such points, the partition function remains finite in this limit. If a configuration $\boldsymbol h$ in $\langle\boldsymbol h|D_\varepsilon\rangle$ selects both members of any pair $\{\theta_{2j-1},\theta_{2j}\}=\{c-\kappa_j,c+\kappa_j\}$, the corresponding row $j$ of $U_{\kappa\xi}$ contributes two zeros while $\det I$ can supply at most one simple pole from row $j$, hence the contraction vanishes. The vanishing result above implies that a nonzero overlap requires $h_{2j-1}+h_{2j}\leq 1$ for every $j$. Since states with different numbers of down spins are orthogonal, it also requires $\sum_{i=1}^{2n}h_i=n$. Together, these conditions imply that $\boldsymbol h$ must occupy exactly one node in every pair:
\begin{equation}\label{eq:paired-boundary-support}
 \langle\boldsymbol h|D_\varepsilon\rangle=0
 \quad\text{unless }h_{2j-1}+h_{2j}=1\quad (j=1,\ldots,n).
\end{equation}
For each pair $j=1,\ldots,n$, let $\sigma_j\in\{-1,+1\}$ and write $\boldsymbol\sigma=(\sigma_1,\ldots,\sigma_n)$. We associate $\sigma_j=+1$ with $(h_{2j-1},h_{2j})=(0,1)$ and $\sigma_j=-1$ with $(h_{2j-1},h_{2j})=(1,0)$. The corresponding configuration selects the node $u_j=c+\sigma_j\kappa_j$ in pair $j$, which corresponds to $\xi_j=-\sigma_j\kappa_j$. In this limit, the zeros in $U_{\kappa\xi}$ cancel the $n$ poles in the diagonal term of $\det I$, while the other terms vanish after multiplication by the prefactor. This yields the factorized boundary wavefunction:
\begin{equation}\label{eq:paired-boundary-wavefunction}
 b_\varepsilon(\boldsymbol\sigma):=\langle \boldsymbol h(\boldsymbol\sigma)|D_\varepsilon\rangle
 =2^{n/2}s^{n-2n^2}W_\varepsilon(\boldsymbol\sigma)
 \prod_{j<k}F_{jk}T_{jk}(\boldsymbol\sigma),
\end{equation}
where we have defined
\begin{equation}\label{eq:additional-008}
\begin{aligned}
 F_{jk}&=\sinh(\kappa_j-\kappa_k)\sinh(\kappa_j+\kappa_k),\qquad W_\varepsilon(\boldsymbol\sigma)=\prod_{j=1}^n A_\varepsilon(\kappa_j+c)B_\varepsilon(\sigma_j\kappa_j+c),\\
 T_{jk}(\boldsymbol\sigma)&=\frac{\sinh(\sigma_j\kappa_j+\sigma_k\kappa_k+\eta)D_\eta(\sigma_j\kappa_j-\sigma_k\kappa_k)}{\sinh(\sigma_j\kappa_j-\sigma_k\kappa_k)},
\end{aligned}
\end{equation}
with $(A_+(z),B_+(z))=(\sinh z,\cosh z)$, $(A_-(z),B_-(z))=(\cosh z,\sinh z)$ and $
D_\eta(x)=\sinh(\eta+x)\sinh(\eta-x)$.

The specialization follows the order $(-\kappa_j,+\kappa_j)$ within each pair and uses the normalized singlet $(|\uparrow\downarrow\rangle-|\downarrow\uparrow\rangle)/\sqrt2$. Rotating the reflecting-end lattice identifies its horizontal rapidities with the paired quantum inhomogeneities, while the vertical rapidities satisfy $\xi_k=c-u_k=-\sigma_k\kappa_k$. Each normalized $B$- or $C$-operator contributes $s^{-2n}$, giving $s^{-2n^2}$ in total; the $n$ remaining reflecting weights contribute $s^n$. The crossing sign cancels the factor $(-1)^n$ from the pole residues.

\paragraph{Resummation of the binary sum into a determinant.}
For a paired configuration $\boldsymbol h=\boldsymbol h(\boldsymbol\sigma)$, the reflection symmetry of the inhomogeneities implies $d(c+\sigma_j\kappa_j-\eta)=a(c-\sigma_j\kappa_j)$, and the trigonometric Vandermondes in \eqref{eq:paired-sov-measure} factorize as
\begin{equation}\label{eq:additional-009}
\begin{aligned}
 V_s(\boldsymbol\theta)&=\prod_{j=1}^n\sinh(2\kappa_j)\prod_{j<k}F_{jk}^2,\\
 V_s(\boldsymbol\theta-\eta\boldsymbol h)&=\left[\prod_{j=1}^n\sigma_j\sinh(2\sigma_j\kappa_j-\eta)\right]\\
 &\quad\times\prod_{j<k}\bigl[\sinh(\sigma_j\kappa_j-\sigma_k\kappa_k)\sinh(\sigma_j\kappa_j+\sigma_k\kappa_k-\eta)\bigr]^2.
\end{aligned}
\end{equation}
Using the product identity
\begin{equation}\label{eq:additional-010}
 \begin{aligned}
 \prod_{j=1}^n a(c-\sigma_j\kappa_j)
 &=s^{n-2n^2}\prod_{j=1}^n\sinh(\eta-2\sigma_j\kappa_j)\\
 &\quad\times\prod_{j<k}D_\eta(\sigma_j\kappa_j-\sigma_k\kappa_k)\sinh^2(\sigma_j\kappa_j+\sigma_k\kappa_k-\eta)
 \end{aligned}
\end{equation}
to cancel common factors between \eqref{eq:paired-sov-measure} and \eqref{eq:paired-boundary-wavefunction}, the SoV weight associated with each paired configuration in the sum in \eqref{eq:paired-resolution} simplifies to
\begin{equation}\label{eq:paired-weight}
 \mathfrak w_\varepsilon(\boldsymbol\sigma)
 :=\frac{b_\varepsilon(\boldsymbol\sigma)}{f(\boldsymbol h(\boldsymbol\sigma))}\prod_{j=1}^n a(c+\sigma_j\kappa_j)
 =2^{n/2}\prod_{j=1}^n H_{\varepsilon,j}(\boldsymbol\sigma)
              \prod_{j<k}C_{jk}(\boldsymbol\sigma),
\end{equation}
where
\begin{equation}\label{eq:additional-011}
 \begin{aligned}
 H_{\varepsilon,j}(\boldsymbol\sigma)
 &=\frac{\sigma_j A_\varepsilon(\kappa_j+c)B_\varepsilon(\sigma_j\kappa_j+c)}{\sinh(2\kappa_j)},\\
 C_{jk}(\boldsymbol\sigma)
 &=\frac{\sinh(\sigma_j\kappa_j-\sigma_k\kappa_k)\sinh(\sigma_j\kappa_j+\sigma_k\kappa_k+\eta)}{F_{jk}}.
 \end{aligned}
\end{equation}

Next, let us set $r_j^\pm=a(c\pm\kappa_j)/\Lambda_{\boldsymbol\kappa}(c\pm\kappa_j)$. The summand of \eqref{eq:paired-resolution} for the paired configuration $\boldsymbol\sigma$ is then $\mathfrak w_\varepsilon(\boldsymbol\sigma)\prod_{j=1}^n 1/r_j^{\sigma_j}$. For the paired inhomogeneous model, we use the boundary integrability identity $[t(u)-\varepsilon t(-u)]|D_\varepsilon\rangle=0$, with $D_+=D_s$ and $D_-=D_t$. As in the specialization above, $K(z)$ is proportional to the identity at $\zeta=i\pi/2$ and to $\sigma_z$ at $\zeta=0$, and the corresponding boundary states are proportional to the singlet and triplet dimers, respectively. At these special values, $\sigma_xK(z)=\varepsilon K(z)\sigma_x$; this auxiliary-space relation alone does not establish the full transfer-matrix identity, which also uses the reflection construction and the paired inhomogeneities. Contracting the latter identity with a left transfer eigenbra gives $(\Lambda_{\boldsymbol\kappa}(u)-\varepsilon\Lambda_{\boldsymbol\kappa}(-u))\,{}_A\langle\boldsymbol\lambda(\boldsymbol\kappa)|D_\varepsilon\rangle=0$.

Thus, whenever the boundary overlap is nonzero, the corresponding eigenvalue obeys $\Lambda_{\boldsymbol\kappa}(-u)=\varepsilon\Lambda_{\boldsymbol\kappa}(u)$.  Combining this parity with the SoV fusion identity $t(\theta_i)t(\theta_i-\eta)=-a(\theta_i)d(\theta_i-\eta)$~\cite{CaoXYZ} and $\theta_i-\eta=-(c\mp\kappa_j)$ gives
\begin{equation}\label{eq:paired-r-product}
 \Lambda_{\boldsymbol\kappa}(c+\kappa_j)\Lambda_{\boldsymbol\kappa}(c-\kappa_j)
 =-\varepsilon a(c+\kappa_j)a(c-\kappa_j)\quad\Longrightarrow\quad
 r_j^+r_j^-=-\varepsilon.
\end{equation}
Using $\sinh(A-B)\sinh(A+B)=\sinh^2 A-\sinh^2 B$, the numerator of each $C_{jk}(\boldsymbol\sigma)$ becomes a difference of $\sinh^2(c+\sigma_j\kappa_j)$ and $\sinh^2(c+\sigma_k\kappa_k)$. The denominator $F_{jk}$ has the same difference-of-squares form in $\kappa_j$ and $\kappa_k$. Thus, writing $\Delta_\kappa=\prod_{j<k}(\sinh^2\kappa_k-\sinh^2\kappa_j)$, we obtain the Vandermonde determinant
\begin{equation}\label{eq:paired-vandermonde}
 \prod_{j<k}C_{jk}(\boldsymbol\sigma)
 =\frac{1}{\Delta_\kappa}
 \det_{1\leq j,k\leq n}\!\left[\sinh^{2k-2}(c+\sigma_j\kappa_j)\right].
\end{equation}
The signs from reversing the order of the differences in the numerator and denominator cancel. Each row $j$ depends only on $\sigma_j$; determinant multilinearity therefore combines the sum over the $2^n$ sign configurations in \eqref{eq:paired-resolution} into a single determinant. Substituting $\Lambda_{\boldsymbol\kappa}(c+\sigma_j\kappa_j)=a(c+\sigma_j\kappa_j)/r_j^{\sigma_j}$ gives
\begin{equation}\label{eq:paired-m-determinant}
 \frac{{}_A\langle\boldsymbol\lambda(\boldsymbol\kappa)|D_\varepsilon\rangle}{A_0(\boldsymbol\kappa)}
 =2^{n/2}\mathcal P_\varepsilon(\boldsymbol\kappa)\frac{\det M_\varepsilon}{\Delta_\kappa},\qquad
 \mathcal P_\varepsilon(\boldsymbol\kappa)=\prod_{j=1}^n\frac{A_\varepsilon(c+\kappa_j)}{\sinh 2\kappa_j},
\end{equation}
where $z_j^\sigma=c+\sigma\kappa_j$. The matrix entries are
\begin{equation}\label{eq:additional-012}
 (M_\varepsilon)_{jk}
 =\sum_{\sigma=\pm1}\frac{\sigma B_\varepsilon(z_j^\sigma)}
 {r_j^\sigma}\sinh^{2k-2}(z_j^\sigma).
\end{equation}

For the inhomogeneous chain, define $h_{p,\boldsymbol\kappa}(u)$ by replacing $r(u)$ in \eqref{eq:h} with $a(u)/\Lambda_{\boldsymbol\kappa}(u)$. At $z_j^\pm=c\pm\kappa_j$ this gives
\begin{equation}\label{eq:additional-013}
 \begin{aligned}
 h_{p,\boldsymbol\kappa}(z_j^\pm)&=\frac{e^{pz_j^\pm}}{r_j^\pm}+r_j^\pm e^{p(z_j^\pm-\eta)},\\
 K_{jk}&=h_{2k-1,\boldsymbol\kappa}(z_j^+)-h_{2k-1,\boldsymbol\kappa}(z_j^-).
 \end{aligned}
\end{equation}
Using $r_j^+r_j^-=-\varepsilon$ from \eqref{eq:paired-r-product}, we find $h_{-p,\boldsymbol\kappa}(c+\kappa_j)=-\varepsilon h_{p,\boldsymbol\kappa}(c-\kappa_j)$. The relation between the matrix $M_\varepsilon$ and the functions $h_{p,\boldsymbol\kappa}$ can be written explicitly as
\begin{equation}\label{eq:paired-m-k-entry}
 (M_\varepsilon)_{jk}
 =\frac{1}{2^{2k-1}}\sum_{m=0}^{k-1}c_{\varepsilon,k,m}
 \left[h_{2k-2m-1,\boldsymbol\kappa}(z_j^+)-h_{2k-2m-1,\boldsymbol\kappa}(z_j^-)\right],
\end{equation}
where
\begin{equation}\label{eq:additional-014}
 c_{+,k,m}=(-1)^m\left[\binom{2k-2}{m}-\binom{2k-2}{m-1}\right],\qquad c_{-,k,m}=(-1)^m\binom{2k-1}{m},
\end{equation}
with $\binom{N}{m}=0$ for $m<0$ or $m>N$. Eq.~\eqref{eq:paired-m-k-entry} can be written as the matrix transformation $M_\varepsilon=K T_\varepsilon$, where
\begin{equation}\label{eq:paired-column-transformation}
 (T_\varepsilon)_{\ell k}=
 \begin{cases}
 \displaystyle\frac{c_{\varepsilon,k,k-\ell}}{2^{2k-1}},&1\leq\ell\leq k,\\[6pt]
 0,&\ell>k.
 \end{cases}
\end{equation}
Since $c_{\varepsilon,k,0}=1$, the matrix $T_\varepsilon$ is upper triangular with diagonal entries $2^{-(2k-1)}$, its determinant therefore gives
\begin{equation}\label{eq:paired-m-k-determinants}
 \det M_\varepsilon=\det K\,\det T_\varepsilon=\prod_{k=1}^{n}2^{-(2k-1)}\det K=2^{-n^2}\det K.
\end{equation}
The above equation gives the exact finite-inhomogeneity overlap formula
\begin{equation}\label{eq:paired-reference-overlap}
 \frac{{}_A\langle\boldsymbol\lambda(\boldsymbol\kappa)|D_\varepsilon\rangle}{A_0(\boldsymbol\kappa)}
 =2^{n/2-n^2}\mathcal P_\varepsilon(\boldsymbol\kappa)\frac{\det K}{\Delta_\kappa}.
\end{equation}

\paragraph{Homogeneous limit.}
We now obtain the reference dimer overlaps for the homogeneous chain by taking $\kappa_j\to0$ in Eq.~\eqref{eq:paired-reference-overlap}. Consider a selected nondegenerate eigenstate of the paired inhomogeneous chain with $A_0(\boldsymbol\kappa)\ne0$ and $\Lambda_{\boldsymbol\kappa}(c\pm\kappa_j)\ne0$ for $j=1,\ldots,n$, and assume that it approaches a regular homogeneous eigenstate along an analytic branch as $\boldsymbol\kappa\to0$. We choose its normalization so that
\begin{equation}\label{eq:paired-eigenstate-limit}
 {}_A\langle\boldsymbol\lambda(\boldsymbol\kappa)|
 \longrightarrow{}_A\langle\boldsymbol\lambda|,\qquad
 A_0(\boldsymbol\kappa)\longrightarrow A_0.
\end{equation}
In this limit, $a(u)\to a_L(u)$ and $\Lambda_{\boldsymbol\kappa}(u)\to\Lambda(u)$. By the $TQ$ relation~\eqref{eq:odba-tq}, the Taylor expansions of $a_L(u)/\Lambda(u)$ and $r(u)$ about $u=c$ agree through order $2n-1$. Hence the derivatives of $h_{p,\boldsymbol\kappa}$ at $u=c$ through this order converge to those of $h_p$ in \eqref{eq:h}.

The entries of $K$ are differences between the values of $h_{2k-1,\boldsymbol\kappa}$ at $c+\kappa_j$ and $c-\kappa_j$. At fixed inhomogeneities, expanding these functions in the spectral parameter about $u=c$ shows that the even powers of $\kappa_j$ cancel. Dividing by the factors $\prod_j2\kappa_j$ and $\Delta_\kappa$, and then taking $\kappa_j\to0$, gives the odd derivatives that form the matrix $O$:
\begin{equation}\label{eq:additional-015}
 \frac{\det K}{\Delta_\kappa\prod_{j=1}^n 2\kappa_j}
 \underset{\kappa_j\to 0}{\longrightarrow}\frac{\det O}{J_n},
 \qquad J_n=\prod_{k=1}^n(2k-1)!.
\end{equation}
Using $\sinh(2\kappa_j)/(2\kappa_j)\to1$, together with $A_+(c)=\sinh c=s_+$ and $A_-(c)=\cosh c=s_-$, Eq.~\eqref{eq:paired-reference-overlap} becomes
\begin{equation}\label{eq:homogeneous-dimer-overlap}
 {}_A\langle\boldsymbol\lambda|D_{s,t}\rangle
 =\frac{A_0s_\pm^{\,n}}{2^{n^2-n/2}J_n}\det O,
\end{equation}
which is the reference overlap formula~\eqref{eq:reference-overlap}. Combining it with the relative overlap~\eqref{eq:relative} gives the general boundary overlap~\eqref{eq:main}. This derivation does not use the Bethe norm, for degenerate or singular states, the same result applies when they can be obtained as regular limits of the eigenstates considered above.

\subsection{Factorization of the Bethe norm}\label{sec:norm-map}\label{sec:norm-factorization}

In previous section, one find that the overlap between Bethe states and integrable boundary states takes a determinant form. We now show that, for the eigenstates selected by the boundary, reflection symmetry factorizes $\det\mathcal G$ into the two determinants introduced in Eq.~\eqref{eq:eo}.

For $L=2n$, consider regular Bethe roots with $Q(c)Q(-c)\ne0$ and an eigenvalue satisfying $\Lambda(-u)=\varepsilon\Lambda(u)$. Expanding the $TQ$ relation~\eqref{eq:odba-tq} at the arguments $u$ and $u-\eta$ as $u\to c$ gives
\begin{equation}\label{eq:center-expansion}
 \begin{aligned}
 \Lambda(u)&=\frac{a_L(u)}{r(u)}+O\big((u-c)^L\big),\\
 \Lambda(u-\eta)&=-d_L(u-\eta)r(u)+O\big((u-c)^L\big).
 \end{aligned}
\end{equation}
Reflection symmetry gives $\Lambda(u-\eta)=\varepsilon\Lambda(\eta-u)$. Since $d_L(u-\eta)=a_L(\eta-u)$ for even $L$, we obtain
\begin{equation}\label{eq:jet-reflection}
 \begin{aligned}
 r(u)r(\eta-u)&=-\varepsilon+O\big((u-c)^L\big),\\
 h_p(\eta-u)&=-\varepsilon h_{-p}(u)+O\big((u-c)^L\big).
 \end{aligned}
\end{equation}
Consequently, for $0\leq m<L$,
\begin{equation}\label{eq:additional-016}
 h_{-p}^{(m)}(c)=-\varepsilon(-1)^m h_p^{(m)}(c).
\end{equation}
Let $\mathcal H$ be the $L\times L$ derivative matrix with entries $\mathcal H_{jk}=\left.\partial_u^{j-1}h_{p_k}(u)\right|_{u=c}$, where $p_k=2k-L-1$ and $j,k=1,\ldots,L$. Since the column-generating functions of $\mathcal G$ are $r(u)h_{p_k}(u)$, the Leibniz rule gives $\det\mathcal G=r(c)^L\det\mathcal H$. Ordering the even derivatives before the odd derivatives and reversing the negative-index columns brings $\mathcal H$ to the block form
\begin{equation}\label{eq:additional-017}
 \mathcal H\longrightarrow
 \begin{pmatrix}-\varepsilon E&E\\ \varepsilon O&O\end{pmatrix}.
\end{equation}
The two permutations give equal signs and therefore do not change the determinant. The block determinant is
\begin{equation}\label{eq:additional-018}
 \det\mathcal H=(-2\varepsilon)^n\det E\,\det O.
\end{equation}
Since $r(c)^2=-\varepsilon$ and $L=2n$, the signs cancel, yielding
\begin{equation}\label{eq:factorization-norm-proof}
 \det\mathcal G=2^n\det E\,\det O.
\end{equation}
The vacuum factors also satisfy
\begin{equation}\label{eq:additional-019}
 \frac{A_0}{D_0}
 =\left[\frac{Q(-c)}{Q(c)}\right]^L
 =r(c)^{-L}=(-\varepsilon)^n.
\end{equation}
Combining these relations with the boundary overlap~\eqref{eq:main} and the norm~\eqref{eq:norm} gives the normalized overlap~\eqref{eq:normalized-overlap}.

\section{The odd anti-periodic \texorpdfstring{$XXZ$}{XXZ} chain}\label{sec:xxz-odd}
\begingroup
\newcommand{\ket}[1]{\lvert #1\rangle}
\newcommand{\bra}[1]{\langle #1\rvert}
\newcommand{\up}{\uparrow}
\newcommand{\dn}{\downarrow}
\newcommand{\coef}[2]{[#1^{#2}]}
\newcommand{\vS}{V_{\!s}}
\subsection{Boundary state and overlap formula}\label{sec:xxzo-result}

For an odd chain of length $L=2n+1$, the spin-flip twist admits the integrable product state
\begin{equation}
 \ket{\Psi_{+,o}(a)}=[w(a)\otimes (\sigma_xw(a))]^{\otimes n}\otimes w(a),
 \qquad w(a)=\binom{1}{a}.
 \label{eq:xxzo-state}
\end{equation}
The subscript $+$ denotes the transfer-reflection symmetry of this state~\cite{qianzhang}. A nonzero overlap with a transfer-matrix eigenstate requires
\begin{equation}\label{eq:xxzo-reflection-selection}
 \Lambda(-u)=\Lambda(u).
\end{equation}
Condition~\eqref{eq:xxzo-reflection-selection} is necessary but not sufficient for a nonzero overlap. We consider eigenstates satisfying this selection rule throughout this subsection.
At $a=0$, this state reduces to the N\'eel reference state $\ket{N_o}=\ket{\Psi_{+,o}(0)}=\ket{\up\dn\cdots\up}$. Let $[v^m]$ denote the coefficient of $v^m$ in a Taylor expansion. Define the reference matrix and its determinant by
\begin{equation}\label{eq:xxzo-K}
 K^{(o)}_{jk}=\coef{v}{2j-1}\left[\sinh(\eta+v)\,Y(v)\sinh^{2k-2}(c+v)\right],\qquad
 \mathcal D_{\Lambda}=\det_{1\le j,k\le n}K^{(o)}_{jk}.
\end{equation}
Here $Y(v)=\Lambda(c+v)/a_L(c+v)$, and $\chi=\Lambda(c)^L=\pm1$ is the eigenvalue of the global spin-flip operator. The reference overlap is
\begin{equation}\label{eq:xxzo-reference}
 {}_A\langle\boldsymbol\lambda|N_o\rangle=A_0\mathcal D_{\Lambda},
\end{equation}
this identity holds for $s\ne0$. For $\sinh(k\eta)\ne0$ with $1\le k\le n$ as \eqref{eq:nonresonance}, define the boundary factor
\begin{equation}\label{eq:xxzo-boundary-factor}
 \Pi_{+,o}(a)=\sum_{k=0}^{n}p^{(o)}_k\big(a^k+\chi a^{L-k}\big),
\end{equation}
the coefficients $p_k^{(o)}$ are determined by the recurrence in Eq.~\eqref{eq:xxzo-rec}. The overlap with the full boundary family is
\begin{equation}
 \displaystyle{}_A\langle\boldsymbol\lambda|\Psi_{+,o}(a)\rangle
 =A_0\mathcal D_{\Lambda}\Pi_{+,o}(a).
 \label{eq:xxzo-main}
\end{equation}

For a regular eigenstate selected by the boundary, $\Lambda(-u)=\Lambda(u)$, with $Q(c)Q(-c)\ne0$ and nonzero norm, define the $(n+1)\times(n+1)$ even block $E_{\mathrm o}$ and the $n\times n$ odd block $O_{\mathrm o}$ using the functions $h_p$ of \eqref{eq:h}:
\begin{equation}\label{eq:xxzo-blocks}
\begin{aligned}
 (E_{\mathrm o})_{jk}
 &=\left.\partial_u^{2j}h_{2k}(u)\right|_{u=c},
 &&0\le j,k\le n,\\
 (O_{\mathrm o})_{jk}
 &=\left.\partial_u^{2j-1}h_{2k}(u)\right|_{u=c},
 &&1\le j,k\le n.
\end{aligned}
\end{equation}
The normalized overlap is
\begin{equation}\label{eq:xxzo-normalized-ratio}
 \displaystyle
 \frac{{}_A\langle\boldsymbol\lambda|\Psi_{+,o}(a)\rangle}{\sqrt{\mathcal N}}
 =\frac{\Pi_{+,o}(a)}{\sqrt{2^{3n+2}n!}}
 \sqrt{\frac{\det E_{\mathrm o}}{\det O_{\mathrm o}}},
\end{equation}
the square root is fixed by requiring agreement with the reference overlap~$A_0\mathcal D_\Lambda/\sqrt{\mathcal N}$~[\eqref{eq:xxzo-reference}] at $a=0$. Where
$\mathcal N$ is the bilinear Bethe norm in \eqref{eq:norm}, the norm factorization and its relation to $\mathcal D_\Lambda$ are derived in Sec.~\ref{sec:xxzo-reference}.

To determine $p^{(o)}_k$, set $q=e^{\eta}$ and $a=e^{-u}$, and introduce the polynomial operator 
\begin{equation}
 (\mathscr L f)(a)={}(1-q^{-1}a^2)^L f(qa)-(1-qa^2)^L f(a/q).
 \label{eq:xxzo-B}
\end{equation}
With $p^{(o)}_0=1$ and $P^{(o)}_{<k}(a)=\sum_{m=0}^{k-1}p^{(o)}_m a^m$, the remaining coefficients follow from
\begin{equation}
p^{(o)}_k=\frac{\coef{a}{k}\big((2sa)^L\Lambda(u)P^{(o)}_{<k}-\mathscr L P^{(o)}_{<k}\big)}{q^k-q^{-k}},\qquad 1\le k\le n .
 \label{eq:xxzo-rec}
\end{equation}
For the coefficient extraction, $\Lambda(u)$ is expressed as a Laurent polynomial in $a=e^{-u}$. The boundary factor and reference determinant are therefore determined by the transfer eigenvalue and the model parameters, without solving additional Bethe equations. The empty determinant at $L=1$ equals one, detailed derivation will be given in the following section.

\subsection{Recurrence for the boundary polynomial}\label{sec:xxzo-local}

In this section, we derive the recurrence \eqref{eq:xxzo-rec} from the action of the transfer matrix on the boundary state. Using $a=e^{-u}$ as above, we introduce the auxiliary basis $S=(p,\Xi)$, where $p=(1,e^c)^{\mathsf T}$ and $\Xi=(0,1)^{\mathsf T}$. At an odd site, we use $S$ as the incoming auxiliary basis and $\sigma_x S$ as the outgoing basis; at the next site, we interchange them. In these bases, the local $R$-matrix at an odd site is
\begin{equation}\label{eq:xxzo-local-matrix}
 \mathsf M^{(j)}=(\sigma_x S)^{-1}R_{0j}(u-c)S
 =\begin{pmatrix}
 \mathsf M_{11}^{(j)}&\mathsf M_{12}^{(j)}\\
 \mathsf M_{21}^{(j)}&\mathsf M_{22}^{(j)}
 \end{pmatrix},
\end{equation}
where each entry acts on the quantum spin at site $j$. On the local boundary spinor $w(a)$, the lower-left entry vanishes: $\mathsf M_{21}^{(j)}w(a)=0$, thus the action is upper triangular on this spinor. With $a_1(u)$ and $d_1(u)$ as in \eqref{eq:local-identities}, the diagonal entries act as
\begin{equation}
 \mathsf M_{11}^{(j)}w(a)=e^{-c}a_1(u)w(qa),\qquad
 \mathsf M_{22}^{(j)}w(a)=-e^c d_1(u)w(a/q).
 \label{eq:xxzo-local}
\end{equation}

To verify these identities, first consider the action on the auxiliary vector $p$: $R_{0j}(u-c)(p\otimes w(a))=e^{-c}a_1(u)\,\sigma_x p\otimes w(qa)$. Since there is no component along the second outgoing basis vector $\sigma_x\Xi$, it follows that
\begin{equation}\label{eq:xxzo-local-first}
 \mathsf M_{21}^{(j)}w(a)=0,\qquad
 \mathsf M_{11}^{(j)}w(a)=e^{-c}a_1(u)w(qa).
\end{equation}
To determine the other diagonal action, the second row $(1,-e^c)$ of $(\sigma_x S)^{-1}$ projects $R_{0j}(u-c)(\Xi\otimes w(a))$ onto
\begin{equation}\label{eq:xxzo-local-projection}
 \begin{pmatrix}-e^c d_1(u)\\1-e^c a\,a_1(u)\end{pmatrix}
 =-e^c d_1(u)w(a/q),
\end{equation}
where we used $a=e^{-u}$ and $a_1(u)-q^{-1}d_1(u)=e^{u-c}$. This gives the second identity in \eqref{eq:xxzo-local}. The corresponding identity at an even site follows by reversing both the auxiliary and quantum spins, with $w$ replaced by $\sigma_x w$.

After $L=2n+1$ sites the outgoing auxiliary basis is $\sigma_x S$, the twist returns it to $S$, and the auxiliary trace gives
\begin{equation}
t(u)\ket{\Psi_{+,o}(a)}={}e^{-Lc}a_L(u)\ket{\Psi_{+,o}(qa)}-e^{Lc}d_L(u)\ket{\Psi_{+,o}(a/q)} .\label{eq:xxzo-tq}
\end{equation}
Contracting with the eigenbra ${}_A\langle\boldsymbol\lambda|$ and writing $F(a)={}_A\langle\boldsymbol\lambda|\Psi_{+,o}(a)\rangle$ gives, after multiplication by $(2sa)^L$,
\begin{equation}\label{eq:xxzo-overlap-baxter}
 (2sa)^L\Lambda(u)F(a)=(\mathscr L F)(a),
\end{equation}
where $\mathscr L$ is defined in subsection~\ref{sec:xxzo-result}. Since $w(a)$ is linear in $a$, the boundary state in \eqref{eq:xxzo-state} is a polynomial in $a$ of degree at most $L$. Hence $F(a)$ has the same degree bound. Moreover, as in the even-chain discussion, each term in the auxiliary trace contains at least one spin exchange, so the Laurent degree of $\Lambda(u)$ in $e^u$ is at most $L-1$. Thus $(2sa)^L\Lambda(u)$ is a polynomial in $a$ with zero constant term.

Write $F(a)=\sum_{m=0}^{L}f_m a^m$ and $F_{<k}(a)=\sum_{m=0}^{k-1}f_m a^m$. Because $(2sa)^L\Lambda(u)$ has zero constant term, the coefficient of $a^k$ in $(2sa)^L\Lambda(u)F(a)$ depends only on $f_0,\ldots,f_{k-1}$. The coefficient of $f_k$ in $\mathscr L F$ is $q^k-q^{-k}$, then comparing coefficients therefore gives the recurrence
\begin{equation}\label{eq:xxzo-f-recurrence}
 f_k=\frac{1}{q^k-q^{-k}}\sum_{j=0}^{k-1}f_j\,[a^k]
 \left((2sa)^L\Lambda(u)a^j-\mathscr L a^j\right),
 \qquad 1\le k\le n.
\end{equation}
Here $\mathscr L a^j$ denotes the action of $\mathscr L$ on the monomial $a^j$. Under the nonresonance condition $\sinh(k\eta)\ne0$, the denominator is nonzero, so the recurrence determines $f_1,\ldots,f_n$ successively from $f_0=F(0)$.

The remaining coefficients follow from spin reversal. The regularity condition $R(0)=P$ makes $t(c)$ the twisted shift, with $t(c)^L=\sigma_x^{\otimes L}$. Since $\sigma_x^{\otimes L}\ket{\Psi_{+,o}(a)}=a^L\ket{\Psi_{+,o}(1/a)}$, its eigenvalue $\chi$ gives
\begin{equation}
 F(a)=\chi a^L F(1/a),\qquad \chi^2=1. \label{eq:xxzo-flip}
\end{equation}
Comparing coefficients yields
\begin{equation}\label{eq:xxzo-f-reflection}
 f_{L-k}=\chi f_k,\qquad 0\le k\le n,
\end{equation}
thus spin reversal determines the remaining coefficients $f_{n+1},\ldots,f_L$.

If $F(0)\ne0$, setting $p_k^{(o)}=f_k/F(0)$ gives $p_0^{(o)}=1$, the boundary factor \eqref{eq:xxzo-boundary-factor}, and the recurrence \eqref{eq:xxzo-rec}. If $F(0)=0$, the recurrence and spin reversal instead give $F(a)\equiv0$ under the same nonresonance condition.

\subsection{N\'eel reference overlap and norm factorization}\label{sec:xxzo-reference}
We derive the reference overlap~\eqref{eq:xxzo-reference} using paired inhomogeneities, as in subsection~\ref{sec:paired-overlap-proof}. We first establish an identity between spin-chain vectors and then take the homogeneous limit.

\paragraph{Separated variables.}
We adopt the separation-of-variables conventions of subsection~\ref{sec:paired-overlap-proof} for a chain of length $L=2n+1$. We introduce paired inhomogeneities at the first $2n$ sites and keep the last site at the homogeneous point:
\begin{equation}
 (\theta_{2j-1},\theta_{2j})=(c-\kappa_j,c+\kappa_j),
 \qquad j=1,\ldots,n,\qquad \theta_L=c .\label{eq:xxzo-nodes}
\end{equation}
Let $\boldsymbol\theta=(\theta_1,\ldots,\theta_L)$. For generic $\kappa_j$, the inhomogeneous vacuum functions are $a(u)=\prod_{i=1}^{L}a_R(u-\theta_i)$ and $d(u)=\prod_{i=1}^{L}b_R(u-\theta_i)$. The $D$-diagonal SoV basis and its dual are given by Eq.~\eqref{eq:paired-sov-basis}, with $L=2n+1$ sites and binary strings $\boldsymbol h=(h_1,\ldots,h_L)\in\{0,1\}^{L}$. Their scalar-product weight $f(\boldsymbol h)$ is given by Eq.~\eqref{eq:paired-sov-measure}, with the products and Vandermonde factors taken over all $L=2n+1$ sites.

\paragraph{The unpaired spin.}
To obtain the odd N\'eel state in the homogeneous limit, define
\begin{equation}\label{eq:xxzo-phi}
 \phi_j=\frac{\sinh(\eta+\kappa_j)\ket{\up\dn}
                   +\sinh\kappa_j\ket{\dn\up}}{s},\qquad
 \ket{\Phi_{\rm pair}}=\bigotimes_{j=1}^{n}\phi_j,\qquad
 \ket{\Phi}=\ket{\Phi_{\rm pair}}\otimes\ket{\up}_L.
\end{equation}
As $\kappa_j\to0$, each $\phi_j$ tends to $\ket{\up\dn}$, so $\ket{\Phi}$ tends to the odd N\'eel state $\ket{N_o}$.

We first reduce the SoV matrix element of $\ket{\Phi}$ to one on the first $2n$ sites. The last spin is up in both $\ket{\Phi}$ and the all-up bra. The contribution of the last site to $C_{2n+1}(z)$ is either $\sigma_L^+$ or $\operatorname{diag}(b_R(z-c),a_R(z-c))_L$. Only the diagonal term contributes between the endpoint up spins, where it gives $b_R(z-c)$. Hence
\begin{equation}\label{eq:xxzo-sov-reduction}
\begin{aligned}
 \bra0_{2n+1}\prod_{i=1}^{L}C_{2n+1}(\theta_i)^{h_i}\ket{\Phi}
 ={}&\left[\prod_{i=1}^{L}b_R(\theta_i-c)^{h_i}\right]\\
 &\times\bra0_{2n}\prod_{i=1}^{L}C_{2n}(\theta_i)^{h_i}\ket{\Phi_{\rm pair}}.
\end{aligned}
\end{equation}
The matrix element vanishes when $h_L=1$, since $\theta_L=c$ and $b_R(0)=0$. We therefore consider $h_L=0$ in the SoV sum and write $\boldsymbol h'=(h_1,\ldots,h_{2n})$.

Let $f_{2n+1}$ and $a_{2n+1}(u;\boldsymbol\kappa)$ denote the SoV measure and inhomogeneous vacuum function for the odd chain, and let $f_{2n}$ and $a_{2n}(u;\boldsymbol\kappa)$ denote their counterparts for the first $2n$ sites. For an occupied node $\theta_i=c+v$, including the last site in the SoV measure of Eq.~\eqref{eq:paired-sov-measure} multiplies the measure by $\frac{\sinh(-v)}{\sinh(\eta-v)}a_R(v)b_R(v-\eta)=b_R(v)a_R(v)$. The last site also contributes $b_R(v)$ to the matrix element and $a_R(v)$ to the vacuum function. These factors cancel, giving
\begin{equation}\label{eq:xxzo-weight-reduction}
 \frac{\langle\boldsymbol h|\Phi\rangle}{f_{2n+1}(\boldsymbol h)}
 \prod_{i=1}^{2n+1}a_{2n+1}(\theta_i;\boldsymbol\kappa)^{h_i}
 =
 \frac{\langle\boldsymbol h'|\Phi_{\rm pair}\rangle}{f_{2n}(\boldsymbol h')}
 \prod_{i=1}^{2n}a_{2n}(\theta_i;\boldsymbol\kappa)^{h_i}.
\end{equation}
Thus the weight in the odd-chain SoV expansion is expressed as the corresponding weight for $\ket{\Phi_{\rm pair}}$ on the first $2n$ sites.

\paragraph{Reflecting-end specialization.}
We evaluate the $2n$-site weight obtained in the preceding block using Eq.~\eqref{eq:paired-generic-tsuchiya}. At $\zeta=c$, the local reflecting-boundary vector satisfies $\ket{\psi_{c,j}}=-s\phi_j$. The matrix element of $\ket{\Phi_{\rm pair}}$ is therefore obtained from Eq.~\eqref{eq:paired-generic-tsuchiya} by setting $\zeta=c$ and dividing by $(-s)^n$.

Spin conservation requires $n$ operators $C_{2n}$. At the SoV nodes, the determinant vanishes if both nodes of any pair are selected. A nonzero matrix element therefore selects exactly one node from each pair.

Write the selected nodes as $z_j=c+\sigma_j\kappa_j$, with $\sigma_j\in\{-1,+1\}$, and let $\boldsymbol h'(\boldsymbol\sigma)$ be the corresponding $2n$-site occupation string. Taking the SoV-node limit of Eq.~\eqref{eq:paired-generic-tsuchiya} and combining it with the measure gives
\begin{equation}\label{eq:xxzo-W}
\begin{aligned}
 W(\boldsymbol\sigma)
 &:=\frac{\langle\boldsymbol h'(\boldsymbol\sigma)|\Phi_{\rm pair}\rangle}
 {f_{2n}(\boldsymbol h'(\boldsymbol\sigma))}\prod_{j=1}^{n}a_{2n}(z_j;\boldsymbol\kappa)\\
 &=\prod_{j=1}^{n}
 \frac{\sigma_j\sinh(\eta+2\kappa_j)\sinh(\eta+\sigma_j\kappa_j)}
 {s\sinh(2\kappa_j)}
 \frac{\displaystyle\prod_{j<k}(\sinh^2z_k-\sinh^2z_j)}{\Delta_\kappa}.
\end{aligned}
\end{equation}
Here $\Delta_\kappa$ is defined above Eq.~\eqref{eq:paired-vandermonde}. By Eq.~\eqref{eq:xxzo-weight-reduction}, $W(\boldsymbol\sigma)$ is also the corresponding odd-chain SoV weight.

The factors within each pair give $\sinh(2\kappa_j)$ in the measure. The factors between different pairs form the numerator Vandermonde through $\sinh(\sigma_k\kappa_k-\sigma_j\kappa_j)
 \sinh(\eta+\sigma_k\kappa_k+\sigma_j\kappa_j)
 =\sinh^2z_k-\sinh^2z_j$.

\paragraph{Homogeneous limit.}
We now take $\kappa_j\to0$ for every pair. The inhomogeneities then become homogeneous, and $\ket{\Phi}$ tends to the odd N\'eel state $\ket{N_o}$.

The preceding block gives the weight $W(\boldsymbol\sigma)$ for selecting the nodes $z_j=c+\sigma_j\kappa_j$. In the SoV expansion of $\ket{\Phi}$, each selected node contributes $t(z_j)/a(z_j)$, where $t$ and $a(u)=a_{2n+1}(u;\boldsymbol\kappa)$ are the odd-chain transfer matrix and vacuum function. The Vandermonde in $W(\boldsymbol\sigma)$ allows the sum over the two choices $\sigma_j=\pm1$ to be carried out in each determinant row. This gives
\begin{equation}\label{eq:xxzo-finite}
\begin{aligned}
 \ket{\Phi}={}&
 \frac{1}{\Delta_\kappa}
 \prod_{j=1}^{n}\frac{\sinh(\eta+2\kappa_j)}{s\sinh(2\kappa_j)}\\
 &\times\det_{1\le j,k\le n}\!\bigl(
 \sum\nolimits_{\sigma=\pm1}\sigma\,
 \sinh(\eta+\sigma\kappa_j)\sinh^{2k-2}(c+\sigma\kappa_j)
 \frac{t(c+\sigma\kappa_j)}{a(c+\sigma\kappa_j)}
 \bigr)\ket0 .
\end{aligned}
\end{equation}

All entries commute. For each row, the difference of the expressions at $+\kappa_j$ and $-\kappa_j$ contains only odd powers of $\kappa_j$. After dividing each row by $2\kappa_j$, the determinant vanishes as the nodes coincide when $n>1$. Dividing it by the Vandermonde in $\kappa_j^2$ selects the first $n$ odd Taylor coefficients, of orders $1,3,\ldots,2n-1$.

The transfer matrix and vacuum function also depend on all inhomogeneities. Their common analytic dependence passes through the divided differences before the limit is taken. The remaining factors satisfy
\begin{equation}\label{eq:xxzo-confluence-limits}
 \frac{\Delta_\kappa}{\prod_{j<k}(\kappa_k^2-\kappa_j^2)}\longrightarrow1,\qquad
 \frac{\sinh(2\kappa_j)}{2\kappa_j}\longrightarrow1,\qquad
 \frac{\sinh(\eta+2\kappa_j)}{s}\longrightarrow1.
\end{equation}
After the limit, $t(u)$ is the homogeneous transfer matrix defined in section~\ref{sec:conventions}, and its vacuum function is $a_L(u)$. The resulting operator identity is
\begin{equation}\label{eq:xxzo-neel-vector}
 \ket{N_o}=
 \det_{1\le j,k\le n}\!\left[
 [v^{2j-1}]\left\{
 \sinh(\eta+v)\sinh^{2k-2}(c+v)
 \frac{t(c+v)}{a_L(c+v)}
 \right\}\right]\ket0 .
\end{equation}

Contracting Eq.~\eqref{eq:xxzo-neel-vector} with the left transfer-matrix eigenstate replaces $t(u)$ by $\Lambda(u)$. Since $A_0={}_A\langle\boldsymbol\lambda|0\rangle$, the determinant becomes $\mathcal D_\Lambda$, giving ${}_A\langle\boldsymbol\lambda|N_o\rangle=A_0\mathcal D_\Lambda$. This proves the reference overlap~\eqref{eq:xxzo-reference} and, together with the boundary-polynomial recurrence~\eqref{eq:xxzo-rec}, the overlap formula~\eqref{eq:xxzo-main} for the full odd-chain boundary family. The vector identity continues in $\eta$ wherever $s\ne0$. At $\sinh(k\eta)=0$ for some $k\le n$, the recurrence requires a regular limit or additional coefficient data.

\paragraph{Factorization of the odd-chain Bethe norm.}
We now factorize the odd-chain Bethe norm using the functions $r(u)$ and $h_p(u)$ defined in \eqref{eq:h}. For an eigenstate selected by the boundary, $\Lambda(-u)=\Lambda(u)$ as in Eq.~\eqref{eq:xxzo-reflection-selection}. With $L=2n+1$ and $Q(c)Q(-c)\ne0$, the $TQ$ relation~\eqref{eq:odba-tq} gives, as $u\to c$,
\begin{equation}\label{eq:xxzo-center-expansion}
 \begin{aligned}
 \Lambda(u)&=\frac{a_L(u)}{r(u)}+O\big((u-c)^L\big),\\
 \Lambda(u-\eta)&=-d_L(u-\eta)r(u)+O\big((u-c)^L\big).
 \end{aligned}
\end{equation}
For odd $L$, $d_L(u-\eta)=-a_L(\eta-u)$. Combining this identity with $\Lambda(-u)=\Lambda(u)$ gives
\begin{equation}\label{eq:xxzo-reflection-jets}
 \begin{aligned}
 r(u)r(\eta-u)&=1+O\big((u-c)^L\big),\\
 h_{-p}(u)&=h_p(\eta-u)+O\big((u-c)^L\big).
 \end{aligned}
\end{equation}
In particular $r(c)^2=1$ and $r(c)^L=\chi=\Lambda(c)^L$.

As in subsection~\ref{sec:norm-map}, divide the column-generating functions of $\mathcal G$ by $r(u)$ and denote the resulting derivative matrix by $\mathcal H$. The Leibniz rule gives $\det\mathcal G=r(c)^L\det\mathcal H$. For odd $L$, the column indices are $-2n,-2n+2,\ldots,0,\ldots,2n$. Reversing the $n$ negative-index columns and placing the even-derivative rows before the odd-derivative rows gives a combined permutation sign $(-1)^n$. Equation~\eqref{eq:xxzo-reflection-jets} then gives
\begin{equation}\label{eq:xxzo-folded-block}
 \begin{pmatrix}
 E_{\mathrm o}^{\prime}&\boldsymbol e_0&E_{\mathrm o}^{\prime}\\
 -O_{\mathrm o}&0&O_{\mathrm o}
 \end{pmatrix},
 \qquad E_{\mathrm o}=(\boldsymbol e_0,E_{\mathrm o}^{\prime}).
\end{equation}
Moving the negative-index columns to the right in Eq.~\eqref{eq:xxzo-folded-block} and subtracting the positive-index columns gives $(-2)^n\det E_{\mathrm o}\det O_{\mathrm o}$ for the determinant of the displayed matrix. Including the permutation sign gives
\begin{equation}\label{eq:xxzo-fold}
 \det\mathcal G
 =\chi\,2^n\det E_{\mathrm o}\det O_{\mathrm o}.
\end{equation}

\paragraph{Relation to the odd N\'eel determinant.}
The norm factorization in Eq.~\eqref{eq:xxzo-fold} contains $\det E_{\mathrm o}$, while the reference overlap in Eq.~\eqref{eq:xxzo-reference} contains $\mathcal D_\Lambda$. We now relate them using $Y(v)=\Lambda(c+v)/a_L(c+v)$, defined immediately after Eq.~\eqref{eq:xxzo-K}.

Evaluating \eqref{eq:xxzo-center-expansion} and \eqref{eq:xxzo-reflection-jets} at $u=c\pm v$ gives
\begin{equation}\label{eq:xxzo-y-expansions}
 Y(v)=\frac{1}{r(c+v)}+O(v^L),\qquad
 Y(-v)=r(c+v)+O(v^L),\qquad
 Y(0)=\chi.
\end{equation}
Set $z(v)=\sinh^2(c+v)$ and $z_0=\sinh^2c$. In the even block $E_{\mathrm o}$ defined in Eq.~\eqref{eq:xxzo-blocks}, replace the column associated with $h_{2k}$ by $h_{2k}-\cosh(k\eta)h_0$, for $1\le k\le n$. This leaves the determinant unchanged and makes the entries in the zeroth-derivative row vanish outside the $h_0$ column. The remaining even derivatives are those of
\begin{equation}\label{eq:xxzo-even-block-functions}
 2\,\operatorname{ev}\!\left[
 Y(v)\bigl(\cosh(2k(c+v))-\cosh(k\eta)\bigr)
 \right],
\end{equation}
where $\operatorname{ev}f(v)=[f(v)+f(-v)]/2$.

The function $\cosh(2k(c+v))$ is a degree-$k$ polynomial in $z(v)$, with leading coefficient $2^{2k-1}$. At $z=z_0$, it takes the value $\cosh(k\eta)$. Thus its difference from $\cosh(k\eta)$ is divisible by $z(v)-z_0$, and the quotient is a degree-$(k-1)$ polynomial with the same leading coefficient.

Since $z(v)-z_0=\sinh v\,\sinh(\eta+v)$, the factor $\sinh v/v$ has an even Taylor expansion with constant term one. Removing it is therefore a lower-triangular row transformation with unit diagonal. The remaining entries in rows $j=1,\ldots,n$ are equivalent to
\begin{equation}\label{eq:xxzo-reference-block-entries}
 2(2j)!\,[v^{2j-1}]\,
 Y(v)\sinh(\eta+v)
 \frac{\cosh(2k(c+v))-\cosh(k\eta)}{z(v)-z_0},
\end{equation}
where the quotient is understood as the polynomial described above.

The coefficient matrix of these quotient polynomials in the basis $1,z,\ldots,z^{n-1}$ is triangular with determinant $\prod_{k=1}^{n}2^{2k-1}=2^{n^2}$. The zeroth-row pivot is $h_0(c)=2\chi$. Using the definition of $K^{(o)}$ in Eq.~\eqref{eq:xxzo-K}, we obtain
\begin{equation}\label{eq:xxzo-E-reference}
 \det E_{\mathrm o}
 =\chi\,2^{n^2+n+1}
 \left(\prod_{j=1}^n(2j)!\right)\mathcal D_\Lambda.
\end{equation}

Only Taylor coefficients through order $L-1$ enter this relation. On the selected branch, the vacuum factors satisfy $A_0/D_0=r(c)^{-L}=\chi$, which cancels the sign $\chi$ in the norm factorization. Combining this identity with Eqs.~\eqref{eq:xxzo-reference}, \eqref{eq:xxzo-main}, and \eqref{eq:xxzo-fold} and the norm~\eqref{eq:norm} gives the normalized overlap in Eq.~\eqref{eq:xxzo-normalized-ratio}.

\endgroup

%======================================================================

\section{The even periodic \texorpdfstring{$XYZ$}{XYZ} chain}\label{sec:xyz-conventions}\label{sec:xyz-boundary}
%======================================================================

We now consider the periodic spin-$1/2$ $XYZ$ chain of even length $N=2n$. In the eight-vertex generalized algebraic Bethe ansatz, normalized scalar products determine the Gaudin norm of Bethe vectors up to an overall root-dependent scalar $\phi_2^{(\nu)}$~\cite{SZZ}. Subsection~\ref{sec:xyz-bethe-defs} sets out our elliptic conventions and defines the gauge-transformed Bethe vectors. In subsection~\ref{sec:xyz-reference}, we determine $\phi_2^{(\nu)}$ by contracting the left Bethe covector with a site-factorized product reference ket, and we identify its gauge dependence. Subsection~\ref{sec:xyz-kboundary} gives the two-site overlap in the zero Fourier sector, including the cases with one or three fixed roots. Subsection~\ref{ev:sec:proof} gives the proof.

\subsection{Eight-vertex model and Bethe vectors}\label{sec:xyz-bethe-defs}

Consider the periodic $XYZ$ chain of even length $N=2n$ with $n$ Bethe roots at rational anisotropy $\eta=2P/Q$, where $P$ and $Q$ are coprime integers. We use the Jacobi theta-function conventions with elliptic nome $\eps=e^{i\pi\tau}$ and $\operatorname{Im}\tau>0$, denote $\theta_j(z)=\theta_j(z\mid\tau)$, whose quasiperiods in $z$ are $1$ and $\tau$. We also introduce $\vartheta_j(z)\equiv\theta_j(z\mid2\tau)$ for $j=1,2,3,4$, the quasiperiods of $\vartheta_j(z)$ are $1$ and $2\tau$. Primes denote derivatives with respect to $z$.

In the basis $(\uparrow\uparrow,\uparrow\downarrow,\downarrow\uparrow,\downarrow\downarrow)$, we use the eight-vertex $R$-matrix
\begin{equation}\label{eq:xyz-rscale}
 R_{\mathrm{XYZ}}(u)=
 \begin{pmatrix}
 a_R(u)&0&0&d_R(u)\\
 0&b_R(u)&c_R(u)&0\\
 0&c_R(u)&b_R(u)&0\\
 d_R(u)&0&0&a_R(u)
 \end{pmatrix},
\end{equation}
where
\begin{equation}\label{eq:xyz-r-weights}
\begin{aligned}
 a_R(u)&=\frac{\vartheta_1(u+\eta/2)\vartheta_4(u-\eta/2)}
 {\vartheta_1(\eta)\vartheta_4(0)},&
 b_R(u)&=\frac{\vartheta_4(u+\eta/2)\vartheta_1(u-\eta/2)}
 {\vartheta_1(\eta)\vartheta_4(0)},\\
 c_R(u)&=\frac{\vartheta_4(u+\eta/2)\vartheta_4(u-\eta/2)}
 {\vartheta_4(\eta)\vartheta_4(0)},&
 d_R(u)&=\frac{\vartheta_1(u+\eta/2)\vartheta_1(u-\eta/2)}
 {\vartheta_4(\eta)\vartheta_4(0)}.
\end{aligned}
\end{equation}
This normalization gives $R_{\mathrm{XYZ}}(\eta/2)=P_{12}$. For site inhomogeneities $\xi_i$, we define the monodromy and transfer matrices with site factors ordered from $i=1$ to $i=N$:
\begin{equation}\label{eq:xyz-monodromy}
T_{\bar\xi}(u)=\prod_{i=1}^{N}R_{{\rm XYZ},0i}(u-\xi_i),
\qquad t(u)=\tr_0T_{\bar\xi}(u).
\end{equation}
While we use inhomogeneous rapidities $\xi_i$ to construct and normalize the reference states, our physical boundary overlaps will be evaluated in the homogeneous limit $\xi_i=0$.

For each discrete Fourier sector $\nu\in\mathbb{Z}_Q$, we set $p_\nu=e^{i\pi\eta\nu}$ and define the elliptic vacuum functions and scattering kernel
\begin{align}
a(u)&=\prod_{i=1}^N\theta_1(u-\xi_i+\eta/2),&
d(u)&=\prod_{i=1}^N\theta_1(u-\xi_i-\eta/2), \qquad
f(z,w)=\frac{\theta_1(z-w+\eta)}{\theta_1(z-w)} .
\label{eq:xyz-building}
\end{align}
For a solution $\bar u=(u_1,\ldots,u_n)$ of the homogeneous or inhomogeneous eight-vertex Bethe equations for which the displayed ratios are well-defined and the associated Bethe vector is nonzero
\begin{equation}\label{eq:xyz-bae}
p_\nu^2\,\frac{a(u_i)}{d(u_i)}
=\prod_{j\ne i}\frac{f(u_i,u_j)}{f(u_j,u_i)},\qquad i=1,\ldots,n,
\end{equation}
the corresponding eigenvalue of $t(u)$ in the normalization~\eqref{eq:xyz-rscale} reads
\begin{equation}\label{eq:xyz-lambda}
\Lambda_\nu(u)=\rho_R^N\biggl[
 p_\nu a(u)\prod_{j=1}^n f(u_j,u)
 +p_\nu^{-1}d(u)\prod_{j=1}^n f(u,u_j)\biggr],
\end{equation}
with $\rho_R=1/\theta_1(\eta)$.
For root configurations where these expressions are singular, including singular exact complete strings~\cite{Fabricius}, the corresponding state requires a separate construction or a limit.

The Fourier phase $p_\nu=e^{i\pi\eta\nu}$ is labeled by a residue class $\nu\in\mathbb Z_Q$. For a choice of centered Bethe-root representatives $u_j$, the spin-sector sum rule of~\cite{SZZ} is
\begin{equation}\label{eq:xyz-fourier-lift}
 2\sum_{j=1}^{n}u_j-\sum_{i=1}^{N}\xi_i
 =k+\widehat\nu\tau,\qquad
 k,\widehat\nu\in\mathbb Z,\qquad\widehat\nu\equiv\nu\pmod Q,
\end{equation}
where $\widehat\nu$ is an integer lift of $\nu$. For the chosen root representatives, the imaginary part of the sum rule fixes $\widehat\nu$ uniquely because $\operatorname{Im}\tau>0$. The integers $k$ and $\widehat\nu$ determine the spin sector, define the global spin operators
\begin{equation}\label{eq:xyz-global-spin-operators}
 U_z=\prod_{i=1}^{N}\sigma_i^z,\qquad
 U_x=\prod_{i=1}^{N}\sigma_i^x.
\end{equation}
Their eigenvalues on the eigenstate are denoted by $\chi_z$ and $\chi_x$, respectively, and are given by
$\chi_z=(-1)^{n+\widehat\nu},\ \chi_x=(-1)^{n+k}$.

To construct the eight-vertex Bethe vectors, let $s,t\in\mathbb{C}$ be the parameters of the gauge transformation. For each height $\ell'\in\mathbb{Z}$, define $s_{\ell'}=s+\ell'\eta$, $t_{\ell'}=t+\ell'\eta$, and the combinations $x=(s+t+1)/2$, $y=(s-t)/2$. The local intertwining spinor and its algebraic dual are
\begin{equation}\label{eq:xyz-spinors}
 \phi(z)=\begin{pmatrix}\vartheta_1(z)\\\vartheta_4(z)\end{pmatrix},
 \qquad \phi^\perp(z)=\bigl(-\vartheta_4(z),\vartheta_1(z)\bigr).
\end{equation}
With $\gamma_{\ell'}=2/[\theta_2(0)\theta_1(x+\ell'\eta)]$ and $m_0(z)=2\theta_1(y+z)/\theta_2(0)$, the columns of each of the matrices $(\phi(s_{\ell'}+z),\gamma_{\ell'}\phi(t_{\ell'}-z))$ and $(\gamma_{\ell'}\phi(s_{\ell'}+z),\phi(t_{\ell'}-z))$ form a basis of the local spin-$\tfrac12$ space with determinant $m_0(z)\ne 0$. The gauge-transformed creation and annihilation operators take the form
\begin{align}
B_{kl}(z)&=-g_{kl}(z)\phi^\perp(t_k-z+\eta/2) T_{\bar\xi}(z)\phi(t_l-z+\eta/2),\label{eq:xyz-b-operator} \\
\bar C_{kl}(z)&=g_{kl}(z)\phi^\perp(s_k+z-\eta/2) T_{\bar\xi}(z)\phi(s_l+z-\eta/2), 
\label{eq:xyz-bc}
\end{align}
where $g_{kl}(z)=\frac{\gamma_k\gamma_l}{m_0(z-\eta/2)}$. We choose gauge parameters for which the denominators in these operator expressions are nonzero at the arguments used. Writing $B_j=B_{\ell-j,\ell+j}(u_j)$ and $\bar C_j=\bar C_{\ell-j,\ell+j}(u_j)$, the fixed-height right ket and left covector at height $\ell$ are
\begin{align}
|\bar u\rangle^{(\ell)}&=B_1\cdots B_n\,\bigotimes_{i=1}^N
\phi(s_{\ell-n+i-1}+\xi_i),\label{eq:xyz-fixed-height-ket}\\
{}^{(\ell)}\langle\bar u|&=\biggl[\bigotimes_{i=1}^N\phi^\perp(t_{\ell-n+i}-\xi_i)\biggr]
\bar C_n\cdots\bar C_1 .\label{eq:xyz-fixed-height-bra}
\end{align}
The left covector is defined algebraically and is not assumed to be the Hermitian adjoint of the right ket, their discrete Fourier sums over $\ell\in\mathbb{Z}_Q$ define the unnormalized Bethe vectors
\begin{equation}\label{eq:xyz-fourier}
|\bar u\rangle_\nu=\sum_{\ell=0}^{Q-1}p_\nu^{-\ell}|\bar u\rangle^{(\ell)},
\qquad
{}_\nu\langle\bar u|=\sum_{\ell=0}^{Q-1}p_\nu^\ell {}^{(\ell)}\langle\bar u| .
\end{equation}
We define the Bethe norm as the bilinear pairing
\begin{equation}\label{eq:xyz-bilinear-pairing}
 D_\nu={}_\nu\langle\bar u|\bar u\rangle_\nu,
\end{equation}
the rescaling of the $R$-matrix multiplies $D_\nu$ by $\rho_R^{2Nn}$.

Let us consider an integrable boundary ket $|B\rangle$ and an algebraic boundary bra $\langle B|$, which are not Hermitian conjugates. For a Bethe state with $D_\nu\ne0$, we define the normalized boundary overlap by
\begin{equation}\label{eq:xyz-pairweight}
 W_B=\frac{(\langle B|\bar u\rangle_\nu)({}_\nu\langle\bar u|B\rangle)}{D_\nu}.
\end{equation}
This expression is invariant under independent rescalings of the left and right Bethe vectors.
To evaluate $ {}_\nu\langle\bar u|B\rangle$, we use the local crossing symmetry
\begin{equation}\label{eq:xyz-local-crossing}
 R_{{\rm XYZ},0i}(w)^{t_i}=-J_iR_{{\rm XYZ},0i}(-w)J_i^{-1},
 \qquad J=\begin{pmatrix}0&-1\\1&0\end{pmatrix},
\end{equation}
where $t_i$ denotes transposition in the quantum space at site $i$. The crossing symmetry relates the left Bethe state to a right Bethe state with reflected parameters. Setting $\bar u^{\,c}=-\bar u$, $\bar\xi^{\,c}=-\bar\xi$, and $(s^c,t^c)=(t+\eta,s-\eta)$, we obtain
\begin{equation}\label{eq:xyz-crossing}
 \bigl({}_\nu\langle\bar u;s,t;\bar\xi|\bigr)^{\mathsf T}
 =J^{\otimes N}|\bar u^{\,c};s^c,t^c;\bar\xi^{\,c}\rangle_{-\nu}.
\end{equation}
Thus the left Bethe-state overlap in \eqref{eq:xyz-pairweight} can be evaluated from the reflected right Bethe state.

\subsection{Absolute normalization of the Gaudin norm}\label{sec:xyz-norm}\label{sec:xyz-reference}\label{sec:xyz-gauge-sub}

To fix the absolute normalization of the bilinear Bethe norm $D_\nu={}_\nu\langle\bar u|\bar u\rangle_\nu$, we introduce the $n\times n$ Gaudin matrix associated with the Bethe equations~\eqref{eq:xyz-bae}:
\begin{equation}\label{eq:xyz-gaudin}
 G_{ik}=-\delta_{ik}\biggl[
 \partial_{u_i}\log\frac{a(u_i)}{d(u_i)}
 +\sum_{j=1}^n K(u_i-u_j)\biggr]+K(u_i-u_k),
\end{equation}
where
\begin{equation}\label{eq:xyz-gaudin-kernel}
 K(z)=\frac{\theta_1'(z-\eta)}{\theta_1(z-\eta)}
      -\frac{\theta_1'(z+\eta)}{\theta_1(z+\eta)}.
\end{equation}
The $K(0)$ terms cancel when $i=k$. Setting $M_Q=Q/\gcd(Q,2)$ and $\rho_Q=\theta_1'(0)/\theta_1'(0\mid M_Q\tau)$, the on-shell Bethe norm takes the form
\begin{align}
 D_\nu&=\phi_2^{(\nu)}\mathcal C_G\det G,\label{eq:xyz-norm}\\
 \mathcal C_G&=\rho_R^{2Nn}\rho_Q\,\theta_1(\eta)^n p_\nu^{-n}
 \prod_{j=1}^n d(u_j)\prod_{i\ne j}f(u_i,u_j),\label{eq:xyz-cg}
\end{align}
the scalar factor $\phi_2^{(\nu)}$ is not fixed by the scalar-product formula and will be determined below.

The factor $\rho_Q$ is the value of $\phi_1$ at zero argument in the diagonal sector. To determine $\phi_2^{(\nu)}$, we set the off-shell rapidities to $w_j=\xi_{n+j}+\eta/2$ for $j=1,\ldots,n$. Acting with the $n$ creation operators at these rapidities in the order $j=n,\ldots,1$ gives a fixed-height reference ket $|U_\ell^*\rangle$ that factorizes into single-site spinors, as shown in appendix~\ref{app:xyz-anchor}:
\begin{equation}\label{eq:xyz-anchorKet}
\begin{split}
|U_\ell^*\rangle={}&\rho_R^{Nn}
\biggl[\prod_{j=1}^n a(w_j)\gamma_{\ell+j}\biggr]
 \bigotimes_{i=1}^n\phi(s_{\ell+i-1}+\xi_i)
 \otimes\bigotimes_{j=1}^n\phi(t_{\ell+n+1-j}-\xi_{n+j}).
\end{split}
\end{equation}
The $n$ rows raise the first-half heights from $\ell-n+i-1$ to $\ell+i-1$, giving the first $n$ factors in \eqref{eq:xyz-anchorKet}.

Let $U=\sum_{j=1}^n w_j$ and $V=\sum_{j=1}^n u_j$, and define the reduced reference contraction $Z_\ell={}_\nu\langle\bar u|U_\ell^*\rangle/\prod_{j=1}^n a(w_j)$. For a regular reference with a nonzero cofactor, and when the weighted cofactor system has full row rank, comparison with the on-shell limit fixes the remaining scalar. Setting the auxiliary Fourier parameter to $r_{\rm aux}=0$, we obtain
\begin{equation}\label{eq:xyz-phi2}
\phi_2^{(\nu)}
=\frac{1}{\rho_Q\mathcal D_*}
 \sum_{\ell=0}^{Q-1}p_\nu^{-\ell}
 \frac{\theta_1(x+\ell\eta+U-V)}{\theta_1(x+\ell\eta)}Z_\ell .
\end{equation}
If $\mathcal D_*=0$, use $\phi_2^{(\nu)}=Y_\nu(\bar w;0)/[\rho_Q\mathcal D_{\rm ref}(\bar w)]$ from \eqref{eq:xyz-full-reference}, choosing distinct regular off-shell rapidities with $\mathcal D_{\rm ref}(\bar w)\ne0$. In the homogeneous chain this alternative is required whenever the roots consist of reflection pairs and at least two reflection-fixed roots.
As shown in appendix~\ref{app:xyz-anchor} using the elliptic Cauchy determinant~\cite{Cauchy}, the off-shell Vandermonde cancels before the homogeneous limit is taken. The denominator in \eqref{eq:xyz-phi2} is
\begin{equation}\label{eq:xyz-denom}
\mathcal D_*=\rho_R^{2Nn}p_\nu^n\,\theta_1'(0)^{n-1}
 \sum_{I\subseteq\{1,\ldots,n\}}(-1)^{m_I}\theta_1'(U-V-m_I\eta){\cal P}_I ,
\end{equation}
where $m_I=|I|$, $u_i^{(I)}=u_i+\eta\mathbf{1}_{i\in I}$, and
\begin{equation}\label{eq:xyz-refproduct}
{\cal P}_I=
\prod_{i<j}\frac{\theta_1(u_j^{(I)}-u_i^{(I)})}{\theta_1(u_j-u_i)}
\prod_{i\notin I}\prod_{k=1}^n
\frac{\theta_1(w_k-u_i-\eta)}{\theta_1(w_k-u_i)} .
\end{equation}
The reduced contraction $Z_\ell$ has the explicit scalar expression
\begin{equation}\label{eq:xyz-z-explicit}
\begin{aligned}
 Z_\ell={}&\rho_R^{Nn}\!
   \left(\prod_{j=1}^{n}\gamma_{\ell+j}\right)
   \sum_{\ell'=0}^{Q-1}p_\nu^{\ell'}
   \left(\prod_{j=1}^{n}\frac{\gamma_{\ell'-j}\gamma_{\ell'+j}}{m_0(u_j-\eta/2)}\right)\\
 &{}\times\sum_{\alpha,\sigma}\Biggl\{
   \left[\prod_{i=1}^{N}F_{\sigma_{0,i}}(q_{\ell i})\,
      \widetilde F_{\sigma_{n,i}}(t_{\ell'-n+i}-\xi_i)\right]\\
 &{}\times
   \left[\prod_{j=1}^{n}\widetilde F_{\alpha_{j,0}}(s_{\ell'-j}+u_j-\eta/2)\,
       F_{\alpha_{j,N}}(s_{\ell'+j}+u_j-\eta/2)\right]\\
 &{}\times\prod_{j=1}^{n}\prod_{i=1}^{N} W_{\alpha_{j,i-1}\,\sigma_{j,i}\,;\,\alpha_{j,i}\,\sigma_{j-1,i}}(u_j-\xi_i)\Biggr\},
\end{aligned}
\end{equation}
where $F_0(z)=\vartheta_1(z)$, $F_1(z)=\vartheta_4(z)$, $\widetilde F_0(z)=-\vartheta_4(z)$, and $\widetilde F_1(z)=\vartheta_1(z)$. The reference-state arguments are $q_{\ell i}=s_{\ell+i-1}+\xi_i$ for $1\le i\le n$, and $q_{\ell,n+j}=t_{\ell+n+1-j}-\xi_{n+j}$ for $1\le j\le n$. The local weights are $W_{ab;cd}(z)=\langle ab|R_{\rm XYZ}(z)|cd\rangle$, with the auxiliary index first. The sum runs over all values $0,1$ of the auxiliary bits $\alpha_{j,i}$, $1\le j\le n$, $0\le i\le N$, and physical bits $\sigma_{j,i}$, $0\le j\le n$, $1\le i\le N$. The index $\ell'$ labels the Fourier heights of the left Bethe state, while $\ell$ is the fixed height of the reference ket. The Vandermonde cancellation permits $\mathcal D_*$ to be evaluated directly in the homogeneous limit $\xi_i\to0$.

The Bethe vectors $|\bar u\rangle_\nu$ and ${}_\nu\langle\bar u|$ depend
on the gauge parameters $(s,t)$, or equivalently $x=(s+t+1)/2$ and
$y=(s-t)/2$. For a nondegenerate transfer-matrix eigenvalue, a change
of gauge merely rescales the left and right Bethe vectors, leaving the
normalized overlap $W_B$ invariant. For a regular branch with a nonzero
product-reference cofactor, the gauge dependence of $\phi_2^{(\nu)}$
factorizes as
\begin{equation}\label{eq:xyz-phi2-gauge}
\phi_2^{(\nu)}(\bar u;x,y)=\widetilde\phi_2^{(\nu)}(\bar u)
 e^{2\pi i\widehat\nu y}\prod_{j=1}^n\theta_1(y+u_j-\eta/2)^2 ,
\end{equation}
where $\widetilde\phi_2^{(\nu)}(\bar u)$ is completely independent of $x$ and $y$. In practice, one can therefore evaluate $\phi_2^{(\nu)}$ via \eqref{eq:xyz-phi2} in any convenient regular gauge where $\prod_j\theta_1(y+u_j-\eta/2)\ne 0$ and divide out $e^{2\pi i\widehat\nu y}\prod_j\theta_1(y+u_j-\eta/2)^2$ to obtain the universal scalar $\widetilde\phi_2^{(\nu)}(\bar u)$.

\begingroup
\providecommand{\ket}[1]{\lvert #1\rangle}
\providecommand{\bra}[1]{\langle #1\rvert}
\subsection{Two-site boundary overlaps}\label{sec:xyz-kboundary}\label{ev:sec:results}

In the basis $0=\uparrow$, $1=\downarrow$, with $h=\eta/2$, we construct the two-site boundary ket and its algebraic dual from the same reflection matrix~\cite{qianzhang},
\begin{equation}\label{eq:xyz-k-state}
 \begin{aligned}
  \ket{B}&=\ket b^{\otimes n},&
  \ket b&=\sum_{\alpha,\beta=0}^1 [\mathsf K_b(-h)\sigma^y]_{\alpha\beta}\ket{\alpha\beta},\\
  \bra{B}&=\bra b^{\otimes n},&
  \bra b&=\sum_{\alpha,\beta=0}^1
  [\sigma^y\mathsf K_b(-h)]_{\alpha\beta}\bra{\alpha\beta},
 \end{aligned}
\end{equation}
with four boundary parameters entering through
\begin{equation}\label{eq:xyz-k-matrix}
 \mathsf K_b(v)=\frac{\alpha_0 I}{\theta_1(v)}
 +\frac{\alpha_z\sigma^z}{\theta_2(v)}
 +\frac{\alpha_y\sigma^y}{\theta_3(v)}
 +\frac{\alpha_x\sigma^x}{\theta_4(v)} .
\end{equation}
The integrable boundary condition imply
\begin{equation}\label{ev:boundary-reflection}
 t(v)\ket{B}=t(-v)\ket{B},\qquad
 \bra{B}t(v)=\bra{B}t(-v).
\end{equation}
Together with invariance under translation by two sites, these relations imply that a nonzero overlap requires
momentum $0$ or $\pi$ and $\Lambda_\nu(-v)=\Lambda_\nu(v)$.

\paragraph{Bethe roots.}
We now specialize Eq.~\eqref{eq:xyz-pairweight} to the two-site boundary states
\eqref{eq:xyz-k-state} in the homogeneous chain at $\nu=0$, with $Q\ge3$
and $\tau\in i\mathbb R_{>0}$. Let $\bu=(u_1,\ldots,u_n)$ be a solution
of the Bethe equations~\eqref{eq:xyz-bae}, and define the Baxter function
$q(v)=\prod_{i=1}^n\theta_1(v-u_i)$.

A Bethe root $u$ is \emph{reflection-fixed} if
$-u\equiv u\pmod{\mathbb Z+\tau\mathbb Z}$, or equivalently if
$2u\in\mathbb Z+\tau\mathbb Z$. We represent the four inequivalent fixed points by
$(f_1,f_2,f_3,f_4)=(0,1/2,(1-\tau)/2,\tau/2)$.
For the determinant formula, we consider the following reflection-symmetric
configurations of Bethe roots,
\begin{equation}\label{ev:roots}
\begin{aligned}
 \bu&=(z_1,\ldots,z_r,-z_1,\ldots,-z_r,u_{2r+1},\ldots,u_n),\\
 (u_{2r+1},\ldots,u_n)&=\begin{cases}
 (),&N=4m,\\
 (f_\mu)\ \text{or}\ (f_\mu,f_3,f_4),&N=4m+2,
 \end{cases}\\
 &\qquad \mu\in\{1,2\},\qquad 2r+k_F=n.
\end{aligned}
\end{equation}
Here $k_F\in\{0,1,3\}$ is the number of reflection-fixed roots and $()$ denotes
the empty tuple. The set of fixed roots is $\FF=\{u_{2r+j}:1\le j\le k_F\}$,
and their labels form the set $J_F=\{j\in\{1,2,3,4\}:f_j\in\FF\}$.
Since the paired
roots cancel in the sum rule~\eqref{eq:xyz-fourier-lift}, the above representatives
give $k=2\sum_{j\in J_F} f_j$ and $\widehat\nu=0$. For $k_F=3$, the representative
$f_3=(1-\tau)/2$ is chosen to preserve the zero Fourier sector, since replacing
it by $(1+\tau)/2$ shifts $\widehat\nu$ from $0$ to $2$.

We consider a nondegenerate common eigenstate of the transfer matrices with \(D_0\neq0\) satisfying the selection rule \(\Lambda_0(-v)=\Lambda_0(v)\). For regularity, we require that the roots are distinct and closed under complex conjugation modulo the elliptic periods, with \(u_i-u_j\not\equiv\pm\eta\) for \(i\neq j\) and \(q(h)q(-h)\det G\neq0\). Throughout the derivation, we assume regular gauge parameters and nonvanishing denominators.

\paragraph{Boundary factors.}
The projections onto the four Bell states are
\begin{equation}\label{eq:bell-dict}
 \beta_1=\frac{b_{01}-b_{10}}{\sqrt2},\quad
 \beta_2=\frac{b_{01}+b_{10}}{\sqrt2},\quad
 \beta_3=\frac{b_{00}+b_{11}}{\sqrt2},\quad
 \beta_4=\frac{b_{00}-b_{11}}{\sqrt2}.
\end{equation}
Solving \eqref{eq:xyz-k-state} for the coefficients of \eqref{eq:xyz-k-matrix}
and using $\det(\alpha I+\boldsymbol v\cdot\boldsymbol\sigma)=\alpha^2-\boldsymbol v^2$ gives
\begin{equation}\label{eq:xyz-k-polynomial}
 \det\mathsf K_b(v)=\frac12\sum_{j=1}^4(-1)^j\beta_j^2
      \frac{\theta_j(h)^2}{\theta_j(v)^2},
 \qquad
 \cP_b=\prod_{a=1}^{r}\det\mathsf K_b(z_a)\prod_{j\in J_F}\beta_j .
\end{equation}
By \eqref{eq:xyz-k-state}, the coefficients of $\bra b$ in the same Bell basis are
$(\beta_1,-\beta_2,\beta_3,-\beta_4)$. Thus each pair contributes the same determinant
to the two amplitudes, while each fixed root $f_j$ contributes a relative sign $(-1)^{j+1}$.

\paragraph{Overlap formula.}
In the homogeneous chain, the driving term in \eqref{eq:xyz-gaudin} is
$\partial_v\log[a(v)/d(v)]=N\mathfrak d(v)$, where
$\mathfrak d(v)=\zeta(v+h)-\zeta(v-h)$ and
$\zeta(v)=\theta_1'(v)/\theta_1(v)$.
In the ordering of Eq.~\eqref{ev:roots}, $u_a=z_a$ and $u_{r+a}=-z_a$.
We index the fixed roots by their positions $j=1,\ldots,k_F$ in the
last part of $\bu$. For $a,b=1,\ldots,r$ and $i,j=1,\ldots,k_F$,
Eq.~\eqref{eq:xyz-gaudin} gives
\begin{subequations}\label{eq:xyz-fixed}
\begin{equation}\label{eq:xyz-gaudin-entries}
\begin{aligned}
(A_g)_{ab}&=G_{ab}=-\delta_{ab}\biggl[N\mathfrak d(z_a)+\sum_{\ell=1}^{n}K(z_a-u_\ell)\biggr]+K(z_a-z_b),\\[3pt]
(B_g)_{ab}&=G_{a,r+b}=K(z_a+z_b),\\[3pt]
C_{aj}&=G_{a,2r+j}=K(z_a-u_{2r+j}),\\[3pt]
(G_F)_{ij}&=G_{2r+i,2r+j}=-\delta_{ij}\biggl[N\mathfrak d(u_{2r+i})+\sum_{\ell=1}^{n}K(u_{2r+i}-u_\ell)\biggr]+K(u_{2r+i}-u_{2r+j}).
\end{aligned}
\end{equation}
Both $\mathfrak d$ and the kernel $K$ in Eq.~\eqref{eq:xyz-gaudin-kernel} are even and elliptic.
Since $2u_{2r+j}\in\mathbb Z+\tau\mathbb Z$ for every fixed root,
$K(-z_a-u_{2r+j})=K(z_a+u_{2r+j})=K(z_a-u_{2r+j})$.
Thus the same $r\times k_F$ matrix $C$ couples both members of each pair
to the fixed roots, and the Gaudin matrix takes the block form
\begin{equation}\label{eq:xyz-gaudin-pair-order}
 G=\begin{pmatrix}
 A_g&B_g&C\\
 B_g&A_g&C\\
 C^{\mathsf T}&C^{\mathsf T}&G_F
 \end{pmatrix}.
\end{equation}
Let $e_\ell$ denote the standard basis vectors in the space of root indices.
For each pair, the normalized sum $(e_a+e_{r+a})/\sqrt2$ couples to the fixed roots
with entries $\sqrt2\,C_{aj}$, while the difference $(e_a-e_{r+a})/\sqrt2$
has zero coupling. The fixed-root vectors $e_{2r+j}$ are invariant under reflection.
In this basis, $G$ is block diagonal with
\begin{equation}\label{eq:xyz-gaudin-parity}
 G^+=\begin{pmatrix}
 A_g+B_g&\sqrt2\,C\\
 \sqrt2\,C^{\mathsf T}&G_F
 \end{pmatrix},
 \qquad G^-=A_g-B_g.
\end{equation}
Each pair contributes one vector to each block, whereas all $k_F$ fixed roots contribute exclusively to $G^+$. Hence
\begin{equation}\label{eq:xyz-gaudin-factor}
 \det G=\det G^+\det G^-,
 \qquad \dim G^+=r+k_F,\qquad \dim G^-=r,
\end{equation}
\end{subequations}
where empty determinants and products equal one.

Define
\begin{equation}\label{ev:qp}
 \begin{aligned}
 q_p(v)&=\prod_{a=1}^r\theta_1(v-z_a)\theta_1(v+z_a),
 &\sigma_F&=\prod_{j\in J_F}(-1)^{j+1},\\
 q_*(v)&=q_p(v)\prod_{j\in J_F}\theta_j(v),
 &U(v)&=\frac{\theta_1(v+\eta)\theta_1(v-\eta)}{\theta_1(v)^2}.
 \end{aligned}
\end{equation}
The cyclic height average
\begin{equation}\label{ev:star}
 s_*=\frac1Q\sum_{\ell=0}^{Q-1}
 \frac{\theta_1(w+\ell\eta)^N}{q_*(w+\ell\eta-h)q_*(w+\ell\eta+h)}
\end{equation}
is independent of $w$ away from poles, as proved in \eqref{ev:partial-fractions}--\eqref{ev:rs}. Denote by $s_q$ the same expression
with $q_*$ replaced by $q$. With $H_j=\frac{\rho_R\theta_j(h)^2}{2\theta_1'(0)}$ and
$(\epsilon_0,\epsilon_1,\epsilon_3)=(1,-1,1)$, the normalized boundary overlap is
\begin{gather}
 \displaystyle
 W_B=\frac{\langle B|\bu\rangle_0\,{}_0\langle\bu|B\rangle}{D_0}
 =\Gamma_0(\bu)\,\cP_b^2\,\frac{\det G^+}{\det G^-}\,,
 \label{eq:xyz-k-weight}\\[-2pt]
 \Gamma_0(\bu)=\frac{\sigma_F\epsilon_{k_F}}{s_*}
 \prod_{j\in J_F}H_j\prod_{a=1}^r\frac{1}{U(2z_a)} .
 \label{eq:xyz-k-gamma}
\end{gather}
Since the pairing is algebraic,
$W_B$ need not be real or positive.
The normalized overlap remains valid even when $\mathcal D_*=0$ in Eq.~\eqref{eq:xyz-phi2},
since the explicit evaluation of $\phi_2^{(0)}$ is unnecessary.

To exhibit the three different pairing cases, write
\begin{equation}\label{ev:pairfactor}
 \mathcal B_r(b)=\prod_{a=1}^{r}\frac{[\det\mathsf K_b(z_a)]^2}{U(2z_a)},
 \qquad \mathcal D=\frac{\det G^+}{s_q\det G^-}.
\end{equation}
For $N=4m$, all Bethe roots form $m$ reflection pairs. In this case,
$s_*=s_q$ and \mbox{$\dim G^+=\dim G^-=m$},
thus
\begin{equation}\label{ev:paired}
 W_B=\mathcal B_m(b)\,\mathcal D .
\end{equation}
For $N=4m+2$, two configurations are possible. With one fixed root and $m$
reflection pairs, we have $s_*=s_q$, with $\dim G^+=m+1$ and $\dim G^-=m$.
With three fixed roots and $m-1$ reflection pairs, we have
$s_*=-e^{-\pi i\tau}s_q$, with $\dim G^+=m+2$ and $\dim G^-=m-1$.
The corresponding overlaps are
\begin{align}
 W_B&=-\sigma_F H_{\mu}\beta_{\mu}^2\,\mathcal B_m(b)\,\mathcal D ,
 && k_F=1,\label{ev:single}\\
 W_B&=-\sigma_F e^{\pi i\tau}\mathcal B_{m-1}(b)
 \prod_{j\in J_F}\bigl(H_j\beta_j^2\bigr)\mathcal D ,
 && k_F=3,\quad m\ge1.\label{ev:triple}
\end{align}

\paragraph{Evaluation by replacing one column.}
An equivalent expression for the normalized overlap can be obtained by
eliminating the cyclic height summation in Eq.~\eqref{ev:star}.
Let $v$ be a representative of the Bethe roots in the ordered list$(z_1,\ldots,z_r,u_{2r+1},\ldots,u_n)$,
we define $d_v=2$ if $v$ represents a reflection pair $\{v,-v\}$ and
$d_v=1$ if $v$ is a reflection-fixed root. Introducing
\begin{equation}\label{ev:residue-direct}
\rho_v=\frac{\theta_1(v+h)^N}{q'(v)q(v+\eta)}, \quad \mathbf w=\bigl( \underbrace{\sqrt{2},\ldots,\sqrt{2}}_{r}, \underbrace{1,\ldots,1}_{k_F} \bigr)^{\mathsf T},\quad 
c^2=\frac{s_*}{s_q}=
 \begin{cases}
  1,& k_F=0,1,\\
  -e^{-\pi i\tau},& k_F=3,
 \end{cases}
\end{equation}
we denote by $G^+_{[v]}$ the matrix obtained from $G^+$ by replacing the
column corresponding to $v$ with $\mathbf w$. For any representative
satisfying $\rho_v\ne0$, the normalized overlap is
\begin{equation}\label{ev:direct-reduced}
 \displaystyle
 W_B=-\frac{2\mathcal A_b}{\sqrt{d_v}\,\rho_v}\,
 \frac{\det G^+_{[v]}}{\det G^-},\qquad
 \mathcal A_b=\frac{\sigma_F\epsilon_{k_F}}{c^2}\,\mathcal B_r(b)
 \prod_{j\in J_F}H_j\beta_j^2 .
\end{equation}
When all Bethe roots are paired, the common factor $\sqrt{2}$ can be
cancelled by replacing the corresponding column with a vector of ones.
For $k_F=3$, the choice $v=f_4$ is particularly convenient for the
trigonometric limit discussed in Appendix~\ref{sec:xyz-k-xxz}.

\subsection{Proof of the overlap formula}\label{ev:sec:proof}
We now present the derivation of the normalized boundary overlap formulas
\eqref{eq:xyz-k-weight}--\eqref{eq:xyz-k-gamma} and \eqref{ev:direct-reduced}.
In subsection~\ref{ev:sec:residues}, we establish a residue identity and use
Cramer's rule to prove the equivalence of the two expressions.
In subsection~\ref{ev:sec:balanced-paths}, we determine the dependence of the
overlaps on the boundary parameters and relate the cyclic solid-on-solid (SOS)
scalar product to the Bethe norm $D_0$.
In subsection~\ref{ev:sec:alternating-path}, we evaluate the boundary amplitudes
along an alternating height path in terms of a reflecting-end determinant.
Finally, in subsection~\ref{ev:sec:gaudin-reduction}, we reduce this determinant
to the even Gaudin block $G^+$, thereby obtaining the scalar prefactor
$\Gamma_0(\bu)$ and the determinant ratio $\det G^+/\det G^-$.

\subsubsection{Residue identity and column replacement}\label{ev:sec:residues}
Using the Jacobi theta-function identities, the Baxter function $q(x)$ and the
function $q_*(x)$ defined in Eq.~\eqref{ev:qp} are related by a
spectral-parameter-independent constant $c$,
\begin{equation}\label{ev:baxter-products}
 q(x)=q_p(x)q_F(x)=c\,q_*(x),\qquad
 q_F(x)=\prod_{j\in J_F}\theta_1(x-f_j).
\end{equation}
Here $c^2=1$ for $k_F=0,1$ and $c^2=-e^{-\pi i\tau}$ for $k_F=3$, since
$\theta_1(x-f_3)\theta_1(x-f_4)=i e^{-\pi i\tau/2}\theta_3(x)\theta_4(x)$.

In the homogeneous limit with $\nu=0$, the Bethe equations~\eqref{eq:xyz-bae}
can be rewritten in terms of the Baxter function $q(x)$ as
\begin{equation}\label{ev:root-equation}
 \theta_1(u_i+h)^N q(u_i-\eta)+\theta_1(u_i-h)^N q(u_i+\eta)=0 .
\end{equation}
Let us define the auxiliary function $\mathcal R(x)=q(x-h)q(x+h)/\theta_1(x)^N$.
Under the regularity conditions stated after Eq.~\eqref{ev:roots}, we have
$q'(u_i)\neq0$, $q(u_i\pm\eta)\neq0$ and $\theta_1(u_i\pm h)\neq0$.
Consequently, $1/\mathcal R(x)$ has simple poles at $a_i=u_i+h$ and
$b_i=u_i-h$, with residues
\begin{equation}\label{ev:root-residues}
 \frac{1}{\mathcal R'(a_i)} =\frac{\theta_1(u_i+h)^N}{q'(u_i)q(u_i+\eta)}
 =\rho_i,\quad 
 \frac{1}{\mathcal R'(b_i)} =\frac{\theta_1(u_i-h)^N}{q'(u_i)q(u_i-\eta)}
 =-\rho_i,
\end{equation}
where $\rho_i$ denotes the expression in Eq.~\eqref{ev:residue-direct}
evaluated at $v=u_i$, and the last equality follows from the Bethe
equations~\eqref{ev:root-equation}.

For the root configurations in Eq.~\eqref{ev:roots}, the sum
rule~\eqref{eq:xyz-fourier-lift} implies $2\sum_{i=1}^{n}u_i\in\mathbb Z$,
ensuring that $1/\mathcal R(x)$ is elliptic. Since
$\zeta(x)=\theta_1'(x)/\theta_1(x)$ has a simple pole at the origin with
unit residue, subtracting the contributions of the above poles leaves an
elliptic function without poles, which is necessarily constant. We therefore
obtain the partial fraction expansion
\begin{equation}\label{ev:partial-fractions}
 \frac{1}{\mathcal R(x)}
 =s_q+\sum_{i=1}^{n}
 \frac{\zeta(x-u_i-h)-\zeta(x-u_i+h)}{\mathcal R'(u_i+h)}.
\end{equation}
To determine the constant $s_q$, we average Eq.~\eqref{ev:partial-fractions}
over $x=w+\ell\eta$, with $\ell=0,\ldots,Q-1$. Since $2h=\eta$,
$Q\eta=2P$ and $\zeta(x+1)=\zeta(x)$, the two terms involving $\zeta$
cancel after summation, the remaining constant is precisely $s_q$ defined
after Eq.~\eqref{ev:star}. Finally, setting $x=0$ in Eq.~\eqref{ev:partial-fractions} and using the
oddness of $\zeta(x)$, we obtain an explicit expression for $s_q$.
Together with the relation $q(x)=c\,q_*(x)$ in Eq.~\eqref{ev:baxter-products},
this yields
\begin{equation}\label{ev:rs}
 s_*=c^2s_q,\qquad
 s_q=\sum_{i=1}^{n}
 \frac{\theta_1(u_i+h)^N\mathfrak d(u_i)}{q'(u_i)q(u_i+\eta)}.
\end{equation}
Using the partial fraction expansion~\eqref{ev:partial-fractions} and the
definition of the Gaudin kernel~\eqref{eq:xyz-gaudin-kernel}, we obtain
\begin{equation}\label{ev:finite-parts-kernel}
 \lim_{\delta\to0}
 \left[
 \frac{1}{\mathcal R(a_i+\delta)}
 +\frac{1}{\mathcal R(b_i+\delta)}
 \right]
 =2s_q+\sum_{j=1}^{n}K(u_i-u_j)\rho_j,
\end{equation}
where the diagonal contribution is $K(0)\rho_i=-2\zeta(\eta)\rho_i$. On the other hand, directly expanding $1/\mathcal R(x)$ around the two poles gives
\begin{equation}\label{ev:finite-parts}
 -\rho_i\left(
 \frac{\mathcal R''(a_i)}{2\mathcal R'(a_i)}
 -\frac{\mathcal R''(b_i)}{2\mathcal R'(b_i)}
 \right)
 =\rho_i\left[
 N\mathfrak d(u_i)+\sum_{j=1}^{n}K(u_i-u_j)
 \right],
\end{equation}
the terms containing $q''(u_i)/q'(u_i)$ cancel in the difference.
Introducing the column vectors $\boldsymbol{\rho}=(\rho_1,\ldots,\rho_n)^{\mathsf T}$
and $\mathbf{1}=(1,\ldots,1)^{\mathsf T}$, equating the two expressions and
using the Gaudin matrix~\eqref{eq:xyz-gaudin} gives
\begin{equation}\label{ev:gid}
 G\boldsymbol\rho=-2s_q\mathbf1 .
\end{equation}
Thus $s_q\ne0$, since $\det G\ne0$ and the residue vector $\boldsymbol{\rho}$ is nonzero. 

Following the root ordering in Eq.~\eqref{ev:roots}, we decompose
$\boldsymbol{\rho}$ into three column vectors,
\begin{equation}\label{ev:residue-blocks} \boldsymbol{\rho}_1=(\rho_1,\ldots,\rho_r)^{\mathsf T}, \qquad
 \boldsymbol{\rho}_2=(\rho_{r+1},\ldots,\rho_{2r})^{\mathsf T},\qquad
 \boldsymbol{\rho}_F=(\rho_{2r+1},\ldots,\rho_n)^{\mathsf T}.
\end{equation}
Using the block decomposition of the Gaudin matrix in
Eq.~\eqref{eq:xyz-gaudin-pair-order}, we subtract the second block row
of Eq.~\eqref{ev:gid} from the first to obtain
\begin{equation}\label{ev:residue-odd}
 G^-(\boldsymbol{\rho}_1-\boldsymbol{\rho}_2)=0.
\end{equation}
Since $\det G^-\ne0$, we obtain $\boldsymbol{\rho}_1=\boldsymbol{\rho}_2$,
thus the residues associated with each reflection pair are identical. Adding the first two block rows and dividing by $\sqrt2$, while retaining
the third block row, yields
\begin{equation}\label{ev:residue-even}
 \underbrace{\begin{pmatrix}
 A_g+B_g&\sqrt2\,C\\
 \sqrt2\,C^{\mathsf T}&G_F
 \end{pmatrix}}_{G^+}
 \underbrace{\begin{pmatrix}
 \sqrt2\,\boldsymbol{\rho}_1\\
 \boldsymbol{\rho}_F
 \end{pmatrix}}_{\boldsymbol{\rho}^+}
 =-2s_q
 \underbrace{\begin{pmatrix}
 \sqrt2\,\mathbf{1}_r\\
 \mathbf{1}_{k_F}
 \end{pmatrix}}_{\mathbf w},
\end{equation}
where $\mathbf{1}_m$ denotes the $m$-dimensional column vector of ones.
Equivalently, $G^+\boldsymbol{\rho}^+=-2s_q\mathbf w$, with
$\rho_v^+=\sqrt{d_v}\rho_v$ and $\mathbf w$ defined in Eq.~\eqref{ev:residue-direct}. Applying Cramer's rule to the component corresponding to $v$, we obtain
\begin{equation}\label{ev:cramer}
 \frac{\det G^+}{s_q\det G^-}=
 -\frac{2}{\sqrt{d_v}\rho_v}\,
 \frac{\det G^+_{[v]}}{\det G^-},
\end{equation}
this proves the equivalence of \eqref{ev:direct-reduced} and
\eqref{ev:paired}--\eqref{ev:triple}.

\subsubsection{Projection onto balanced height paths}\label{ev:sec:balanced-paths}
Since $\ket{B}=\ket{b}^{\otimes n}$, both $ {}_0\langle\bu|B\rangle$ and
$(\ket{B})^{\mathsf T}\ket{\bu}_0$ are homogeneous polynomials of degree $n$
in the four components $b_{00},b_{01},b_{10},b_{11}$ of the two-site state $\ket{b}$.
To determine these polynomials up to overall multiplicative constants,
we examine their common zeros as functions of the boundary parameters.
As proved in Appendix~\ref{ev:app:zero}, each reflection pair $\{z_a,-z_a\}$
contributes a quadratic factor $\det\mathsf K_b(z_a)$.
Each reflection-fixed root $f_j\in\FF$ contributes the corresponding linear
factor $\beta_j$ defined in Eq.~\eqref{eq:bell-dict}.
Since $2r+k_F=n$, these factors exhaust the polynomial degree, and the entire
boundary dependence is captured by $\cP_b$ in Eq.~\eqref{eq:xyz-k-polynomial}.

Taking into account the relative sign $\sigma_F$ arising from the algebraic
boundary bra defined in Eq.~\eqref{eq:xyz-k-state}, we obtain
\begin{equation}\label{ev:amplitudes} {}_0\langle\bu|B\rangle=\alpha_{\rm L}\cP_b,\qquad
 (\ket{B})^{\mathsf T}\ket{\bu}_0=\alpha_{\rm R}\cP_b,\qquad
 \langle B|\bu\rangle_0=\sigma_F\alpha_{\rm R}\cP_b,
\end{equation}
where $\alpha_{\rm L}$ and $\alpha_{\rm R}$ are independent of the boundary parameters.
Substituting Eq.~\eqref{ev:amplitudes} into Eq.~\eqref{eq:xyz-pairweight} gives
\begin{equation}\label{ev:boundary-normalization}
 W_B=\sigma_F\frac{\alpha_{\rm L}\alpha_{\rm R}}{D_0}\cP_b^2.
\end{equation}
It therefore remains to determine the overall normalization
$\alpha_{\rm L}\alpha_{\rm R}/D_0$. For this purpose, we use the
solid-on-solid (SOS) representation of the transfer matrix.

Introduce the auxiliary parameters $S$, $\tilde y\in\mathbb{C}$, and define
$\varpi_j=\theta_2(S+j\eta)$ for $j\in\mathbb Z$. Since $Q\eta=2P$,
we have $\varpi_{j+Q}=\varpi_j$. We choose $S$ and $\tilde y$ such that
$\varpi_j\ne0$ for $j=0,\ldots,Q-1$ and $\theta_1(\tilde y)\ne0$.

A height path is a sequence of integers $(\ell_0,\ell_1,\ldots,\ell_N)$
with initial height $\ell_0=\ell$, where $0\leq\ell<Q$.
At each site, the height increases or decreases by one.
A path is balanced if $\ell_N=\ell_0$, which requires exactly $n$ upward
and $n$ downward steps for $N=2n$. Denoting the positions of the downward steps by $X=\{x_1<\cdots<x_n\}$,
each balanced path is uniquely specified by $I=(\ell,X)$, with
\begin{equation}\label{ev:path-heights}
 \epsilon_i=
 \begin{cases}
 +1,&i\notin X,\\
 -1,&i\in X,
 \end{cases}
 \qquad
 \ell_i=\ell+\sum_{p=1}^{i}\epsilon_p.
\end{equation}
For each balanced path $I$, we define the corresponding product state
and scalar weight by
\begin{equation}\label{ev:path-data}
 \begin{aligned}
 V_I(\tilde y)&=\bigotimes_{i=1}^{N}\phi(S+\ell_{i-1}\eta+\epsilon_i\tilde y),\\
 D_I&=\prod_{i=1}^{N}\varpi_{\ell_i}=\prod_{j=1}^{n}\varpi_{d_j}\varpi_{d_j+1},
 \qquad d_j=\ell_{x_j}=\ell+x_j-2j.
 \end{aligned}
\end{equation}
Here $d_j$ denotes the height reached after the $j$th downward step,
and the second equality for $D_I$ follows because a balanced path crosses
each edge equally often in both directions.

A related chiral coordinate Bethe ansatz for the periodic $XYZ$ chain at roots of unity is described in~\cite{BaxterCoord}.
Using the scattering function $f(u,v)$ defined in Eq.~\eqref{eq:xyz-building},
the coordinate wavefunction is
\begin{equation}\label{ev:coord}
 a_I(\bu)=\sum_{\pi\in S_n}
 \prod_{r<t}f(u_{\pi(r)},u_{\pi(t)})
 \prod_{r=1}^{n}g(x_r,d_r;u_{\pi(r)}),
\end{equation}
where
\begin{equation}\label{ev:coordinate-factor}
 g(i,d;v)=\theta_1(v+h)^{i-1}\theta_1(v-h)^{N-i}
 \frac{\theta_2(S+d\eta-v+h)}{\rho_R\varpi_d\varpi_{d+1}}.
\end{equation}
Let $a_I^\pm=a_I(\pm\bu)$, the vertex--face correspondence and the
nondegeneracy of the corresponding SOS transfer-matrix eigenvalue imply
\begin{equation}\label{ev:projection}
 {}_0\bra{\bu} V_I(\tilde y)=c_{\rm L}^{\rm proj}D_Ia_I^-,\qquad
 (J^{\otimes N}V_I(-\tilde y))^{\mathsf T}\ket{\bu}_0=c_{\rm R}^{\rm proj}D_Ia_I^+,
\end{equation}
where $c_{\rm L}^{\rm proj}$ and $c_{\rm R}^{\rm proj}$ are proportionality
constants that may depend on $S$ and $\tilde y$ but are independent of the height path $I$.
Appendix~\ref{ev:app:project} proves this proportionality and evaluates
the cyclic scalar product
\begin{equation}\label{ev:SOSnorm}
 \HH=\sum_I D_Ia_I^-a_I^+
 =\frac{(-1)^n Q\,q(h)^{4n}\mathcal A\det G}{[\rho_R\theta_1'(0)]^n} ,
\end{equation}
where $\mathcal A=\prod_{i\ne j}f(u_i,u_j)$. The sum runs over all balanced paths
$I=(\ell,X)$, with $\ell=0,\ldots,Q-1$ and $X=\{x_1,\ldots,x_n\}$
satisfying $1\leq x_1<\cdots<x_n\leq N$.

To relate the cyclic scalar product $\HH$ to the Bethe norm $D_0$, we consider
the transfer matrix $\mathsf M(\tilde y)$ obtained by tracing over the $Q$
auxiliary heights, as defined in Appendix~\ref{ev:app:cyclic-fusion}.
Its eigenvalue on the Bethe state $\ket{\bu}_0$ follows from fusion
and is given in Eqs.~\eqref{ev:app:trace-action}--\eqref{ev:app:cyclic-sum}.
Since $q_p(x)$ in Eq.~\eqref{ev:qp} is even and only $\theta_1(x)$ is odd
among the four Jacobi theta functions, Eq.~\eqref{ev:baxter-products} implies
$q(-x)=\sigma_F\epsilon_{k_F}q(x)$ for all root configurations in Eq.~\eqref{ev:roots}.

Alternatively, expanding the auxiliary trace in terms of the local projectors
defined in Eq.~\eqref{ev:app:projectors} gives a sum over closed height paths.
As proved in Appendix~\ref{ev:app:zero}, paths with nonzero winding vanish
upon projection onto the Bethe states. The remaining balanced paths yield
\begin{equation}\label{ev:balanced-trace} {}_0\bra{\bu}\mathsf M(\tilde y)\ket{\bu}_0=\frac{(-1)^n}{\theta_1(\tilde y)^N}
 \sum_I\frac{\bigl({}_0\bra{\bu} V_I(\tilde y)\bigr)
 \bigl((J^{\otimes N}V_I(-\tilde y))^{\mathsf T}\ket{\bu}_0\bigr)}{D_I}.
\end{equation}
Here the factor $(-1)^n$ arises from the $n$ downward steps, while $D_I$
collects the height-dependent denominators of the local projectors.
Substituting Eq.~\eqref{ev:projection} into the above expression and using
Eq.~\eqref{ev:SOSnorm}, we obtain a second expression for the eigenvalue
of $\mathsf M(\tilde y)$. Comparing the two evaluations gives
\begin{equation}\label{ev:fusiontrace} \frac{{}_0\bra{\bu}\mathsf M(\tilde y)\ket{\bu}_0}{D_0}=\frac{\sigma_F\epsilon_{k_F} q(h-\tilde y)q(h+\tilde y) Qs_q}{\theta_1(\tilde y)^N}=\frac{(-1)^n c_{\rm L}^{\rm proj}c_{\rm R}^{\rm proj}\,\HH}{D_0\,\theta_1(\tilde y)^N}.
\end{equation}
Since $\HH\ne0$, substituting Eq.~\eqref{ev:SOSnorm} into Eq.~\eqref{ev:fusiontrace} yields
\begin{equation}\label{ev:projectionconstant}
 \frac{c_{\rm L}^{\rm proj}c_{\rm R}^{\rm proj}}{D_0}=
 \frac{\sigma_F\epsilon_{k_F} q(h-\tilde y)q(h+\tilde y)s_q[\rho_R\theta_1'(0)]^n}{q(h)^{4n}\mathcal A\det G}.
\end{equation}

\subsubsection{Alternating height path and reflecting-end determinant}\label{ev:sec:alternating-path}
To relate $c_{\rm L,R}^{\rm proj}$ to $\alpha_{\rm L,R}$, we consider the
alternating height path with $\ell=0$ and $x_j=2j$, for which
$\ell_{2j-1}=1$, $\ell_{2j}=0$ and $d_j=0$. Equation~\eqref{ev:path-data} then gives
\begin{equation}\label{ev:alternating-state}
\begin{aligned}
 V_I(\tilde y)
 &=\big[\phi(S+\tilde y)\otimes\phi(S+\eta-\tilde y)\big]^{\otimes n}\\
 &=F(S+h,h-\tilde y)^{\otimes n},
\end{aligned}
\end{equation}
where $F(C,x)=\phi(C-x)\otimes\phi(C+x)$.
This is a two-site product state of the form~\eqref{eq:xyz-k-state}.

Since $D_I=(\varpi_0\varpi_1)^n$ cancels the height-dependent denominators
in Eq.~\eqref{ev:coordinate-factor}, extracting the permutation-independent
factors from Eq.~\eqref{ev:coord} gives
\begin{equation}\label{ev:alternating-coordinate}
 D_Ia_I^+=\frac{\cY_n}{\rho_R^n}
 \prod_{j=1}^{n}\theta_1(u_j+h)\theta_1(u_j-h)^{2n-2}\theta_2(S+h-u_j).
\end{equation}
Related determinant representations for domain-wall partition functions with a reflecting end were obtained for the elliptic SOS and eight-vertex models~\cite{filali,yang}.
As derived in Appendix~\ref{ev:app:ref}, the remaining permutation sum admits
the reflecting-end determinant representation
\begin{align}
 \cY_n&=\sum_{\pi\in S_n}\prod_{i<j}f(u_{\pi(i)},u_{\pi(j)})
 \prod_{i=1}^{n}\left[\frac{\theta_1(u_{\pi(i)}+h)}{\theta_1(u_{\pi(i)}-h)}\right]^{2i-2}\notag\\[4pt]
 &=\frac{\det C_{\rm ref}\displaystyle\prod_{j=1}^{n}
 \theta_1(u_j+h)^{2n}\theta_1(u_j-h)^2}
 {\theta_1'(0)^{n(n-1)+r}\Delta_{\rm reg}}.
 \label{ev:reflect}
\end{align}
Following the root ordering in Eq.~\eqref{ev:roots}, we define
\begin{equation}\label{ev:delta-reg}
 \Delta_{\rm reg}=\prod_{i<j}\theta_1(u_i-u_j)
 \prod_{i<j}'\theta_1(u_i+u_j),
\end{equation}
where the prime excludes the $r$ reflection pairs $(i,j)=(a,r+a)$, $a=1,\ldots,r$. Let $d_{\rm ref}(x,v)=\prod_{\epsilon,\delta=\pm1}\theta_1(x+\epsilon h+\delta v)$ and
\begin{equation}\label{ev:ref-coefficients}
 c_i(v)=\left.\frac{1}{(2i-2)!}
 \frac{\partial^{2i-2}}{\partial x^{2i-2}}
 \frac{1}{d_{\rm ref}(x,v)}\right|_{x=0}.
\end{equation}
The $n\times n$ matrix $C_{\rm ref}$ has entries
\begin{equation}\label{ev:ref-entries}
 (C_{\rm ref})_{ij}=
 \begin{cases}
 c_i'(u_j),&r<j\leq 2r,\\
 c_i(u_j),&\text{otherwise},
 \end{cases}
 \qquad i,j=1,\ldots,n,
\end{equation}
where the prime denotes differentiation with respect to $v$.

Write $\Theta=\prod_{i=1}^{n}\theta_2(S+h-u_i)$,
$W_z=\prod_{a=1}^{r}\theta_1(2z_a)^2$, $\delta_3=\mathbf1_{\{k_F=3\}}$
and $\delta_F=\mathbf1_{\{k_F>0\}}$. By the oddness of $\theta_1$, we have
$\prod_{j=1}^{n}\theta_1(u_j\pm h)=(-1)^nq(\mp h)$.
Combining this identity with $q(-h)=\sigma_F\epsilon_{k_F}q(h)$,
we reduce Eq.~\eqref{ev:alternating-coordinate} to
\begin{equation}\label{ev:alternating-wave}
\begin{aligned}
 D_Ia_I^\pm
 &=(-1)^n\rho_R^{-n}q(-h)q(h)^{2n-2}\Theta\,\cY_n\\
 &=(-1)^n\sigma_F\epsilon_{k_F}\rho_R^{-n}q(h)^{2n-1}\Theta\,\cY_n.
\end{aligned}
\end{equation}
The equality $a_I^-=a_I^+$ follows from the reflection symmetry of the
Bethe roots in Eq.~\eqref{ev:roots} and the quasi-periodicity of the
coordinate wavefunction. In particular, for $k_F=3$, since
$-f_3=f_3+\tau-1$ and $-f_4=f_4-\tau$, the corresponding quasi-periodic
factors cancel. For the corresponding two-site state $F(S+h,x)$, substituting
Eq.~\eqref{ev:app:reflecting-boundary} into the boundary polynomial
\eqref{eq:xyz-k-polynomial} gives
\begin{equation}\label{ev:alt}
 \cP_{F(S+h,x)}=\frac{(-1)^{r+\delta_F}e^{\pi i\tau\delta_3}}{2^{k_F/2}}\,
 \frac{q(x)q_p(h)\Theta}{W_z}.
\end{equation}
Here each fixed root $f_\mu$, with $\mu=1,2$, contributes the linear
factor $\beta_\mu(F)=-\theta_1(x-f_\mu)\theta_2(S+h-f_\mu)/\sqrt2$.
For $k_F=3$, the two additional fixed roots contribute
$\beta_3(F)\beta_4(F)=\frac12 e^{\pi i\tau}\prod_{j=3}^{4}\theta_1(x-f_j)\theta_2(S+h-f_j)$. Since $\bra b=(\ket b)^{\mathsf T}(J\otimes J)$, the second projection in
Eq.~\eqref{ev:projection} corresponds to the algebraic boundary bra
associated with $F(S+h,h+\tilde y)$. Comparing the two projections in
Eq.~\eqref{ev:projection} with the boundary amplitudes in
Eq.~\eqref{ev:amplitudes}, we obtain
\begin{equation}\label{ev:coeff-alt}
 \frac{\alpha_{\rm L}\alpha_{\rm R}}{D_0}=
 \frac{c_{\rm L}^{\rm proj}c_{\rm R}^{\rm proj}}{D_0}\,
 \frac{D_I^2a_I^-a_I^+}
 {\sigma_F\,\cP_{F(S+h,h-\tilde y)}\cP_{F(S+h,h+\tilde y)}} .
\end{equation}
The auxiliary parameters $S$ and $\tilde y$ may be chosen such that both
boundary polynomials in Eq.~\eqref{ev:coeff-alt} are nonzero. Once
$\alpha_{\rm L}$ and $\alpha_{\rm R}$ are determined,
Eq.~\eqref{ev:amplitudes} holds also at the zeros of the boundary polynomials.

Substituting Eqs.~\eqref{ev:projectionconstant}, \eqref{ev:alternating-wave}
and~\eqref{ev:alt} into Eq.~\eqref{ev:coeff-alt}, the factors $\Theta^2$
and $q(h-\tilde y)q(h+\tilde y)$ cancel. Using the Gaudin determinant
factorization~\eqref{eq:xyz-gaudin-factor}, we further obtain
\begin{equation}\label{ev:gaudin-ratio-extraction}
 \frac{\cY_n^2}{\det G}
 =\left(\frac{\cY_n}{\det G^+}\right)^2
 \frac{\det G^+}{\det G^-}.
\end{equation}
Consequently, Eq.~\eqref{ev:boundary-normalization} takes the form of
Eq.~\eqref{eq:xyz-k-weight}, with the prefactor
\begin{equation}\label{ev:inter}
\Gamma_0(\bu)
=\sigma_F\frac{\alpha_{\rm L}\alpha_{\rm R}}{D_0}
 \frac{\det G^-}{\det G^+}=\sigma_F C_{k_F}q_F(h)^2
 \frac{s_q\theta_1'(0)^n}{\rho_R^n\mathcal A}
 \left[\frac{\cY_n W_z}{q(h)^2\det G^+}\right]^2,
\end{equation}
where $C_{k_F}=2^{k_F}\epsilon_{k_F}e^{-2\pi i\tau\delta_3}$, giving
$(C_0,C_1,C_3)=(1,-2,8e^{-2\pi i\tau})$.

It remains to evaluate $(\cY_n/\det G^+)^2$ to establish the explicit
expression for $\Gamma_0(\bu)$ in Eq.~\eqref{eq:xyz-k-gamma}.

\subsubsection{Reduction to the even Gaudin block}\label{ev:sec:gaudin-reduction}
For each representative $v\in\{z_1,\ldots,z_r\}\cup\mathcal F$
of the root configurations in Eq.~\eqref{ev:roots},
let $t_v=\mathcal R'(v+h)=-\mathcal R'(v-h)=1/\rho_v$ and
$r_v=\theta_1(v+h)\theta_1(v-h)$, where the equality for $t_v$
follows from Eq.~\eqref{ev:root-residues}.

Let $\wp(x)$ denote the Weierstrass elliptic function with periods
$1$ and $\tau$, defined in terms of the Jacobi theta function by
\begin{equation}\label{ev:wp-definition}
 \wp(x)=-\frac{\mathrm d^2}{\mathrm dx^2}\log\theta_1(x)
 +\frac{\theta_1'''(0)}{3\theta_1'(0)}.
\end{equation}
The function $\wp(x)$ is even and has a double pole at the origin,
with $\wp(x)=x^{-2}+O(x^2)$. We introduce $\wp_j=\wp(u_j+h)$,
$j=1,\ldots,n$. These $n$ values are distinct, since $\wp_i=\wp_j$
for $i\ne j$ would imply either $u_i\equiv u_j$ or
$u_i+u_j\equiv-\eta$ modulo the periods. The former contradicts the
distinctness of the Bethe roots, while the latter, by reflection
symmetry, implies that two roots differ by $\eta$, which is excluded
by the regularity conditions.

Since $\mathcal R(x)$ is an even elliptic function whose only pole
modulo the periods is at the origin and has order $2n$, it admits a
unique representation as a polynomial of degree $n$ in $\wp(x)$.
Its zeros and leading Laurent coefficient at the origin therefore give
\begin{equation}\label{ev:wp-factorization}
 \mathcal R(x)=\kappa\prod_{j=1}^{n}\bigl(\wp(x)-\wp_j\bigr),\qquad
 \kappa=\frac{q(h)q(-h)}{\theta_1'(0)^{2n}}.
\end{equation}

To express the matrix elements of $C_{\rm ref}$ in Eq.~\eqref{ev:ref-entries}
in terms of polynomials in $\wp(x)$, we first use the difference formula
for the Weierstrass elliptic function to obtain
\begin{equation}\label{ev:reciprocal-d}
 \frac{1}{d_{\rm ref}(x,v)}
 =\frac{\theta_1'(0)^4}{\theta_1(x)^4r_v^2}\frac{1}{[\wp(x)-\wp(v+h)][\wp(x)-\wp(v-h)]}.
\end{equation}
Multiplying Eq.~\eqref{ev:reciprocal-d} by $r_v^2$ and expanding the two
factors $[1-\wp(v\pm h)/\wp(x)]^{-1}$ as geometric series in $1/\wp(x)$,
we obtain
\begin{equation}\label{ev:ref-geometric-series}
\begin{aligned}
 \frac{r_v^2}{d_{\rm ref}(x,v)}
 &=\frac{\theta_1'(0)^4}{\theta_1(x)^4\wp(x)^2}
 \frac{1}{\left(1-\dfrac{\wp(v+h)}{\wp(x)}\right)
           \left(1-\dfrac{\wp(v-h)}{\wp(x)}\right)}\\[5pt]
 &=\frac{\theta_1'(0)^4}{\theta_1(x)^4\wp(x)^2}
 \sum_{j=1}^{\infty}\frac{1}{\wp(x)^{j-1}}
 \frac{\wp(v+h)^j-\wp(v-h)^j}{\wp(v+h)-\wp(v-h)}.
\end{aligned}
\end{equation}
We now expand the right-hand side of Eq.~\eqref{ev:ref-geometric-series}
in a Taylor series around $x=0$. Using $\wp(x)^{-1}=x^2+O(x^6)$ and
$\theta_1'(0)^4/[\theta_1(x)^4\wp(x)^2]=1+O(x^2)$, and extracting the
coefficient of $x^{2i-2}$ according to Eq.~\eqref{ev:ref-coefficients},
we obtain
\begin{equation}\label{ev:ref-divided-differences}
r_v^2c_i(v)=\frac{\wp(v+h)^i-\wp(v-h)^i}{\wp(v+h)-\wp(v-h)}+\sum_{j=1}^{i-1}\omega_{ij}
 \frac{\wp(v+h)^j-\wp(v-h)^j}{\wp(v+h)-\wp(v-h)},
\end{equation}
where $\omega_{ij}=[x^{2i-2}]\,\bigl(\theta_1'(0)/\theta_1(x)\bigr)^4\wp(x)^{-j-1}$.
By construction, $\omega_{ii}=1$ and $\omega_{ij}=0$ for $j>i$. To make the row transformation explicit, we introduce
\begin{equation}\label{ev:ref-transformed-entries}
\begin{aligned}
 \widetilde c_i(v)
 &=\frac{1}{r_v^2}
 \frac{\wp(v+h)^i-\wp(v-h)^i}{\wp(v+h)-\wp(v-h)},\\[5pt]
 (\widetilde C_{\rm ref})_{ij}
 &=\begin{cases}
 \widetilde c_i'(u_j),&r<j\leq 2r,\\
 \widetilde c_i(u_j),&\text{otherwise},
 \end{cases}
 \qquad i,j=1,\ldots,n.
\end{aligned}
\end{equation}
Here the prime denotes differentiation with respect to $v$, as in
Eq.~\eqref{ev:ref-entries}. The quotient in the first line is the divided
difference of the monomial $X^i$ at $\wp(v+h)$ and $\wp(v-h)$. Since the coefficients $\omega_{ij}$ are independent of $v$,
Eq.~\eqref{ev:ref-divided-differences} and its derivative give
\begin{equation}\label{ev:ref-row-relations}
 c_i(v)=\sum_{j=1}^{i}\omega_{ij}\widetilde c_j(v),\qquad
 c_i'(v)=\sum_{j=1}^{i}\omega_{ij}\widetilde c_j'(v).
\end{equation}
Comparing Eqs.~\eqref{ev:ref-entries} and~\eqref{ev:ref-transformed-entries},
and using the lower triangular structure of $(\omega_{ij})$ with unit
diagonal, we obtain
\begin{equation}\label{ev:ref-row-factorization}
 C_{\rm ref}=(\omega_{ij})_{i,j=1}^{n}\widetilde C_{\rm ref},
 \qquad
 \det C_{\rm ref}=\det\widetilde C_{\rm ref}.
\end{equation} The rows of $\widetilde C_{\rm ref}$ correspond to the monomials
$X,\ldots,X^n$, we therefore consider polynomials $p(x)=P(\wp(x))$
of degree at most $n$ in $\wp(x)$, modulo constants.

For each reflection pair $\{v,-v\}$, extracting the scalar factor
$1/\{r_v^2[\wp(v+h)-\wp(v-h)]\}$ reduces the ordinary column to
$p(v+h)-p(v-h)$. Differentiation with respect to $v$ yields the
derivative difference $p'(v+h)-p'(v-h)$, together with a multiple of
the ordinary column, which can be eliminated by an elementary column
operation. Since $\widetilde c_i'(-v)=-\widetilde c_i'(v)$, the
additional sign disappears upon squaring the determinant. For a fixed root $f_j$, the two arguments coincide,
$\wp(f_j+h)=\wp(f_j-h)$, and the divided difference reduces by
continuity to $P'(\wp(f_j+h))=p'(f_j+h)/\wp'(f_j+h)$.

\paragraph{The derivative block.}
To isolate the even Gaudin block $G^+$, we replace the monomial basis
$\wp(x),\ldots,\wp(x)^n$ by an alternative polynomial basis. We first
construct $r+k_F$ polynomials for which the ordinary column differences
vanish.

For each representative $w\in\{z_1,\ldots,z_r\}\cup\FF$ of the root
configurations in Eq.~\eqref{ev:roots}, define
\begin{equation}\label{ev:orbit-interpolants}
 L_w(x)=\frac{\mathcal R(x)}{t_w}
 \sum_{\substack{1\leq j\leq n\\u_j\equiv\pm w}}
 \big[\zeta(x-u_j-h)-\zeta(x-u_j+h)\big].
\end{equation}
Here $u_j\equiv\pm w$ denotes equality modulo the elliptic periods $1$
and $\tau$. The sum therefore contains $d_w$ terms.

The zeros of $\mathcal R(x)$ cancel the poles of the sum. By the same
argument as in Eq.~\eqref{ev:wp-factorization}, the even elliptic
function $L_w(x)$ admits the polynomial representation
\begin{equation}\label{ev:lw-expansion}
 L_w(x)=\sum_{i=0}^{n}\lambda_{wi}\wp(x)^i.
\end{equation}
Using Eq.~\eqref{ev:root-residues} and the equality of the residues
within each reflection pair, we obtain $L_w(u_j+h)=1$ for
$u_j\equiv\pm w$ and zero otherwise. Furthermore,
Eq.~\eqref{ev:partial-fractions} gives $\sum_w L_w(x)=1-s_q\mathcal R(x)$.

Taking the corresponding linear combination of the rows of
$\widetilde C_{\rm ref}$ in Eq.~\eqref{ev:ref-transformed-entries}, we obtain
\begin{equation}\label{ev:lw-row}
 \sum_{i=1}^{n}\lambda_{wi}\widetilde c_i(v)
 =\frac{L_w(v+h)-L_w(v-h)}
 {r_v^2[\wp(v+h)-\wp(v-h)]}.
\end{equation}
Since $L_w(z_a-h)=L_w(-z_a+h)=L_w(z_a+h)$, the ordinary columns
vanish. Differentiating Eq.~\eqref{ev:lw-row} at $v=-z_a$ for each reflection pair and
taking the divided-difference limit at each fixed root gives
\begin{equation}\label{ev:lw-columns}
 \sum_{i=1}^{n}\lambda_{wi}(\widetilde C_{\rm ref})_{ij}
 =
 \begin{cases}
  0,&1\leq j\leq r,\\[6pt]
  \displaystyle-\frac{M_{z_a w}}
  {r_{z_a}^2[\wp(z_a+h)-\wp(z_a-h)]},&j=r+a,\\[10pt]
  \displaystyle\frac{M_{u_j w}}
  {r_{u_j}^2\wp'(u_j+h)},&2r<j\leq n,
 \end{cases}
\end{equation}
where $M_{vw}=L_w'(v+h)-L_w'(v-h)$ for $v=z_a$, $a=1,\ldots,r$,
and $M_{vw}=L_w'(v+h)$ for $v\in\FF$. Extracting the column factors
therefore leaves the derivative block $M^{\mathsf T}$.

For representatives $v,w$ in the order inherited from
Eq.~\eqref{ev:roots}, let $T=\operatorname{diag}(t_v)$ and
$E=\operatorname{diag}(I_r,2^{-1/2}I_{k_F})$, where $I_m$ denotes
the $m\times m$ identity matrix. The resulting matrix satisfies
\begin{equation}\label{ev:M}
 M=TEG^+ET^{-1},\qquad \det M=2^{-k_F}\det G^+.
\end{equation}
Indeed, for $u_j\neq v$, the terms proportional to $\zeta(v-u_j)$
cancel in the derivative difference, leaving the Gaudin kernel $K(v-u_j)$.
For $u_j=v$, the contribution from the expansion of $\mathcal R(x)$
around $v+h$ and $v-h$ follows directly from Eq.~\eqref{ev:finite-parts}.
Setting $u_i=v$ and dividing both sides of Eq.~\eqref{ev:finite-parts}
by $-\rho_i\neq0$, we obtain
\begin{equation}\label{ev:regular-part-difference}
 \frac{\mathcal R''(v+h)}{2\mathcal R'(v+h)}
 -\frac{\mathcal R''(v-h)}{2\mathcal R'(v-h)}
 =-N\mathfrak d(v)-\sum_{l=1}^{n}K(v-u_l).
\end{equation}
The two finite contributions from the logarithmic derivatives sum to
$-2\zeta(\eta)=K(0)$, while the reflection partner contributes $K(2v)$
when present.

For a fixed root $v\in\FF$, the evenness and periodicity of $L_w(x)$
imply $L_w'(v-h)=-L_w'(v+h)$. Thus $M_{vw}$ is half the derivative
difference in this case. Combining these results with the Gaudin matrix
in Eq.~\eqref{eq:xyz-gaudin} and its even block in
Eq.~\eqref{eq:xyz-gaudin-parity}, we obtain, for $u_i=v$,
\begin{equation}\label{ev:derivative-entry}
 \frac{t_w}{t_v}M_{vw}
 =\frac{d_v}{2}
 \sum_{\substack{1\leq j\leq n\\u_j\equiv\pm w}}G_{ij}
 =\frac{\sqrt{d_vd_w}}{2}(G^+)_{vw}.
\end{equation}
Since $E_{vv}=\sqrt{d_v/2}$, Eq.~\eqref{ev:M} follows immediately.

\paragraph{Change of polynomial basis.}
After extracting the column factors, Eq.~\eqref{ev:lw-columns} determines
the last $r+k_F$ rows of the transformed matrix. We now construct the
remaining $r$ rows and evaluate the determinant of the complete change
of polynomial basis.

For $a=1,\ldots,r$, let $p_a(x)=P_a(\wp(x))$, where $P_a(X)$ is the
unique polynomial of degree less than $n$ satisfying
$P_a(\wp_j)=\delta_{aj}$ for $j=1,\ldots,n$. Since
$\wp(z_b+h)=\wp_b$ and $\wp(z_b-h)=\wp_{r+b}$, we obtain
\begin{equation}\label{ev:interpolation-differences}
 p_a(z_b+h)-p_a(z_b-h)=\delta_{ab},\qquad a,b=1,\ldots,r.
\end{equation}
Let $S_{\rm pol}$ denote the $n\times n$ matrix of the change of
polynomial basis, whose first $r$ rows are
$\big([X^i]P_a(X)\big)_{i=1}^{n}$ and whose remaining $r+k_F$ rows
are $(\lambda_{wi})_{i=1}^{n}$ defined in Eq.~\eqref{ev:lw-expansion}.
Combining Eqs.~\eqref{ev:lw-columns} and~\eqref{ev:interpolation-differences},
and extracting the corresponding column factors, the matrix
$S_{\rm pol}\widetilde C_{\rm ref}$ reduces to the block triangular form
\begin{equation}\label{ev:polynomial-block}
 \begin{pmatrix}
 I_r & *\\
 0 & M^{\mathsf T}
 \end{pmatrix}.
\end{equation}
Replacing $L_w(x)$ by $p_a(x)$ in Eq.~\eqref{ev:lw-row}, differentiation
produces an additional term proportional to the ordinary column by
Eq.~\eqref{ev:interpolation-differences}, which can be eliminated by an
elementary column operation. Taking the same fixed-root limit as in
Eq.~\eqref{ev:lw-columns}, we obtain
\begin{equation}\label{ev:upper-right-block}
 (*)_{av}=
 \begin{cases}
  p_a'(v+h)-p_a'(v-h),&v=z_b,\\[4pt]
  p_a'(v+h),&v\in\FF.
 \end{cases}
\end{equation}
By block triangularity, the determinant of Eq.~\eqref{ev:polynomial-block}
is independent of this block and equals $\det M=2^{-k_F}\det G^+$ by
Eq.~\eqref{ev:M}.

To evaluate $\det S_{\rm pol}$, we first write the change of polynomial
basis explicitly in the root ordering of Eq.~\eqref{ev:roots},
\begin{equation}\label{ev:polynomial-matrix}
 S_{\rm pol}=
 \begin{pmatrix}
  \big([X^i]P_a(X)\big)_{a,i}\\[3pt]
  \big(\lambda_{z_a,i}\big)_{a,i}\\[3pt]
  \big(\lambda_{u_{2r+j},i}\big)_{j,i}
 \end{pmatrix},
 \qquad
 P_a(X)=\prod_{\substack{\ell=1\\\ell\neq a}}^{n}
 \frac{X-\wp_\ell}{\wp_a-\wp_\ell},
\end{equation}
where $X$ denotes the polynomial variable, $i=1,\ldots,n$,
$a=1,\ldots,r$ and $j=1,\ldots,k_F$. The coefficients $\lambda_{wi}$
are uniquely determined by Eqs.~\eqref{ev:orbit-interpolants}
and~\eqref{ev:lw-expansion}.

Including the constant polynomial as the first element of both bases
leaves the determinant unchanged. The original monomial basis is
$(1,X,\ldots,X^n)$. Under the substitution $X=\wp(x)$, the new ordered
polynomial basis takes the form
\begin{equation}\label{ev:ordered-polynomial-basis}
 \big(1,\,p_1(x),\ldots,p_r(x),\,
 L_{z_1}(x),\ldots,L_{z_r}(x),\,
 L_{u_{2r+1}}(x),\ldots,L_{u_n}(x)\big).
\end{equation}
For each polynomial $P(X)$ in either basis, we form the row
\begin{equation}\label{ev:polynomial-evaluation}
 \big(P(\wp_1),\ldots,P(\wp_n),[X^n]P(X)\big).
\end{equation}
In the monomial basis, the resulting determinant is the Vandermonde
determinant $V_{\wp}=\prod_{i<j}(\wp_j-\wp_i)$. In the new basis, the
corresponding determinant is therefore $V_{\wp}\det S_{\rm pol}$.

Using the identity following Eq.~\eqref{ev:lw-expansion} and
Eq.~\eqref{ev:wp-factorization}, we replace the constant polynomial by
\begin{equation}\label{ev:polynomial-constant}
 1-\sum_w L_w(x)=s_q\mathcal R(x)
 =s_q\kappa\prod_{j=1}^{n}\big(\wp(x)-\wp_j\big).
\end{equation}
Subtracting $p_a(x)$ from $L_{z_a}(x)$ isolates the second member of
each reflection pair, while the fixed-root polynomials already select
their respective interpolation points. Consequently,
\begin{equation}\label{ev:polynomial-determinant}
 V_{\wp}\det S_{\rm pol}
 =\det\begin{pmatrix}
  0&0&0&s_q\kappa\\
  I_r&0&0&0\\
  0&I_r&0&(\lambda_{z_a,n})_a\\
  0&0&I_{k_F}&(\lambda_{u_{2r+j},n})_j
 \end{pmatrix}
 =(-1)^n s_q\kappa.
\end{equation}
Expanding along the first row eliminates the last column, so the
individual coefficients $\lambda_{wi}$ need not be evaluated, we obtain
\begin{equation}\label{ev:basis-determinant}
 \det S_{\rm pol}=(-1)^n\frac{s_q\kappa}{V_{\wp}}.
\end{equation}
Using Eq.~\eqref{ev:ref-row-factorization} and restoring the column
factors extracted in Eqs.~\eqref{ev:lw-row}--\eqref{ev:lw-columns}, we have
\begin{equation}\label{ev:ref-square}
\begin{aligned}
 (\det C_{\rm ref})^2
 &=\left[\frac{\det(S_{\rm pol}\widetilde C_{\rm ref})}
 {\det S_{\rm pol}}\right]^2\\[6pt]
 &=\left[
 \frac{(-1)^r\det M}{\det S_{\rm pol}}
 \prod_{a=1}^r\frac{r_{z_a}^{-4}}{[\wp(z_a+h)-\wp(z_a-h)]^2}
 \prod_{j\in J_F}\frac{r_{f_j}^{-2}}{\wp'(f_j+h)}
 \right]^2\\[6pt]
 &=\frac{V_{\wp}^2(\det G^+)^2}{4^{k_F}s_q^2\kappa^2}
 \prod_{a=1}^r\frac{r_{z_a}^{-8}}{[\wp(z_a+h)-\wp(z_a-h)]^4}
 \prod_{j\in J_F}\frac{r_{f_j}^{-4}}{\wp'(f_j+h)^2}.
\end{aligned}
\end{equation}
Here the second equality follows from the block triangular form in
Eq.~\eqref{ev:polynomial-block}, with each of the $r$ derivative columns
contributing an additional minus sign. The last equality follows from
Eqs.~\eqref{ev:M} and~\eqref{ev:basis-determinant}.

The difference formula for $\wp$ gives
\begin{equation}\label{ev:vandermonde-square}
 V_{\wp}^2=\theta_1'(0)^{2n(n-1)}
 \frac{\prod_{i<j}\theta_1(u_i-u_j)^2\theta_1(u_i+u_j+\eta)^2}
 {\prod_i\theta_1(u_i+h)^{4(n-1)}}.
\end{equation}
We next evaluate the remaining column factors in Eq.~\eqref{ev:ref-square}.
For each fixed root $f_j\in\FF$, write $2f_j=l_j+b_j^{\rm per}\tau$,
with $l_j,b_j^{\rm per}\in\mathbb Z$. Using the Weierstrass difference
formula, the identity $\wp'(x)=-\theta_1'(0)^3\theta_1(2x)/\theta_1(x)^4$
and the quasi-periodicity of the Jacobi theta functions, we obtain
\begin{equation}\label{ev:column-factors}
\begin{aligned}
 \frac{r_{z_a}^{-8}}{[\wp(z_a+h)-\wp(z_a-h)]^4}
 &=\frac{1}{\theta_1'(0)^8\theta_1(\eta)^4\theta_1(2z_a)^4}=\frac{\rho_R^4}{\theta_1'(0)^8\theta_1(2z_a)^4},\\[8pt]
 \frac{r_{f_j}^{-4}}{\wp'(f_j+h)^2}
 &=\frac{\theta_1(f_j+h)^4}
 {\theta_1'(0)^6\theta_1(f_j-h)^4\theta_1(2f_j+\eta)^2}=\frac{\rho_R^2 e^{2\pi i\tau(b_j^{\rm per})^2}}{\theta_1'(0)^6}.
\end{aligned}
\end{equation}
The fixed-root representatives in Eq.~\eqref{ev:roots} give
$(b_1^{\rm per},b_2^{\rm per},b_3^{\rm per},b_4^{\rm per})=(0,0,-1,1)$.
Consequently, $\sum_{j\in J_F}b_j^{\rm per}=0$ and
$\sum_{j\in J_F}(b_j^{\rm per})^2=2\delta_3$.
Substituting Eq.~\eqref{ev:column-factors} into Eq.~\eqref{ev:ref-square}
and using $2r+k_F=n$, we obtain
\begin{equation}\label{ev:ref-square-theta}
 (\det C_{\rm ref})^2
 =\frac{V_{\wp}^2(\det G^+)^2}{4^{k_F}s_q^2\kappa^2}
 \frac{\rho_R^{2n}e^{4\pi i\tau\delta_3}}
 {\theta_1'(0)^{4n+2k_F}W_z^2}.
\end{equation}

Substituting Eq.~\eqref{ev:ref-square-theta} into the square of
Eq.~\eqref{ev:reflect} and using Eqs.~\eqref{ev:delta-reg}
and~\eqref{ev:vandermonde-square}, the factors $\theta_1(u_i-u_j)^2$
cancel, giving
\begin{equation}\label{ev:vandermonde-ratio}
\begin{aligned}
 \frac{V_{\wp}^2}{\Delta_{\rm reg}^2}
 &=\frac{\theta_1'(0)^{2n(n-1)}}
 {\displaystyle\prod_i\theta_1(u_i+h)^{4(n-1)}}
 \frac{\displaystyle\prod_{i<j}\theta_1(u_i+u_j+\eta)^2}
 {\displaystyle\prod_{i<j}'\theta_1(u_i+u_j)^2}\\[6pt]
 &=\frac{\rho_R^{-2r}\theta_1'(0)^{2n(n-1)}}
 {\displaystyle\prod_i\theta_1(u_i+h)^{4(n-1)}}
 \prod_{i<j}'\frac{\theta_1(u_i+u_j+\eta)^2}{\theta_1(u_i+u_j)^2}\\[6pt]
 &=\frac{\rho_R^{-2r}\theta_1'(0)^{2n(n-1)}}
 {\displaystyle\prod_i\theta_1(u_i+h)^{4(n-1)}}
 \frac{\mathcal A}{\displaystyle\prod_{a=1}^{r}U(2z_a)}.
\end{aligned}
\end{equation}
The second equality follows by separating the $r$ reflection pairs satisfying
$u_a+u_{r+a}=0$, whose contribution is $\theta_1(\eta)^{2r}=\rho_R^{-2r}$.
To obtain the last equality, we combine arguments of opposite sign for two
ordinary reflection pairs. For a reflection pair and a fixed root $f_j$,
the corresponding factor is $e^{-4\pi i b_j^{\rm per}\eta}U(z_a-f_j)^2$.
For two distinct fixed roots $f_i,f_j$, it is
$e^{-2\pi i(b_i^{\rm per}+b_j^{\rm per})\eta}U(f_i-f_j)$.
The phases cancel upon multiplication over all fixed roots.

Combining Eqs.~\eqref{ev:reflect}, \eqref{ev:ref-square-theta}
and~\eqref{ev:vandermonde-ratio}, and using
$\kappa=q(h)q(-h)/\theta_1'(0)^{2n}$ from Eq.~\eqref{ev:wp-factorization},
together with $2r+k_F=n$, we obtain
\begin{equation}\label{ev:Y}
\begin{aligned}
 \left(\frac{\cY_n}{\det G^+}\right)^2
 &=\frac{(\det C_{\rm ref})^2}{(\det G^+)^2}
 \frac{\displaystyle\prod_{j=1}^{n}
 \theta_1(u_j+h)^{4n}\theta_1(u_j-h)^4}
 {\theta_1'(0)^{2n(n-1)+2r}\Delta_{\rm reg}^2}\\[6pt]
 &=\frac{\rho_R^{n+k_F}e^{4\pi i\tau\delta_3}q(h)^4\mathcal A}
 {4^{k_F}\theta_1'(0)^{n+k_F}W_z^2s_q^2\displaystyle\prod_{a=1}^{r}U(2z_a)}.
\end{aligned}
\end{equation}
Finally, substituting Eq.~\eqref{ev:Y} into Eq.~\eqref{ev:inter} and using
$q_F(h)^2=c^2\prod_{j\in J_F}\theta_j(h)^2$ and $s_*=c^2s_q$, the remaining
numerical factor simplifies to
$C_{k_F}c^4e^{4\pi i\tau\delta_3}/4^{k_F}=\epsilon_{k_F}/2^{k_F}$.
This proves Eq.~\eqref{eq:xyz-k-gamma} and hence
Eqs.~\eqref{ev:paired}--\eqref{ev:triple}. Equation~\eqref{ev:cramer} then
gives the alternative overlap representation in Eq.~\eqref{ev:direct-reduced}.

%======================================================================
\section{The odd periodic \texorpdfstring{$XYZ$}{XYZ} chain}\label{sec:xyz-odd}
%======================================================================

We now consider the homogeneous periodic $XYZ$ spin-$1/2$ chain of odd length $N=2m+1$. For the one-site product state of~\cite{qianzhang}, we use the same parameter $a$ in the boundary ket and its algebraic dual,
\begin{equation}\label{eq:xyz-odd-boundary}
|B(a)\rangle=(|0\rangle+a|1\rangle)^{\otimes N},
\qquad \langle B(a)|=(\langle0|+a\langle1|)^{\otimes N}.
\end{equation}

Thus $\langle B(a)|=|B(a)\rangle^{\mathsf T}$ and $\langle B(a)|B(a)\rangle=(1+a^2)^N$.
We set $h=\eta/2$ and denote the homogeneous transfer matrix in the site order of subsection~\ref{sec:xyz-odd-sov} by $t(u)$ and its eigenvalue by $\Lambda(u)$. We divide the transfer matrix of Eq.~\eqref{eq:xyz-monodromy} by $\rho_R^N$ and retain the vacuum functions $a(u)$ and $d(u)$ of Eq.~\eqref{eq:xyz-building}.

Translation invariance restricts the overlap to zero momentum. The odd-chain $KT$ relation gives $t(u)|B(a)\rangle=-t(-u)|B(a)\rangle$. Since crossing symmetry implies $t(u)^{\mathsf T}=-t(-u)$ for odd $N$, transposition gives $\langle B(a)|t(u)=-\langle B(a)|t(-u)$. A nonzero overlap therefore requires
\begin{equation}\label{eq:xyz-odd-selection}
\Lambda(-u)=-\Lambda(u).
\end{equation}

For odd $N$, the global spin-flip operators $U_x=(\sigma^x)^{\otimes N}$ and $U_z=(\sigma^z)^{\otimes N}$ commute with the transfer matrix and anticommute with each other. In an isolated doublet with transfer eigenvalue $\Lambda(u)$, let $|\Lambda,\chi\rangle$ and $\langle \Lambda,\chi|$ be the right and left eigenstates of $U_z$ parity $\chi=\pm1$, with parity projector $\Pi_\chi=(I+\chi U_z)/2$. Following \eqref{eq:xyz-pairweight}, we define the normalized boundary overlap for $\langle \Lambda,\chi|\Lambda,\chi\rangle\ne0$ by
\begin{equation}\label{eq:xyz-odd-weight-intro}
 W_{\Lambda,\chi}(a)=
 \frac{\langle B(a)|\Lambda,\chi\rangle\langle \Lambda,\chi|B(a)\rangle}
      {\langle \Lambda,\chi|\Lambda,\chi\rangle}.
\end{equation}
Independent rescalings of the left and right eigenstates cancel in $W_{\Lambda,\chi}(a)$. The boundary states retain the normalization of \eqref{eq:xyz-odd-boundary}.

In subsections~\ref{sec:xyz-odd-sov} and \ref{sec:xyz-odd-hom}, we construct the doublet projector by separation of variables and take its homogeneous limit. The sign $\epsilon=\pm1$ labels the two SoV eigenstates $|\Psi_\Lambda^\epsilon\rangle$, while $\chi$ labels the physical $U_z$ parity. Subsections~\ref{sec:xyz-odd-reference}--\ref{od:sec:proof} give the determinant formula for $W_{\Lambda,\chi}(a)$, reconstruct the boundary polynomial and fix its normalization.

\subsection{SoV eigenstates and the doublet projector}\label{sec:xyz-odd-sov}

We begin with generic site inhomogeneities $\xi_1,\ldots,\xi_N$, satisfying $\xi_i+\eta\notin\mathbb Z+\tau\mathbb Z$ and $\xi_i-\xi_j+r\eta\notin\mathbb Z+\tau\mathbb Z$ for $i\ne j$ and $r=0,\pm1$. The homogeneous limit $\xi_i\to0$ will be taken after constructing the SoV states.

The periodic $XYZ$ transfer matrix has the same construction for even and odd chain lengths. For a chain of length $N$, we define its rescaled form by
\begin{equation}\label{eq:xyz-odd-transfer-definition}
t_N^{\rm XYZ}(u;\bar\xi)=\rho_R^{-N}\operatorname{tr}_0T_{\bar\xi}(u),
\qquad T_{\bar\xi}(u)=\prod_{i=1}^{N}R_{{\rm XYZ},0i}(u-\xi_i),
\end{equation}
in this section we take $N=2m+1$. Let $\mathcal R_{\rm site}$ be the site-reversal operator,
\begin{equation}\label{eq:xyz-odd-site-reversal}
\mathcal R_{\rm site}|s_1,\ldots,s_N\rangle
=|s_N,\ldots,s_1\rangle,\qquad s_i\in\{0,1\},
\end{equation}
and write $\bar\xi^{\rm rev}=(\xi_N,\ldots,\xi_1)$. For the SoV construction we follow~\cite{NiccoliTerras} and use its site order, with transfer matrix
\begin{equation}\label{eq:xyz-odd-transfer-order}
t(u;\bar\xi)
=\mathcal R_{\rm site}\,t_N^{\rm XYZ}(u;\bar\xi^{\rm rev})\,\mathcal R_{\rm site},
\end{equation}
where $\bar\xi=\mathbf 0$ gives $t(u)$. Site reversal leaves both boundary states in \eqref{eq:xyz-odd-boundary} invariant and commutes with $\Pi_\chi$, so the two site orders give the same $W_{\Lambda,\chi}(a)$.

The SoV construction uses the dynamical six-vertex $R$-matrix~\cite{LevyNiccoliTerras}. In the basis $(00,01,10,11)$, it takes the form
\begin{equation}\label{eq:xyz-odd-sos-r}
R_{\rm SOS}(z\mid v)=
\begin{pmatrix}
a_{\rm SOS}(z)&0&0&0\\
0&b_{\rm SOS}(z\mid v)&c_{\rm SOS}(z\mid v)&0\\
0&c_{\rm SOS}(z\mid-v)&b_{\rm SOS}(z\mid-v)&0\\
0&0&0&a_{\rm SOS}(z)
\end{pmatrix},
\end{equation}
where $v$ is the dynamical height and
\begin{equation}\label{eq:xyz-odd-sos-weights}
a_{\rm SOS}(z)=\theta_1(z+\eta),\qquad
b_{\rm SOS}(z\mid v)=\frac{\theta_1(z)\theta_1(v+\eta)}{\theta_1(v)},\qquad
c_{\rm SOS}(z\mid v)=\frac{\theta_1(\eta)\theta_1(v+z)}{\theta_1(v)}.
\end{equation}
The dynamical monodromy matrix is
\begin{equation}\label{eq:xyz-odd-sos-monodromy}
\begin{aligned}
M_0(u\mid v)
={}&R_{{\rm SOS},0N}\!\left(u-\xi_N-h\,\middle|\,v+\eta\sum_{k=1}^{N-1}\sigma_k^z\right)\cdots\\
&\times R_{{\rm SOS},02}\!\left(u-\xi_2-h\mid v+\eta\sigma_1^z\right)
R_{{\rm SOS},01}(u-\xi_1-h\mid v)\\
={}&\begin{pmatrix}A(u\mid v)&B(u\mid v)\\C(u\mid v)&D(u\mid v)\end{pmatrix}_{\!0}.
\end{aligned}
\end{equation}
For a computational spin state $|\mathbf s\rangle=|s_1,\ldots,s_N\rangle$, with $s_i\in\{0,1\}$, set
\begin{equation}\label{eq:xyz-odd-sos-height}
v_{\mathbf s}=-\frac{\eta}{2}\sum_{i=1}^{N}(1-2s_i).
\end{equation}
The projected operators on the spin space are defined by
\begin{equation}\label{eq:xyz-odd-sos-projected}
B_{\rm SOS}(u)|\mathbf s\rangle=B(u\mid v_{\mathbf s}+\eta)|\mathbf s\rangle,\qquad
C_{\rm SOS}(u)|\mathbf s\rangle=C(u\mid v_{\mathbf s}-\eta)|\mathbf s\rangle,
\end{equation}
then the associated antiperiodic dynamical six-vertex transfer matrix is
\begin{equation}\label{eq:xyz-odd-sos-transfer}
\overline{\mathsf t}_{\rm SOS}(u;\bar\xi)=B_{\rm SOS}(u)+C_{\rm SOS}(u),
\end{equation}
where the shifts of $v_{\mathbf s}$ are part of the definition of projected operators.

For the eigenvalue $\Lambda(u;\bar\xi)$ of $t(u;\bar\xi)$, we write $\Lambda_i^\pm=\Lambda(\xi_i\pm h;\bar\xi)$, $a_i=a(\xi_i+h)$, and $d_i=d(\xi_i-h)$, where the vacuum functions $a(u)$ and $d(u)$ are defined in \eqref{eq:xyz-building}. The transfer eigenvalue satisfies the discrete SoV spectral equations
\begin{equation}\label{eq:xyz-odd-sov-spectral}
\Lambda_i^+\Lambda_i^-=a_i d_i,\qquad i=1,\ldots,N,
\end{equation}
together with the product constraint
\begin{equation}\label{eq:xyz-odd-sov-product}
\prod_{i=1}^{N}\Lambda_i^+=\prod_{i=1}^{N}a_i.
\end{equation}
The values $\Lambda_i^-$ are related to $\Lambda_i^+$ by theta-function interpolation. For each binary vector $\mathbf e=(e_1,\ldots,e_N)\in\{0,1\}^N$, we introduce the $N\times N$ interpolation matrix
\begin{equation}\label{eq:xyz-odd-theta}
\Theta^{(\mathbf e)}_{ij}=g_j(\xi_i+h-e_i\eta),
\qquad g_j(x)=\vartheta^{\rm SoV}_{j-1}(x-\bar\xi_0),
\qquad \bar\xi_0=\frac1N\sum_{i=1}^{N}\xi_i.
\end{equation}
In the Jacobi theta convention of section~\ref{sec:xyz-bethe-defs}, the degree-$N$ theta basis is
\begin{equation}\label{eq:xyz-odd-sov-theta-basis}
\begin{aligned}
\vartheta_j^{\rm SoV}(z)
&=\sum_{k\in\mathbb Z}
\exp\!\left[i\pi N\tau(k+\alpha_j)^2
+2\pi iN(k+\alpha_j)\left(z-\tfrac12\right)\right]\\
&=e^{i\pi N\tau\alpha_j^2+2\pi iN\alpha_j(z-\frac12)}
\theta_3\!\left(N\left(z-\tfrac12+\tau\alpha_j\right)\middle|N\tau\right),
\end{aligned}
\end{equation}
where $\alpha_j=\tfrac12-j/N$ and $j=0,\ldots,N-1$. We write $\Theta^{(0)}$ and $\Theta^{(1)}$ for $\mathbf e=\mathbf0$ and $\mathbf e=\mathbf1$, respectively. The right and left dynamical SoV basis vectors are
\begin{equation}\label{eq:xyz-odd-sos-basis}
|\underline{\mathbf e}\rangle
=\prod_{i=1}^{N}
\left[\frac{C_{\rm SOS}(\xi_i-h)}{d_i}\right]^{1-e_i}
|\underline{\mathbf1}\rangle,\qquad
\langle\underline{\mathbf e}|
=\langle\underline{\mathbf0}|
\prod_{i=1}^{N}
\left[\frac{C_{\rm SOS}(\xi_i+h)}{d_i}\right]^{e_i},
\end{equation}
where $|\underline{\mathbf1}\rangle$ and $\langle\underline{\mathbf0}|$ are the all-down reference ket and all-up reference covector. Their normalization is chosen so that
\begin{equation}\label{eq:xyz-odd-sos-pairing}
\langle\underline{\mathbf e}|\underline{\mathbf f}\rangle
=\frac{\delta_{\mathbf e,\mathbf f}}{\det\Theta^{(\mathbf e)}},\qquad \det\Theta^{(\mathbf e)}\ne0\quad(\mathbf e\in\{0,1\}^N).
\end{equation}
The local vertex--IRF matrix is
\begin{equation}\label{eq:xyz-odd-local-s}
S(z\mid v)=
\begin{pmatrix}
\vartheta_2(v-z)&\vartheta_2(v+z)\\
\vartheta_3(v-z)&\vartheta_3(v+z)
\end{pmatrix},
\qquad \vartheta_j(z)=\theta_j(z\mid2\tau).
\end{equation}
For a spin configuration $\mathbf s$, set
\begin{equation}\label{eq:xyz-odd-local-height}
v_i(\mathbf s)=\frac{\eta}{2}
\left[\sum_{k<i}(1-2s_k)-\sum_{k>i}(1-2s_k)\right],
\end{equation}
the map $S^{(0)}$ is defined on the computational basis by
\begin{equation}\label{eq:xyz-odd-s0-definition}
S^{(0)}|\mathbf s\rangle
=\bigotimes_{i=1}^{N}
\left[S\!\left(\xi_i+\eta\mid v_i(\mathbf s)\right)|s_i\rangle\right],
\end{equation}
thus its matrix elements are
\begin{equation}\label{eq:xyz-odd-s0-entries}
\langle\mathbf r|S^{(0)}|\mathbf s\rangle
=\prod_{i=1}^{N}
\vartheta_{2+r_i}\!\left[
v_i(\mathbf s)+(2s_i-1)(\xi_i+\eta)
\right],
\qquad r_i,s_i\in\{0,1\}.
\end{equation}

Let $|\psi_\Lambda\rangle_{\rm SOS}$ be a projected dynamical transfer eigenstate with eigenvalue $\Lambda(u;\bar\xi)$, its image $|\phi_\Lambda^+\rangle=S^{(0)}|\psi_\Lambda\rangle_{\rm SOS}$ is an $XYZ$ eigenstate. We choose an independent state in the same doublet as
\begin{equation}\label{eq:xyz-odd-doublet-partner}
|\phi_\Lambda^-\rangle=
\begin{cases}
U_x|\phi_\Lambda^+\rangle,&\text{if }|\phi_\Lambda^+\rangle\text{ is a }U_z\text{ eigenstate},\\
U_z|\phi_\Lambda^+\rangle,&\text{otherwise}.
\end{cases}
\end{equation}
The operator $\mathcal G$ is defined on these doublets by $\mathcal G|\phi_\Lambda^\pm\rangle=|\phi_\Lambda^\mp\rangle$, we then set
\begin{equation}\label{eq:xyz-odd-vertex-maps}
\overline S^{(0)}=\mathcal G S^{(0)}U_z,
\qquad S^{(\pm)}=S^{(0)}\pm\overline S^{(0)}.
\end{equation}
For odd $N$, the vertex--IRF relation gives
\begin{equation}\label{eq:xyz-odd-vertex-intertwining}
t(u;\bar\xi)S^{(+)}=S^{(-)}\overline{\mathsf t}_{\rm SOS}(u;\bar\xi),
\end{equation}
at generic inhomogeneities, $S^{(+)}$ is invertible.

We denote the transformed SoV basis vectors by
\begin{equation}\label{eq:xyz-odd-transformed-basis}
|\mathbf e\rangle=S^{(+)}|\underline{\mathbf e}\rangle,
\qquad \langle\mathbf e|
=\langle\underline{\mathbf e}|(S^{(+)})^{-1}.
\end{equation}
For a given transfer eigenvalue $\Lambda(u;\bar\xi)$, the two right eigenstates and their algebraic left counterparts are expanded as
\begin{equation}\label{eq:xyz-odd-state-expansion}
|\Psi_\Lambda^\epsilon\rangle
=\sum_{\mathbf e}r_\Lambda^\epsilon(\mathbf e)|\mathbf e\rangle,
\qquad
\langle\Psi_\Lambda^\epsilon|
=\sum_{\mathbf e}\ell_\Lambda^\epsilon(\mathbf e)\langle\mathbf e|,
\qquad \epsilon=\pm1.
\end{equation}
By \eqref{eq:xyz-odd-sov-spectral}, $\Lambda_i^+/a_i=d_i/\Lambda_i^-$. Choosing the local factor at $e_i=0$ to be one, we obtain the expansion coefficients
\begin{equation}\label{eq:xyz-odd-coeff}
r_\Lambda^\epsilon(\mathbf e)=\det\Theta^{(\mathbf e)}
 \prod_{i=1}^N\left(\epsilon \Lambda_i^+/d_i\right)^{e_i},\qquad 
\ell_\Lambda^\epsilon(\mathbf e)=\det\Theta^{(\mathbf e)}
 \prod_{i=1}^N\left(\epsilon \Lambda_i^+/a_i\right)^{e_i}.
\end{equation}
Using the basis pairing and the multi-linearity of the determinant gives
\begin{equation}\label{eq:xyz-odd-norm}
\langle\Psi_\Lambda^\epsilon\mid\Psi_\Lambda^{\epsilon'}\rangle=\delta_{\epsilon,\epsilon'}\mathcal N_\Lambda,
\qquad
\mathcal N_\Lambda=\det\!\left[\Theta^{(0)}+
\operatorname{diag}\!\left(\frac{\Lambda_i^+}{\Lambda_i^-}\right)\Theta^{(1)}\right].
\end{equation}
Contracting the two expansions in Eq.~\eqref{eq:xyz-odd-state-expansion}
using the basis pairing~\eqref{eq:xyz-odd-sos-pairing} cancels one power of
$\det\Theta^{(\mathbf e)}$. At site $i$, the term $e_i=1$ carries the factor
$\epsilon\epsilon'(\Lambda_i^+)^2/(a_i d_i)=\epsilon\epsilon'\Lambda_i^+/\Lambda_i^-$
by Eq.~\eqref{eq:xyz-odd-sov-spectral}. For $\epsilon=\epsilon'$, the sum
over $\mathbf e$ gives the determinant in Eq.~\eqref{eq:xyz-odd-norm}
by multilinearity. 

For $\epsilon=-\epsilon'$, we expand the transfer-matrix eigenvalue in the
theta basis~\eqref{eq:xyz-odd-theta} as $\Lambda(u;\bar\xi)=\sum_{j=1}^N c_jg_j(u)$
and introduce the coefficient vector $\mathbf c=(c_1,\ldots,c_N)^{\mathsf T}$.
Since $\Theta^{(0)}\mathbf c=\boldsymbol{\Lambda}^+$ and $\Theta^{(1)}\mathbf c=\boldsymbol{\Lambda}^-$,
where $\boldsymbol{\Lambda}^\pm=(\Lambda_1^\pm,\ldots,\Lambda_N^\pm)^{\mathsf T}$, we obtain
\begin{equation}\label{eq:xyz-odd-mixed-null-vector}
 \left[\Theta^{(0)}
 -\operatorname{diag}\!\left(\frac{\Lambda_i^+}{\Lambda_i^-}\right)
 \Theta^{(1)}\right]\mathbf c=0.
\end{equation}
Since $\mathbf c\ne0$, the determinant vanishes, establishing the orthogonality
of the two SoV eigenstates in Eq.~\eqref{eq:xyz-odd-norm}.
For $\mathcal N_\Lambda\ne0$, the projector onto the doublet is
\begin{equation}\label{eq:xyz-odd-doublet-projector}
 \mathcal P_\Lambda=\frac{1}{\mathcal N_\Lambda}
 \sum_{\epsilon=\pm}|\Psi_\Lambda^\epsilon\rangle\langle\Psi_\Lambda^\epsilon| .
\end{equation}
In the homogeneous limit, $\Pi_\chi$ selects one state from the isolated
doublet. Its rank-one projector gives the overlap \eqref{eq:xyz-odd-weight-intro} directly,
\begin{equation}\label{eq:xyz-odd-weight}
 W_{\Lambda,\chi}(a)
 =\lim_{\bar\xi\to0}\bra{B(a)}\Pi_\chi\mathcal P_\Lambda\ket{B(a)}.
\end{equation}
When the inhomogeneities coincide, the SoV norm vanishes due to the
Vandermonde factor in Eq.~\eqref{eq:xyz-odd-conf}. The corresponding
factor in the numerator cancels this zero, leaving a finite homogeneous
limit of the spectral projector.

\subsection{Homogeneous spectral equations and Jacobian blocks}\label{sec:xyz-odd-hom}

For eigenstates contributing to the boundary overlap in Eq.~(6.32),
the momentum and reflection selection rules reduce the homogeneous
SoV spectral equations to a system of $m$ quadratic equations. From the linearization
of the full system at a selected eigenvalue, we construct two $m\times m$
matrices $J_\Lambda$ and $K_\Lambda$. As shown in subsection~\ref{od:sec:scalar},
the ratio $\det K_\Lambda/\det J_\Lambda$ fixes the normalization of the overlap.

We first express the SoV norm in Eq.~\eqref{eq:xyz-odd-norm} in terms of
the spectral data $\boldsymbol{\Lambda}^+$. For distinct inhomogeneities with
$\det\Theta^{(0)}\ne0$, we have $\mathbf c=(\Theta^{(0)})^{-1}\boldsymbol{\Lambda}^+$,
so that
\begin{equation}\label{eq:xyz-odd-eigenvalue-interpolation}
 \Lambda(u;\bar\xi)=(g_1(u),\ldots,g_N(u))(\Theta^{(0)})^{-1}\boldsymbol{\Lambda}^+,
 \qquad
 \boldsymbol{\Lambda}^-=\Theta^{(1)}(\Theta^{(0)})^{-1}\boldsymbol{\Lambda}^+.
\end{equation}
Substituting the latter relation into Eq.~\eqref{eq:xyz-odd-sov-spectral}
gives $N$ quadratic equations for $\boldsymbol{\Lambda}^+$, with
Eq.~\eqref{eq:xyz-odd-sov-product} selecting the physical solutions.
The corresponding Jacobian matrix is
\begin{equation}\label{eq:xyz-odd-sov-jacobian}
 \begin{aligned}
 (J_{\rm SoV})_{ij}
 &=\frac{\partial}{\partial \Lambda_j^+}\left(\Lambda_i^+\Lambda_i^--a_id_i\right)\\
 &=\delta_{ij}\Lambda_i^-+
 \Lambda_i^+\left[\Theta^{(1)}(\Theta^{(0)})^{-1}\right]_{ij}.
 \end{aligned}
\end{equation}
Multiplying $J_{\rm SoV}$ on the right by $\Theta^{(0)}$ and dividing
its $i$-th row by $\Lambda_i^-$ reproduces the norm matrix in
Eq.~\eqref{eq:xyz-odd-norm}. Taking the determinant, we obtain
\begin{equation}\label{eq:xyz-odd-jac}
 \mathcal N_\Lambda=\frac{\det\Theta^{(0)}}{\displaystyle\prod_{i=1}^{N}\Lambda_i^-}
 \det J_{\rm SoV}.
\end{equation}

We now take the homogeneous limit of Eq.~\eqref{eq:xyz-odd-jac}.
By Eq.~\eqref{eq:xyz-odd-sov-spectral}, the function
$\mathscr F(u)=\Lambda(u;\bar\xi)\Lambda(u-\eta;\bar\xi)-a(u)d(u-\eta)$
vanishes at $u=h+\xi_i$ for $i=1,\ldots,N$. In the regular homogeneous
limit $\bar\xi\to0$, these $N$ zeros coalesce at $u=h$, yielding
the homogeneous spectral equations and their Jacobian,
\begin{equation}\label{eq:odd-hom-system}
 [v^k]\mathscr F(h+v)=0,\qquad
 (J_{\rm hom})_{kj}=\partial_{c_j}[v^k]\mathscr F(h+v),
 \quad 0\le k<N,\quad 1\le j\le N.
\end{equation}
Here $[v^k]\mathscr F(h+v)=\mathscr F^{(k)}(h)/k!$. The product constraint
\eqref{eq:xyz-odd-sov-product} reduces to $\Lambda(h)^N=a(h)^N$, with
$\Lambda(h)=a(h)$ in the zero-momentum sector.

Since $(J_{\rm SoV}\Theta^{(0)})_{ij}=\partial_{c_j}\mathscr F(h+\xi_i)$,
its rows become identical in the homogeneous limit. Taking successive
divided differences at the points $\xi_i$ extracts the vanishing
Vandermonde factor and yields $J_{\rm hom}$. Equation~\eqref{eq:xyz-odd-jac}
therefore gives
\begin{equation}\label{eq:xyz-odd-conf}
 \lim_{\bar\xi\to0}
 \frac{\mathcal N_\Lambda}{\displaystyle\prod_{i<j}(\xi_j-\xi_i)}
 =\frac{\det J_{\rm hom}}{\Lambda(-h)^N}.
\end{equation}
Unless otherwise stated, we consider the homogeneous chain throughout
the remainder of this section, with
$\Lambda(u)=\lim_{\bar\xi\to\mathbf 0}\Lambda(u;\bar\xi)$,
$a(u)=\theta_1(u+h)^N$ and $d(u)=\theta_1(u-h)^N$.
\paragraph{Selection rules and polynomial representation of $\Lambda(u)$.}
We now use the selection rules to simplify the homogeneous spectral
equations~\eqref{eq:odd-hom-system}. Throughout the following discussion,
we take $N=2m+1\geq3$, $\eta\in\mathbb R$, $\tau\in i\mathbb R_{>0}$ and
$\theta_1(\eta)\ne0$. The odd-chain construction does not require rational
$\eta$. Setting $L(u)=\theta_1(\eta)R_{\rm XYZ}(u)$, with $R_{\rm XYZ}(u)$
defined in Eqs.~\eqref{eq:xyz-rscale}--\eqref{eq:xyz-r-weights}, we obtain
from Eq.~\eqref{eq:xyz-odd-transfer-order}
\begin{equation}\label{od:matrix}
 t(u)=\tr_0 L_{0N}(u)\cdots L_{01}(u),
 \qquad L(h)=\theta_1(\eta)P_{12}.
\end{equation}
Since $t(h)/\theta_1(\eta)^N$ is the one-site translation operator,
translation invariance of $\ket{B(a)}$ together with Eq.~\eqref{eq:xyz-odd-selection}
requires
\begin{equation}\label{od:selected}
 \Lambda(h)=\theta_1(\eta)^N,\qquad \Lambda(-u)=-\Lambda(u)
\end{equation}
for a nonzero boundary overlap. We denote by the selected subspace the span
of the transfer-matrix eigenstates satisfying Eq.~\eqref{od:selected}.
Since $t(u)^{\mathsf T}=-t(-u)$, the transfer matrix is real and symmetric
on this subspace for real $u$. Thus, the two parity eigenstates of each
isolated doublet can be chosen real and normalized.

The conditions in Eq.~\eqref{od:selected} allow us to parametrize $\Lambda(u)$
by $m$ coefficients. Using the Weierstrass function $\wp(u)$ with periods
$1,\tau$, we define
\begin{equation}\label{od:coords}
 f(u)=\theta_1(\eta)\frac{\theta_1(u)}{\theta_1(h)},\qquad
 \wp_h(u)=\frac{\wp(u)-\wp(h)}{\wp'(h)}.
\end{equation}
In particular, $\wp_h(h)=0$ and $\wp_h'(h)=1$. Since $\Lambda(u)$ and $f(u)^N$ are both odd and have the same
quasi-periodicity, their ratio is an even elliptic function. Moreover,
$\Lambda(0)=0$ and $f(u)$ has a simple zero at the origin. Thus, the
ratio has its only possible pole at the origin modulo the periods, of
order at most $N-1=2m$. By the same argument as in
Eq.~\eqref{ev:wp-factorization}, it is a polynomial of degree at most
$m$ in $\wp_h(u)$. Since $\wp_h(h)=0$, the condition
$\Lambda(h)/f(h)^N=1$ fixes the constant term, leaving $m$ unknown
coefficients,
\begin{equation}\label{od:specpoly}
 \Lambda(u)=f(u)^N
 \widehat{\Lambda}_{\x_\Lambda}(\wp_h(u)),
 \qquad
 \widehat{\Lambda}_{\x}(z)
 =1+\sum_{j=1}^{m}x_jz^j.
\end{equation}
Here $\x_\Lambda=(x_{\Lambda,1},\ldots,x_{\Lambda,m})^{\mathsf T}$
denotes the coefficient vector associated with the transfer-matrix
eigenvalue $\Lambda(u)$. It can be determined from the homogeneous
limit of the interpolated SoV eigenvalue using $m$ distinct nonzero
values of $\wp_h(u)$.

Alternatively, we can determine $\x_\Lambda$ directly from
Eq.~\eqref{eq:odd-hom-system}. Write $z_\pm=\wp_h(h\pm v)$,
$\widehat{\Lambda}_\pm=\widehat{\Lambda}_{\x}(z_\pm)$ and define
\begin{equation}\label{od:drive}
 D(v)=\left[\frac{\theta_1(\eta+v)\theta_1(\eta-v)}
 {f(h+v)f(h-v)}\right]^N.
\end{equation}
The oddness of $\Lambda(u)$ and $\theta_1(u)$ gives
\begin{equation}\label{od:homogeneous-residual}
 \mathscr F(h+v)=-[f(h+v)f(h-v)]^N
 \left(\widehat{\Lambda}_+\widehat{\Lambda}_--D(v)\right).
\end{equation}
The constant term vanishes by Eq.~\eqref{od:selected}, while all odd
powers of $v$ cancel. Extracting the remaining even-order coefficients,
we define
\begin{equation}\label{od:F}
 \begin{aligned}
 F_i(\x)
 &\coloneqq [v^{2i}]\left(\widehat{\Lambda}_+\widehat{\Lambda}_--D(v)\right)\\[4pt]
 &=\sum_{j,k=0}^{m}x_jx_k[v^{2i}]\left(z_+^jz_-^k\right)
   -[v^{2i}]D(v),
 \end{aligned}
\end{equation}
where $x_0=1$ and $i=1,\ldots,m$. Since $f(h)\ne0$, the homogeneous
spectral equations~\eqref{eq:odd-hom-system} reduce to $m$ quadratic
equations for the $m$ unknown coefficients of
$\x_\Lambda=(x_{\Lambda,1},\ldots,x_{\Lambda,m})^{\mathsf T}$,
\begin{equation}\label{od:quadratic-system}
 F_i(\x_\Lambda)=0,\qquad i=1,\ldots,m.
\end{equation}
Each admissible solution $\x_\Lambda$ determines the corresponding
transfer-matrix eigenvalue through Eq.~\eqref{od:specpoly}.

\paragraph{Construction of the two Jacobian blocks.}
We linearize the full spectral equations~\eqref{eq:odd-hom-system} around
an odd eigenvalue $\Lambda(u)$, allowing both odd and even variations
$\delta\Lambda(u)$. Since $f(h)\ne0$, we first divide $\mathscr F(h+v)$
by $-[f(h+v)f(h-v)]^N$. Using $\Lambda(v-h)=-\Lambda(h-v)$, we obtain
\begin{equation}\label{od:linearized-residual}
 -\frac{\delta\mathscr F(h+v)}{[f(h+v)f(h-v)]^N}
 =\widehat{\Lambda}_-\frac{\delta\Lambda(h+v)}{f(h+v)^N}
 -\widehat{\Lambda}_+\frac{\delta\Lambda(v-h)}{f(h-v)^N}.
\end{equation}

The odd variations $f(u)^N\wp_h(u)^j$, $j=0,\ldots,m$, satisfy
$\delta\Lambda(v-h)=-\delta\Lambda(h-v)$, so the two contributions add.
The constant equation fixes the coefficient of the $j=0$ variation.
For $1\le i,j\le m$, varying $x_j$ in Eq.~\eqref{od:specpoly} gives
\begin{equation}\label{od:jac}
 \begin{aligned}
 J_{ij}(\x)&=\partial_{x_j}F_i(\x)\\
 &=[v^{2i}]\left(\widehat{\Lambda}_-z_+^j+\widehat{\Lambda}_+z_-^j\right)\\
 &=2[v^{2i}]\widehat{\Lambda}_-z_+^j.
 \end{aligned}
\end{equation}
The last equality follows because $v\mapsto-v$ interchanges the two terms,
so their even Taylor coefficients coincide.

For the even variations $f(u)^N\wp_h'(u)\wp_h(u)^{j-1}$, $j=1,\ldots,m$,
we have $\delta\Lambda(v-h)=\delta\Lambda(h-v)$, so the two contributions
enter with opposite signs. We define
\begin{equation}\label{od:kmat}
 K_{ij}(\x)=[v^{2i-1}]\widehat{\Lambda}_-\wp_h'(h+v)z_+^{j-1},
 \qquad 1\le i,j\le m.
\end{equation}
Since the two terms are interchanged by $v\mapsto-v$, the odd Taylor
coefficients of their difference give
\begin{equation}\label{od:even-variation}
 \begin{aligned}
 [v^{2i-1}]\Big(
 &\widehat{\Lambda}_-\wp_h'(h+v)z_+^{j-1}\\
 &-\widehat{\Lambda}_+\wp_h'(h-v)z_-^{j-1}
 \Big)=2K_{ij}(\x).
 \end{aligned}
\end{equation}
Both sets of variations are entire because the zeros of $f(u)^N$ cancel
the poles of $\wp_h(u)^j$ and $\wp_h'(u)\wp_h(u)^{j-1}$.
Evaluating at $\x=\x_\Lambda$, the two remaining $m\times m$ Jacobian
blocks are therefore
$J_\Lambda$ and $2K_\Lambda$, where $J_\Lambda=J(\x_\Lambda)$ and
$K_\Lambda=K(\x_\Lambda)$.

\subsection{One-site boundary overlaps}\label{sec:xyz-odd-reference}

In the homogeneous limit of Eq.~\eqref{eq:xyz-odd-doublet-projector}, let
$\ket{\psi_\Lambda}$ be an arbitrary real vector in the two-dimensional eigenspace
of the transfer matrix associated with $\Lambda(u)$, satisfying
$\Pi_+\ket{\psi_\Lambda}\ne0$. The normalized parity eigenstates introduced in
Eq.~\eqref{eq:xyz-odd-weight-intro} are then constructed as
\begin{equation}\label{eq:additional-021}
 \ket{\Lambda,+}=\frac{\Pi_+\ket{\psi_\Lambda}}
 {\|\Pi_+\ket{\psi_\Lambda}\|},\qquad
 \ket{\Lambda,-}=U_x\ket{\Lambda,+},\qquad
 C_\Lambda=\langle\Lambda,+|0^N\rangle .
\end{equation}
For the real normalized eigenstates in Eq.~\eqref{eq:additional-021}, we take
$\bra{\Lambda,\chi}=\ket{\Lambda,\chi}^{\mathsf T}$, so that
Eq.~\eqref{eq:xyz-odd-boundary} gives
$\langle B(a)|\Lambda,\chi\rangle=\langle\Lambda,\chi|B(a)\rangle$
even for complex $a$, and Eq.~\eqref{eq:xyz-odd-weight-intro} reduces to
$W_{\Lambda,\chi}(a)=\langle\Lambda,\chi|B(a)\rangle^2$.

Since only configurations with an even number of down spins contribute to
$\langle\Lambda,+|B(a)\rangle$, the overlap is a polynomial in $a^2$ whose
coefficient of $a^{2j}$ is the sum of the components of the bra over all
configurations with $2j$ down spins. For $C_\Lambda\ne0$, we divide the overlap
by its constant term $C_\Lambda$ and use the identity
$U_x\ket{B(a)}=a^N\ket{B(1/a)}$ to express both amplitudes in terms of a single
polynomial $P_\Lambda$ of degree at most $m$,
\begin{align}
 \langle\Lambda,+|B(a)\rangle&=C_\Lambda P_\Lambda(a^2),\qquad P_\Lambda(0)=1,\label{od:relative}\\
 \langle\Lambda,-|B(a)\rangle&=C_\Lambda a^NP_\Lambda(a^{-2}).\label{od:bpol}
\end{align}
At $a=0$, Eq.~\eqref{od:bpol} is understood through its polynomial expansion.
The coefficients of $P_\Lambda$ will be determined from the transfer-matrix eigenvalue
$\Lambda(u)$ in subsection~\ref{sec:xyz-odd-polynomial}.

To determine the absolute normalization $C_\Lambda^2$, we introduce the
reference boundary parameters
\begin{equation}\label{od:point}
 u_\star=\tfrac12+h,\qquad
 a_\star=\frac{\vartheta_3(u_\star)}{\vartheta_2(u_\star)},\qquad
 s_\star=a_\star^2.
\end{equation}
The parameter $a_\star$ is real and nonzero in the regular regime.
In subsections~\ref{od:sec:pairing}--\ref{od:sec:scalar}, we determine $C_\Lambda^2$ by
evaluating the spectral projector between the reciprocal boundary
states $\bra{B(a_\star^{-1})}$ and $\ket{B(a_\star)}$. For a regular isolated doublet, the normalized boundary overlap is therefore
\begin{equation}\label{od:result}
 \displaystyle
 W_{\Lambda,\chi}(a)=
 \frac{4^m}{P_\Lambda(s_\star)P_\Lambda(s_\star^{-1})}
 \frac{\det K_\Lambda}{\det J_\Lambda}
 \begin{cases}
 P_\Lambda(a^2)^2,&\chi=+1,\\[4pt]
 a^{2N}P_\Lambda(a^{-2})^2,&\chi=-1,
 \end{cases}
\end{equation}
both determinants have dimension $m\times m$. We require $\det J_\Lambda\ne0$,
$P_\Lambda(s_\star)P_\Lambda(s_\star^{-1})\ne0$ and a unique reconstruction of
the boundary polynomial. The case $C_\Lambda=0$ is discussed at the end of
subsection~\ref{sec:xyz-odd-polynomial}.

\subsection{Proof of the overlap formula}\label{od:sec:proof}
We now derive the parity-resolved boundary overlap formula~\eqref{od:result}
by determining the boundary polynomial $P_\Lambda(s)$ and the absolute
normalization $C_\Lambda^2$. In subsection~\ref{sec:xyz-odd-polynomial},
we derive the Baxter $TQ$ equation and reconstruct $P_\Lambda(s)$ from
the transfer-matrix eigenvalue $\Lambda(u)$ through recurrence and
interpolation. In subsection~\ref{od:sec:pairing}, we relate $C_\Lambda^2$
to the matrix element of the spectral projector between two reciprocal
boundary states. In subsection~\ref{od:sec:alt}, we use the vertex--IRF
transformation to express this matrix element in terms of alternating
spin configurations of the dynamical six-vertex model. We then determine
the action of the determinant on the fully polarized state in
subsection~\ref{od:sec:detact}. Finally, in subsection~\ref{od:sec:scalar},
we obtain the determinant ratio $\det K_\Lambda/\det J_\Lambda$, thereby
fixing the absolute normalization and completing the proof of
Eq.~\eqref{od:result}.

\subsubsection{Baxter equation and boundary polynomial}\label{sec:xyz-odd-polynomial}

To determine the boundary polynomial $P_\Lambda$ in Eq.~\eqref{od:result},
we first derive a Baxter $TQ$ relation for the boundary overlap. For background on the $TQ$ relations of the six- and eight-vertex models, see~\cite{BaxterTQ}.
Introducing the two-component vector
$\vct v(u)=(\vartheta_2(u),\vartheta_3(u))^{\mathsf T}$, we obtain from
Eq.~\eqref{eq:xyz-odd-boundary}, for $\vartheta_2(u)\ne0$,
\begin{equation}\label{od:boundary-vector}
 \vct v(u)^{\otimes N}
 =\vartheta_2(u)^N
 \left|B\!\left(\frac{\vartheta_3(u)}{\vartheta_2(u)}\right)\right\rangle .
\end{equation}

Let $\vct v^\perp(h)=(-\vartheta_3(h),\vartheta_2(h))$, so that
$\vct v^\perp(h)\vct v(h)=0$. For any auxiliary column $\vct q$, the local
$L$-operator defined in Eq.~\eqref{od:matrix} satisfies
\begin{align}
 L(u)[\vct v(h)\otimes\vct v(u)]
 &=\theta_1(u+h)\,\vct v(h)\otimes\vct v(u-\eta),\label{od:local1}\\
 (\vct v^\perp(h)\otimes I)L(u)[\vct q\otimes\vct v(u)]
 &=\theta_1(u-h)\bigl(\vct v^\perp(h)\vct q\bigr)\vct v(u+\eta).
 \label{od:local2}
\end{align}
Equation~\eqref{od:local1} follows directly from the matrix elements in
Eq.~\eqref{eq:xyz-r-weights} and the Jacobi addition formulas. Applying
Eq.~\eqref{od:local1} at $-u$ and using the evenness of $\vct v(u)$ together
with the crossing symmetry~\eqref{eq:xyz-local-crossing} in the auxiliary
space gives Eq.~\eqref{od:local2}. Choosing $\vct q$ such that $\vct v^\perp(h)\vct q=1$, the local $L$-operator acts
upper triangularly on $\vct v(u)$ in the auxiliary basis $(\vct v(h),\vct q)$.
Taking the auxiliary trace of the product of the $N$ local operators
retains only the two diagonal contributions, yielding
\begin{equation}\label{od:global-vector-identity}
 t(u)\vct v(u)^{\otimes N}
 =a(u)\vct v(u-\eta)^{\otimes N}
 +d(u)\vct v(u+\eta)^{\otimes N}.
\end{equation}
Contracting this identity from the left with the transfer-matrix eigenbra
$\bra{\Lambda,+}$ and defining
$Q_\Lambda(u)=\bra{\Lambda,+}\vct v(u)^{\otimes N}$, we obtain the Baxter equation
\begin{equation}\label{od:tq}
 \Lambda(u)Q_\Lambda(u)
 =a(u)Q_\Lambda(u-\eta)+d(u)Q_\Lambda(u+\eta).
\end{equation}
Using Eq.~\eqref{od:relative}, we further obtain
\begin{equation}\label{od:qpol}
 Q_\Lambda(u)=C_\Lambda\vartheta_2(u)^N P_\Lambda(s(u)),\qquad
 s(u)=\frac{\vartheta_3(u)^2}{\vartheta_2(u)^2}.
\end{equation}
Here the two diagonal contributions give $a(u)=\theta_1(u+h)^N$ and
$d(u)=\theta_1(u-h)^N$, in agreement with Eq.~\eqref{eq:xyz-building}.
At zeros of $\vartheta_2(u)$, the product in Eq.~\eqref{od:qpol} is
understood by continuity.

\paragraph{Reconstruction of the boundary polynomial.}
Since $\vartheta_2(1/2)=0$, Eq.~\eqref{od:qpol} gives $Q_\Lambda(1/2)=0$.
To construct a normalized recurrence, we therefore consider the Baxter
function associated with the negative-parity eigenstate. Using
Eq.~\eqref{od:bpol}, we obtain
\begin{equation}\label{od:negative-parity-baxter}
 \widehat Q_\Lambda(u)
 =\bra{\Lambda,-}\vct v(u)^{\otimes N}
 =C_\Lambda\vartheta_3(u)^N
 P_\Lambda\!\left(\frac{\vartheta_2(u)^2}{\vartheta_3(u)^2}\right),
\end{equation}
which satisfies the same Baxter equation~\eqref{od:tq}.

Setting $u_k=1/2+k\eta$ for $0\le k\le m$, we have
$\widehat Q_\Lambda(u_0)=C_\Lambda\vartheta_3(u_0)^N$.
For $C_\Lambda\ne0$, we introduce the normalized quantities
$r_k=\widehat Q_\Lambda(u_k)/\widehat Q_\Lambda(u_0)$.
Evaluating Eq.~\eqref{od:tq} at $u=u_k$ and dividing by
$\widehat Q_\Lambda(u_0)$ gives
\begin{equation}\label{od:normalized-baxter-relation}
 \Lambda(u_k)r_k=a(u_k)r_{k-1}+d(u_k)r_{k+1},
 \qquad 1\le k<m.
\end{equation}
At $u_0=1/2$, the identities $a(u_0)=d(u_0)$ and
$\widehat Q_\Lambda(u_0-v)=\widehat Q_\Lambda(u_0+v)$ determine the
initial conditions. We thus obtain the recurrence
\begin{equation}\label{od:rec}
 r_0=1,\qquad r_1=\frac{\Lambda(u_0)}{2d(u_0)}, \qquad r_{k+1}=\frac{\Lambda(u_k)r_k-a(u_k)r_{k-1}}{d(u_k)},
 \qquad 1\le k<m.
\end{equation}
Given the transfer-matrix eigenvalue $\Lambda(u)$, Eq.~\eqref{od:rec}
recursively determines $r_0,\ldots,r_m$, from which we obtain
\begin{equation}\label{od:interp}
 P_\Lambda\!\left(\frac{\vartheta_2(u_k)^2}{\vartheta_3(u_k)^2}\right)
 =r_k\left(\frac{\vartheta_3(u_0)}{\vartheta_3(u_k)}\right)^N,
 \qquad 0\le k\le m.
\end{equation}
Since $P_\Lambda(s)$ is a polynomial of degree at most $m$, these $m+1$
values uniquely determine it by interpolation, provided that the
interpolation points are distinct and the denominators are nonzero.
The boundary polynomial is thus reconstructed directly from $\Lambda(u)$,
independently of the absolute normalization $C_\Lambda$.

If $C_\Lambda=0$, applying the recurrence to the unnormalized values
$\widehat Q_\Lambda(u_k)$ shows that they all vanish. Under the same
regularity conditions, both boundary amplitudes therefore vanish
identically. Repeated interpolation points at commensurate $\eta$
require a separate treatment.

\subsubsection{Spectral projector and reciprocal boundary pairing}\label{od:sec:pairing}

To determine $C_\Lambda^2$, we evaluate the matrix element of the doublet
projector~\eqref{eq:xyz-odd-doublet-projector} between the reciprocal
boundary states associated with the reference parameter $a_\star$ defined
in Eq.~\eqref{od:point}. This choice reduces the calculation to a single
alternating spin configuration in the dynamical six-vertex model.

For any operator $Z$ acting on the spin-chain Hilbert space, we define
the linear functional
\begin{equation}\label{od:func}
 \cL_\star(Z)=\frac{1}{4^m}
 \bra{B(a_\star^{-1})}Z\Pi_+\ket{B(a_\star)}.
\end{equation}
For $Z=I$, the reciprocal boundary factors cancel for each spin configuration
of positive parity, giving $\cL_\star(I)=2^{N-1}/4^m=1$. In the homogeneous
limit of Eq.~\eqref{eq:xyz-odd-doublet-projector}, we have
$\mathcal P_\Lambda\Pi_+=\ket{\Lambda,+}\bra{\Lambda,+}$. Using
Eq.~\eqref{od:relative}, we therefore obtain
\begin{equation}\label{od:mixed}
 W_\Lambda^\star=\cL_\star(\mathcal P_\Lambda)
 =\frac{C_\Lambda^2}{4^m}\,P_\Lambda(s_\star)P_\Lambda(s_\star^{-1}).
\end{equation}
The two polynomial values enter as an algebraic product, and
$W_\Lambda^\star$ can have either sign. We shall show that
$W_\Lambda^\star=\det K_\Lambda/\det J_\Lambda$.

To evaluate the reference overlap~\eqref{od:mixed}, we express the
spectral projector $\mathcal P_\Lambda$ in terms of the commuting transfer
matrices. Both boundary states in Eq.~\eqref{od:func} belong to the selected
subspace defined after Eq.~\eqref{od:selected}, on which the operator form
of Eq.~\eqref{od:specpoly} reads
\begin{equation}\label{od:op}
 \frac{t(u)}{f(u)^N}=I+\sum_{j=1}^{m}\mathsf X_j\wp_h(u)^j.
\end{equation}
The commutativity of the transfer matrices implies that the operators
$\Xop=(\mathsf X_1,\ldots,\mathsf X_m)$ commute. Comparing
Eqs.~\eqref{od:specpoly} and~\eqref{od:op}, we obtain
$\mathsf X_j\ket{\Lambda,\chi}=x_{\Lambda,j}\ket{\Lambda,\chi}$.
Consequently, any polynomial $H(\Xop)$ acts diagonally on these eigenstates
with eigenvalue $H(\x_\Lambda)$.

To isolate the doublet associated with $\Lambda(u)$, we seek a polynomial
that vanishes at the spectral coordinates of all other selected eigenvalues.
For $\det J_\Lambda\ne0$, we introduce
\begin{equation}\label{od:mid}
 H_\Lambda(\y)=\det J\!\left(\frac{\x_\Lambda+\y}{2}\right),
\end{equation}
where $\y=(y_1,\ldots,y_m)^{\mathsf T}$ and $J$ is the Jacobian defined
in Eq.~\eqref{od:jac}.

Writing $\vct F(\x)=(F_1(\x),\ldots,F_m(\x))^{\mathsf T}$ with $F_i$
defined in Eq.~\eqref{od:F}, we exploit the quadratic dependence of each
$F_i$ on the spectral coordinates. Expanding about the midpoint of $\x$
and $\y$ and subtracting the two expansions cancels the constant and
quadratic terms, yielding $\vct F(\y)-\vct F(\x)=J\!\big((\x+\y)/2\big)(\y-\x)$. Let $\widetilde{\Lambda}(u)\ne\Lambda(u)$ be another selected eigenvalue
with spectral coordinates $\x_{\widetilde{\Lambda}}$. Since both sets of
coordinates satisfy Eq.~\eqref{od:quadratic-system}, we have
\begin{equation}\label{od:midpoint}
J\!\left(\frac{\x_\Lambda+\x_{\widetilde{\Lambda}}}{2}\right)
 (\x_{\widetilde{\Lambda}}-\x_\Lambda)=\vct F(\x_{\widetilde{\Lambda}})-\vct F(\x_\Lambda)=0.
\end{equation}
As $\x_{\widetilde{\Lambda}}\ne\x_\Lambda$, the Jacobian in
Eq.~\eqref{od:midpoint} is singular, together with Eq.~\eqref{od:mid},
this gives
\begin{equation}\label{od:projector-values}
 H_\Lambda(\x_{\widetilde{\Lambda}})
 =\begin{cases}
 \det J_\Lambda,&\widetilde{\Lambda}=\Lambda,\\
 0,&\widetilde{\Lambda}\ne\Lambda.
 \end{cases}
\end{equation}
Replacing $\y$ by the commuting operators $\Xop$ and normalizing by
$\det J_\Lambda$, we obtain the spectral projector on the selected subspace $\displaystyle
 \mathcal P_\Lambda=\frac{H_\Lambda(\Xop)}{\det J_\Lambda}$. Substitution into Eq.~\eqref{od:mixed} yields the reference overlap
\begin{equation}\label{od:exact}
 W_\Lambda^\star=\frac{\cL_\star\big(H_\Lambda(\Xop)\big)}{\det J_\Lambda}.
\end{equation}
It remains to prove the numerator identity
\begin{equation}\label{od:key}
 \cL_\star\big(H_\Lambda(\Xop)\big)=\det K_\Lambda .
\end{equation}

\subsubsection{Vertex--IRF correspondence and alternating configurations}\label{od:sec:alt}

To evaluate the numerator in Eq.~\eqref{od:exact}, we use the vertex--IRF
correspondence to relate the reciprocal boundary states to alternating
spin configurations in the dynamical six-vertex model. Consider the
homogeneous transfer matrix
$\mathsf T(u)=\overline{\mathsf t}_{\rm SOS}(u;\mathbf0)$ defined in
Eq.~\eqref{eq:xyz-odd-sos-transfer}, with the local weights
\eqref{eq:xyz-odd-sos-r}--\eqref{eq:xyz-odd-sos-weights} evaluated at
$z=u-h$. 

For a spin configuration $\mathbf s=(s_1,\ldots,s_N)$, let
$\sigma_i=1-2s_i$ denote the eigenvalue of the Pauli operator $\sigma_i^z$
and $\alpha_i=\pm1$ the incoming auxiliary spin at site $i$. For a
transition from $\mathbf s$ to $\mathbf s'$, summing the local ice rule
$\alpha_i+\sigma_i=\alpha_{i+1}+\sigma_i'$ over all sites and imposing
the antiperiodic boundary condition $\alpha_{N+1}=-\alpha_1$ yields
$\sum_i\sigma_i'=\sum_i\sigma_i+2\alpha_1$. Hence, the transfer matrix
$\mathsf T(u)$ connects only configurations whose numbers of down spins
differ by one.

Using the heights defined in Eqs.~\eqref{eq:xyz-odd-sos-height}
and~\eqref{eq:xyz-odd-local-height}, we introduce
\begin{equation}\label{od:dynheight}
 H_i(\mathbf s)=v_{\mathbf s}+\eta\sum_{k<i}\sigma_k
 =v_i(\mathbf s)-h\sigma_i.
\end{equation}
Since the preceding sites in the monodromy matrix
\eqref{eq:xyz-odd-sos-monodromy} already carry their outgoing spins,
the local weight at site $i$ is evaluated at
$H_i(\mathbf s')=H_i(\mathbf s)-\eta\alpha_i$. At the regular point
$u=h$, each local matrix reduces to $\theta_1(\eta)P_{12}$, so that
the normalized transfer matrix $\mathsf U=\mathsf T(h)/\theta_1(\eta)^N$
acts as the twisted shift
\begin{equation}\label{od:twist}
 \mathsf U\ket{s_1,\ldots,s_N}
 =\ket{1-s_N,s_1,\ldots,s_{N-1}}.
\end{equation}

\paragraph{A vertex--IRF transformation adapted to the boundary.}
To recover the reference boundary state $\ket{B(a_\star)}$, we replace
the spectral argument $\xi_i+\eta$ in Eq.~\eqref{eq:xyz-odd-s0-definition}
by $u_\star$ defined in Eq.~\eqref{od:point}, while keeping the dynamical
transfer matrix unchanged. The resulting transformation satisfies
\begin{equation}\label{od:intertwine}
 \mathsf S\ket{\mathbf s}
 =\bigotimes_{i=1}^{N}S(u_\star\mid v_i(\mathbf s))\ket{s_i}=\bigotimes_{i=1}^{N}\vct v\bigl(H_i(\mathbf s)-\sigma_i/2\bigr),\qquad t(u)\mathsf S=\mathsf S\mathsf T(u).
\end{equation}
The two tensor products agree by Eqs.~\eqref{eq:xyz-odd-local-s}
and~\eqref{od:dynheight}, together with $u_\star=1/2+h$. 

To establish the transfer-matrix relation
$t(u)\mathsf S=\mathsf S\mathsf T(u)$ in Eq.~\eqref{od:intertwine},
we set $\zeta=u-h+1/2$. In the convention of Eq.~\eqref{od:matrix},
the local vertex--IRF identity of~\cite{NiccoliTerras} takes the form
\begin{equation}\label{od:local-irf}
\begin{aligned}
 &L_{0i}(u)\,S_0(\zeta\mid H)
 S_i(1/2\mid H+\eta\sigma_0^z)\\
 &\quad=S_i(1/2\mid H)
 S_0(\zeta\mid H+\eta\sigma_i^z)
 R_{{\rm SOS},0i}(u-h\mid H).
\end{aligned}
\end{equation}
Since both $R$-matrices depend only on the spectral difference
$\zeta-1/2=u-h$, the simultaneous shift of the spectral parameters
preserves the local identity. At site $i$, choosing
$H=H_i(\mathbf s)-\eta\alpha_i$ reproduces the physical input vector
$\vct v(H_i(\mathbf s)-\sigma_i/2)$ in Eq.~\eqref{od:intertwine}.
By the ice rule, we have
$H+\eta\sigma_i'=H_{i+1}(\mathbf s)-\eta\alpha_{i+1}$, so that the
outgoing auxiliary vector at site $i$ coincides with the incoming
one at site $i+1$.

Taking the product of Eq.~\eqref{od:local-irf} over all $N$ sites
and using $H_{N+1}(\mathbf s)=-H_1(\mathbf s)$ together with the
evenness of $\vct v$, the initial and final auxiliary vectors are
respectively $\vct v(H_1(\mathbf s)-(\zeta+\eta)\alpha_1)$ and
$\vct v(H_1(\mathbf s)+(\zeta+\eta)\alpha_{N+1})$.
For generic parameters, the two initial vectors form a basis of the
auxiliary space. Taking the auxiliary trace in this basis imposes
the antiperiodic boundary condition $\alpha_{N+1}=-\alpha_1$,
while the physical output vectors combine into
$\mathsf S\ket{\mathbf s'}$. This establishes
$t(u)\mathsf S=\mathsf S\mathsf T(u)$, as required.

We now consider the two alternating configurations
$\ket A=\ket{010\cdots0}$ and $\ket{\bar A}=\ket{101\cdots1}$, and
write $\bra{A_+}=\bra A+\bra{\bar A}$. The transformation
\eqref{od:intertwine} relates them to the reciprocal boundary states through
\begin{equation}\label{od:altmap}
\begin{aligned}
 \mathsf S\ket A=\mathsf S\ket{\bar A}
 &=\vartheta_2(u_\star)^N\ket{B(a_\star)},\\
 \bra{B(a_\star^{-1})}\mathsf S
 &=\bigl(2\vartheta_2(u_\star)\bigr)^N\bra{A_+}.
\end{aligned}
\end{equation}
Indeed, for either alternating configuration, $H_i=-h\sigma_i$, so that
every local vector in Eq.~\eqref{od:intertwine} reduces to
$\vct v(u_\star)$, proving the first relation.

To establish the second relation, extend the spin configuration by
$\sigma_{i+N}=-\sigma_i$. The heights are odd integer multiples of $h$,
change by $\pm2h$ at each step and satisfy $H_{i+N}=-H_i$. Every
configuration therefore visits the two heights $\{-h,h\}$.
A nonalternating configuration necessarily leaves these heights at a
site satisfying $H_i=h\sigma_i$, where the corresponding local vector obeys
$
(1,a_\star^{-1})\vct v(1/2-h)
 =-\vartheta_2(u_\star)+a_\star^{-1}\vartheta_3(u_\star)=0.
$
By the evenness of $\vct v$, the extended configuration repeats the
original local vectors. Hence only the two alternating configurations $\ket{A}$ and $\ket{\bar{A}}$
contribute, each yielding a factor $2\vartheta_2(u_\star)$ per site.

Eq.~\eqref{od:altmap} thus reduces the reciprocal boundary
pairing to a calculation in the dynamical six-vertex model.
In the following subsection, we use the twisted shift~\eqref{od:twist}
and the spin selection rule derived above to determine the action
of the operator determinant $\det\mathsf K$ on the fully
polarized state, which is essential for proving Eq.~\eqref{od:key}.

\subsubsection{Action of the determinant on the fully polarized state}\label{od:sec:detact}

Having established the correspondence between the reciprocal boundary
states and the alternating configurations in Eq.~\eqref{od:altmap}, we
now construct the operator counterpart of the determinant $\det K_\Lambda$
in Eq.~\eqref{od:key} and determine its action on the fully polarized
state $\ket{\Omega}=\ket{0^N}$.

For generic distinct inhomogeneities satisfying $\sum_i\xi_i=0$, the
dynamical six-vertex transfer matrices obey the inversion
relation~\cite{NiccoliTerras}
\begin{equation}\label{od:inhomogeneous-inversion}
 \mathsf T(\xi_i+h;\bar\xi)\mathsf T(\xi_i-h;\bar\xi)=a_i d_i I,
 \qquad
 \mathsf T(u;\bar\xi)=\overline{\mathsf t}_{\rm SOS}(u;\bar\xi).
\end{equation}
As in the derivation of the homogeneous spectral equations
\eqref{eq:odd-hom-system}, the difference
$\mathsf T(h+v;\bar\xi)\mathsf T(v-h;\bar\xi)-a(h+v)d(v-h)I$
vanishes at the $N$ distinct points $v=\xi_i$. By analyticity in the
inhomogeneities, these zeros coalesce into a zero of order at least $N$
at $v=0$ in the homogeneous limit. Using the definitions of $f(u)$ and
$D(v)$ in Eqs.~\eqref{od:coords} and~\eqref{od:drive}, together with
the oddness of $\theta_1(u)$, we obtain
\begin{equation}\label{od:invSOS}
 \frac{\mathsf T(h+v)\mathsf T(v-h)}{f(h+v)^N f(v-h)^N}
 =D(v)I+O(v^N).
\end{equation}

\paragraph{Construction of the operator determinant.}
Since $\mathsf T(u)$ has the same quasi-periodicity as $f(u)^N$, each
matrix element of $\mathsf T(u)/f(u)^N$ is an elliptic function with
its only possible pole at the origin modulo the periods, of order at
most $N=2m+1$. Using the Weierstrass function $\wp_h(u)$ defined in
Eq.~\eqref{od:coords}, we decompose the normalized transfer matrix
into its even and odd parts,
\begin{equation}\label{od:even-odd-decomposition}
 \frac{\mathsf T(u)}{f(u)^N}
 =\mathsf R_{\rm e}(\wp_h(u))
 +\wp_h'(u)\mathsf R_{\rm o}(\wp_h(u)),
\end{equation}
where
\begin{equation}\label{od:fullcoords}
 \mathsf R_{\rm e}(z)=\sum_{j=0}^{m}\mathsf r_j^{\rm e} z^j,
 \qquad
 \mathsf R_{\rm o}(z)=\sum_{j=1}^{m}\mathsf r_j^{\rm o} z^{j-1}.
\end{equation}
The distinct pole orders $0,2,3,\ldots,N$ of the basis functions ensure
the uniqueness of this decomposition. Since the operator coefficients
$\mathsf r_j^{\rm e}$ and $\mathsf r_j^{\rm o}$ are linear combinations of commuting
transfer matrices, they commute with one another.

Writing $\vct{\mathsf r}^{\rm e}=(\mathsf r_1^{\rm e},\ldots,\mathsf r_m^{\rm e})$ and recalling
$z_\pm=\wp_h(h\pm v)$, we introduce the $m\times m$ operator-valued
matrix $\mathsf K$, with entries
\begin{equation}\label{od:kop}
 \mathsf K_{ij}=[v^{2i-1}]
 \mathsf R_{\rm e}(z_-)\wp_h'(h+v)z_+^{j-1},
 \qquad 1\leq i,j\leq m,
\end{equation}
which is the operator counterpart of Eq.~\eqref{od:kmat}.
Indeed, contracting the transfer-matrix relation~\eqref{od:intertwine}
with the eigenbra $\bra{\Lambda,\chi}$ and comparing the even parts of
Eqs.~\eqref{od:specpoly} and~\eqref{od:even-odd-decomposition} gives
$\bra{\Lambda,\chi}\mathsf S\mathsf R_{\rm e}(z)
=\widehat\Lambda_{\x_\Lambda}(z)\bra{\Lambda,\chi}\mathsf S$.
Consequently, Eqs.~\eqref{od:kmat} and~\eqref{od:kop} imply
$\bra{\Lambda,\chi}\mathsf S\det\mathsf K
=\det K_\Lambda\bra{\Lambda,\chi}\mathsf S$.

\paragraph{Action on the fully polarized state.}
To determine the action of $\det\mathsf K$, we substitute
Eq.~\eqref{od:even-odd-decomposition} into the inversion
relation~\eqref{od:invSOS}. Since $\wp_h(u)$ is even and $\wp_h'(u)$
is odd, the two factors take the form
$\mathsf T(v\pm h)/f(v\pm h)^N
=\mathsf R_{\rm e}(z_\pm)\pm\wp_h'(h\pm v)\mathsf R_{\rm o}(z_\pm)$.
As $D(v)$ is even, all odd Taylor coefficients below order $N$ vanish.
Only the two mixed terms contribute to these coefficients, and their
contributions coincide by the same argument as in
Eq.~\eqref{od:even-variation}. Extracting the coefficient of $v^{2i-1}$
therefore gives
\begin{equation}\label{od:kill}
 2\sum_{j=1}^{m}\mathsf K_{ij}\mathsf r_j^{\rm o}=0,
 \qquad
 (\det\mathsf K)\mathsf r_j^{\rm o}=0,
\end{equation}
where the second relation follows by multiplying the first by the
adjugate of $\mathsf K$.

At $v=0$, using $\wp_h(h)=0$, $\wp_h'(h)=1$ and $D(0)=1$,
Eq.~\eqref{od:invSOS} reduces to
$(\mathsf r_0^{\rm e}+\mathsf r_1^{\rm o})(\mathsf r_0^{\rm e}-\mathsf r_1^{\rm o})=I$.
Since the twisted shift defined in Eq.~\eqref{od:twist} satisfies
$\mathsf U=\mathsf r_0^{\rm e}+\mathsf r_1^{\rm o}$, multiplying this identity by
$\det\mathsf K$ and using Eq.~\eqref{od:kill} yields
\begin{equation}\label{od:shiftfix}
 \mathsf U^2\det\mathsf K
 =(\mathsf r_0^{\rm e}+\mathsf r_1^{\rm o})(\mathsf r_0^{\rm e}-\mathsf r_1^{\rm o})\det\mathsf K
 =\det\mathsf K.
\end{equation}

Each matrix element of $\mathsf K$ is linear in the dynamical transfer
matrices, so that $\det\mathsf K$ is a linear combination of products
of $m$ transfer matrices. By the spin selection rule established in
subsection~\ref{od:sec:alt}, each application of $\mathsf T(u)$ changes
the number of down spins by one. Consequently, every spin configuration
contributing to $(\det\mathsf K)\ket{\Omega}$ contains at most $m$ down
spins.

Eq.~\eqref{od:shiftfix} ensures that this bound remains valid after
any even number of twisted shifts. On the other hand, since $\mathsf U^N$
reverses all spins and $N=2m+1$, Eq.~\eqref{od:shiftfix} gives
$\mathsf U^N\det\mathsf K=\mathsf U\det\mathsf K$. Hence, after any odd
number of twisted shifts, every contributing configuration contains at
least $m+1$ down spins.

Since a single twisted shift changes the number of down spins by exactly
one, this number must alternate between $m$ and $m+1$. According to
Eq.~\eqref{od:twist}, successive applications of $\mathsf U$ reverse the
original spins from right to left, requiring the spin sequence to be
$0,1,0,1,\ldots,0$. Thus, the only surviving configuration is the
alternating state $\ket A$ introduced in Eq.~\eqref{od:altmap}, giving
\begin{equation}\label{od:deltaomega}
 (\det\mathsf K)\ket{\Omega}=c_m\ket A.
\end{equation}
Here $c_m=\bra A\det\mathsf K\ket{\Omega}$ is a scalar independent of the
selected transfer-matrix eigenvalue. In the following subsection, we use
Eq.~\eqref{od:deltaomega} to establish the determinant identity
\eqref{od:key} and determine the absolute normalization of the boundary
overlap.

\subsubsection{Absolute normalization of the overlap}\label{od:sec:scalar}

Using the action of $\det\mathsf K$ on the fully polarized state established
in Eq.~\eqref{od:deltaomega}, we now evaluate the reciprocal boundary
pairing and determine the absolute normalization $C_\Lambda^2$.

\paragraph{Reduction to the fully polarized state.}
We extend the operators $\mathsf X_j$ introduced in Eq.~\eqref{od:op}
to the full spin space by taking the coefficients of $\wp_h(u)^j$ in
the even part of $t(u)/f(u)^N$. By the crossing symmetry
$t(u)^{\mathsf T}=-t(-u)$ and the oddness of $f(u)$, these operators are
symmetric under transposition. They commute with one another as well as
with $U_x$ and $U_z$.

Comparing the even parts of Eqs.~\eqref{od:op} and
\eqref{od:even-odd-decomposition} through the transfer-matrix relation
\eqref{od:intertwine}, we obtain
$\mathsf X_j\mathsf S=\mathsf S\mathsf r_j^{\rm e}$, where
$\mathsf r_j^{\rm e}$ is defined in Eq.~\eqref{od:fullcoords}.
Since the reciprocal boundary state $\bra{B(a_\star^{-1})}$ belongs to
the selected subspace, the odd part of the normalized transfer matrix
vanishes on this state, while the constant coefficient acts as the
identity. Using the second relation in Eq.~\eqref{od:altmap}, we therefore
obtain
\begin{equation}\label{od:leftF}
 \bra{A_+}\mathsf r_0^{\rm e}=\bra{A_+},\qquad
 \bra{A_+}\mathsf r_j^{\rm o}=0,\qquad
 \bra{A_+}F_i(\vct{\mathsf r}^{\rm e})=0.
\end{equation}
The last relation follows by contracting Eq.~\eqref{od:invSOS} with
$\bra{A_+}$ and extracting the even Taylor coefficients as in
Eq.~\eqref{od:F}.

For any polynomial $H$, the operator $H(\Xop)$ is symmetric under
transposition. Since $U_x$ interchanges the two spin parities and
satisfies $U_x\ket{B(a_\star)}=a_\star^N\ket{B(a_\star^{-1})}$, the two
parity sectors contribute equally to the reciprocal boundary pairing.
Consequently, Eq.~\eqref{od:func} becomes
\begin{equation}\label{od:Lalt} \cL_\star\bigl(H(\Xop)\bigr)=2^{-N}\bra{B(a_\star^{-1})}H(\Xop)\ket{B(a_\star)}=\bra{A_+}H(\vct{\mathsf r}^{\rm e})\ket A.
\end{equation}
In the second equality, we used Eq.~\eqref{od:altmap} together with
$\mathsf X_j\mathsf S=\mathsf S\mathsf r_j^{\rm e}$, so that the scalar
factors cancel identically.

Since Eq.~\eqref{od:deltaomega} relates the alternating state $\ket A$
to the fully polarized state $\ket{\Omega}$, we introduce the linear
functional
\begin{equation}\label{od:mom}
 \lambda(H)=\bra{A_+}H(\vct{\mathsf r}^{\rm e})\ket\Omega,\qquad
 \lambda(H)=0\quad\text{for }\deg H<m.
\end{equation}
The second relation follows from the spin selection rule established in
subsection~\ref{od:sec:alt}, since reaching either alternating
configuration from the fully polarized state requires at least $m$
applications of the dynamical transfer matrix.

Recall that the constant coefficient of $\widehat{\Lambda}_{\y}(z)$ in
Eq.~\eqref{od:specpoly} is fixed to one, whereas the corresponding
coefficient of $\mathsf R_{\rm e}(z)$ in Eq.~\eqref{od:fullcoords} is
$\mathsf r_0^{\rm e}$. Since $\bra{A_+}\mathsf r_0^{\rm e}=\bra{A_+}$,
we may replace $\det K(\vct{\mathsf r}^{\rm e})$ by $\det\mathsf K$ in
the corresponding matrix element. Using the commutativity of the operator
coefficients together with Eqs.~\eqref{od:deltaomega} and \eqref{od:Lalt},
we obtain
\begin{equation}\label{od:reducepair}
 \begin{aligned}
 \lambda(H\det K)
 &=\bra{A_+}H(\vct{\mathsf r}^{\rm e})(\det\mathsf K)\ket\Omega\\
 &=c_m\cL_\star\bigl(H(\Xop)\bigr),\qquad
 \lambda(\det K)=c_m.
 \end{aligned}
\end{equation}
Setting $H=H_\Lambda$, the evaluation of the reference overlap therefore
reduces to determining $\lambda(H_\Lambda\det K)$ and $\lambda(\det K)$.

\paragraph{The unique contributing spin configuration.}
To establish that $\lambda(\det K)$ is nonzero, we introduce independent
spectral variables $v_1,\ldots,v_m$ and consider the Taylor coefficient
\begin{equation}\label{od:unique}
 [v_1v_2^2\cdots v_m^m]\,
 \bra{A_+}\mathsf T(h+v_m)\cdots\mathsf T(h+v_1)\ket\Omega.
\end{equation}
Since $\ket A$ and $\ket{\bar A}$ contain $m$ and $m+1$ down spins,
respectively, only $\bra A$ contributes to Eq.~\eqref{od:unique}.
Each application of the transfer matrix must therefore increase the
number of down spins by one, requiring the auxiliary spin to enter each
row pointing down and leave pointing up.

Following the notation of subsection~\ref{ev:sec:balanced-paths}, let
$x_1^{(r)}<\cdots<x_r^{(r)}$ denote the positions of the down spins in
the spin configuration $\mathbf s^{(r)}$ after the $r$-th application
of the transfer matrix. Denote by $n_b^{(r)}$ the number of vertices
in this row at which the two incoming spins are opposite and remain
unchanged, their Boltzmann weights
$b_{\rm SOS}(v_r\mid\pm H_i(\mathbf s^{(r)}))$ have a simple zero at
$v_r=0$ by Eq.~\eqref{eq:xyz-odd-sos-weights}.

Denoting the spin occupations before and after the $r$-th application
of the transfer matrix by $s_i^{(r-1)}$ and $s_i^{(r)}$, respectively,
the local ice rule gives
$s_i^{(r)}-s_i^{(r-1)}=(\alpha_{i+1}-\alpha_i)/2$.
Multiplying by the site index $i$ and summing over all sites, with
$\alpha_{N+1}=1$, we obtain
\begin{equation}\label{od:positions}
 \sum_{j=1}^{r}x_j^{(r)}-\sum_{j=1}^{r-1}x_j^{(r-1)}
 =\sum_{i=1}^{N}\frac{1-\alpha_i}{2}
 \leq r+n_b^{(r)}.
\end{equation}
The inequality follows because the incoming auxiliary spin coincides
with the outgoing physical spin except at the $n_b^{(r)}$ vertices
carrying the $b_{\rm SOS}$ weights.

The ice rule further implies the interlacing condition
$x_j^{(r)}\leq x_j^{(r-1)}\leq x_{j+1}^{(r)}$, since the number of down
spins among the first $i$ sites either remains unchanged or increases
by one. Together with the final alternating configuration
$x_j^{(m)}=2j$, this gives $x_j^{(r)}\geq 2j$. Summing
Eq.~\eqref{od:positions} over the first $r$ rows therefore yields
\begin{equation}\label{od:vertex-count}
 \sum_{i=1}^{r}n_b^{(i)}
 \geq\sum_{j=1}^{r}x_j^{(r)}-\frac{r(r+1)}{2}
 \geq\frac{r(r+1)}{2}.
\end{equation}
The total Taylor degree of the first $r$ rows in Eq.~\eqref{od:unique}
is precisely $r(r+1)/2$. Since each $b_{\rm SOS}$ weight contributes at
least one power of the corresponding spectral variable, both inequalities
in Eq.~\eqref{od:vertex-count} must be saturated. Consequently,
$x_j^{(r)}=2j$ and $n_b^{(r)}=r$, uniquely determining all intermediate
spin configurations.

In the $r$-th row, the auxiliary spin remains down until site $2r$,
where it flips and remains up afterwards. The $r$ vertices carrying
the $b_{\rm SOS}$ weights lie at sites $1,3,\ldots,2r-1$. Since the
outgoing configuration contains $r$ down spins and the sites preceding
each of these vertices contain equal numbers of up and down spins,
Eq.~\eqref{od:dynheight} gives
$H_{2j-1}(\mathbf s^{(r)})=(2r-N)h$ for $j=1,\ldots,r$. Expanding the $r$ weights
$b_{\rm SOS}(v_r\mid-H_{2j-1}(\mathbf s^{(r)}))$ to first order
in $v_r$ and evaluating the remaining $N-r$ local weights at
$v_r=0$, each contributing $\theta_1(\eta)$, we obtain the
Taylor coefficient in Eq.~\eqref{od:unique},
\begin{equation}\label{od:pathvalue}
 \theta_1(\eta)^{Nm}\prod_{r=1}^{m}
 \left[
 \frac{\theta_1'(0)\,\theta_1((2r-N-2)h)}
 {\theta_1(\eta)\,\theta_1((2r-N)h)}
 \right]^r\neq0
\end{equation}
for generic $\eta$.

\paragraph{Comparison of the two determinants.}
The counting argument leading to Eq.~\eqref{od:vertex-count} allows us
to identify the terms in the determinant polynomials $H_\Lambda(\y)$
and $\det K(\y)$ that contribute under the linear functional $\lambda$.

By Eq.~\eqref{od:leftF}, the odd part of each transfer matrix in
Eq.~\eqref{od:unique} vanishes upon contraction with $\bra{A_+}$,
while its constant coefficient $\mathsf r_0^{\rm e}$ acts as the
identity. Each transfer matrix is therefore represented under $\lambda$
by the polynomial $f(h+v)^N\widehat{\Lambda}_{\y}(\wp_h(h+v))$.
Since $\wp_h(h+v)=v+O(v^2)$ and $f(h)=\theta_1(\eta)$, the coefficient
of $v^j$ is $\theta_1(\eta)^Ny_j$ plus a linear combination of
$y_0,\ldots,y_{j-1}$, where $y_0=1$. This triangular relation allows us
to express each $y_j$ in terms of Taylor coefficients of orders at most $j$.

Consequently, a nonzero contribution to $\lambda(y_{l_1}\cdots y_{l_m})$
requires a sequence of spin configurations whose Taylor orders in
successive rows do not exceed $l_1,\ldots,l_m$, respectively. Since the
first $r$ rows require a total Taylor degree of at least $r(r+1)/2$ by
Eq.~\eqref{od:vertex-count}, we must have $\sum_{i=1}^r l_i\geq r(r+1)/2$.

On the other hand, the definitions of the two determinants in
Eqs.~\eqref{od:jac}, \eqref{od:kmat} and~\eqref{od:mid}, together with
$z_\pm=\pm v+O(v^2)$, imply that their $(i,j)$ entries contain only
variables $y_l$ with $l\leq 2i-j$. For a permutation $\pi\in S_m$, let
$l_i$ denote the index of the variable $y_{l_i}$ selected from the
$(i,\pi(i))$ entry in the determinant expansion. Combining the two
bounds, a nonzero contribution under $\lambda$ requires
\begin{equation}\label{od:weight-inequality}
 \frac{r(r+1)}{2}
 \leq\sum_{i=1}^{r}l_i
 \leq\sum_{i=1}^{r}(2i-\pi(i))
 \leq\frac{r(r+1)}{2}.
\end{equation}
The last inequality follows from
$\sum_{i=1}^{r}\pi(i)\geq r(r+1)/2$.

Equality must hold throughout for every $r=1,\ldots,m$, forcing
$\pi(i)=i$ and $l_i=i$. Thus, only the diagonal product proportional
to $y_1\cdots y_m$ contributes to either determinant. The coefficient
of $y_i$ in the $i$-th diagonal entry is $(-1)^i$ in both cases,
since the factor of two in the Jacobian cancels the factor $1/2$
introduced by the midpoint in $H_\Lambda$. We therefore obtain
\begin{equation}\label{od:same}
 \lambda(H_\Lambda)=\lambda(\det K)
 =(-1)^{m(m+1)/2}\lambda(y_1\cdots y_m)\ne0.
\end{equation}
Indeed, the triangular relation reduces the Taylor coefficient
in Eq.~\eqref{od:unique} to $\theta_1(\eta)^{Nm}\lambda(y_1\cdots y_m)$,
whose nonvanishing follows from Eq.~\eqref{od:pathvalue}.

\paragraph{Determination of the absolute normalization.}
Having established Eq.~\eqref{od:same}, it remains to evaluate
$\lambda(H_\Lambda\det K)$. By Eq.~\eqref{od:leftF} and the commutativity
of the operator coefficients, $\lambda(HF_i)=0$ for any polynomial $H$.

Applying the midpoint identity to $\x_\Lambda$ and an arbitrary $\y$,
multiplying by the adjugate of $J((\x_\Lambda+\y)/2)$ and using
$\vct F(\x_\Lambda)=0$, we find that $H_\Lambda(\y)(y_j-x_{\Lambda,j})$
is a polynomial combination of the spectral equations $F_i(\y)$.
Thus, in the presence of $H_\Lambda$ under $\lambda$, each variable
$y_j$ can be replaced by its corresponding spectral coordinate
$x_{\Lambda,j}$. In particular,
\begin{equation}\label{od:midpoint-polynomial}
 \lambda(H_\Lambda\det K)=\det K_\Lambda\,\lambda(H_\Lambda).
\end{equation}
Combining this result with Eqs.~\eqref{od:reducepair} and~\eqref{od:same},
we obtain
\begin{equation}\label{od:finish}
 \cL_\star\bigl(H_\Lambda(\Xop)\bigr)
 =\frac{\lambda(H_\Lambda\det K)}{\lambda(\det K)}
 =\det K_\Lambda.
\end{equation}
The reference overlap is therefore
$W_\Lambda^\star=\det K_\Lambda/\det J_\Lambda$. Comparing with
Eq.~\eqref{od:mixed} fixes the absolute normalization,
\begin{equation}\label{od:reference-scale}
 C_\Lambda^2=\frac{4^m}{P_\Lambda(s_\star)P_\Lambda(s_\star^{-1})}
 \frac{\det K_\Lambda}{\det J_\Lambda}.
\end{equation}
Substitution into the two boundary amplitudes establishes the overlap
formula~\eqref{od:result} for both spin parities.

The derivation assumes $\det J_\Lambda\ne0$ and generic $\eta$ such that
the intermediate height denominators are nonzero. Since these denominators
are absent from the final determinant identity, the result extends by
continuity along regular eigenvalue branches. Vanishing denominators in
Eq.~\eqref{od:result} require a separate limiting procedure.

\endgroup
%======================================================================

\section{Conclusion and outlook}\label{sec:conclusion}
%======================================================================

In this work, we have derived exact finite-size determinant formulas
for the overlaps between integrable boundary states and transfer-matrix
eigenstates of the anti-periodic $XXZ$ and periodic $XYZ$ spin chains.
Our results address the problem left open in~\cite{qianzhang}
concerning the computation of boundary overlaps in the absence of
$U(1)$ symmetry. In particular, we have shown that the factorized
structure of the overlap formulas, consisting of a boundary-dependent
prefactor and a ratio of Gaudin-like determinants, persists in both
models for chains of even and odd lengths.

A common feature of our derivations is the separation of the dependence
on the boundary parameters from the overall normalization. Once the
boundary polynomial has been determined, a single reference matrix
element fixes the normalization for the entire family of boundary
states. Consequently, the spectral determinants remain unchanged under
variations of the boundary parameters.

The role of reflection symmetry is particularly transparent in the
anti-periodic $XXZ$ chain, where a common determinant representation
of the Bethe norm holds for both even and odd lengths. The reflection
symmetry of the transfer-matrix eigenvalue is sufficient to decompose
the norm determinant into even and odd blocks without imposing a
pairing condition on the Bethe roots. Interestingly, the evaluation
of the dimer and N\'eel reference overlaps reveals an interchange of
the two determinant blocks in the normalized overlap formulas as the
parity of the chain length changes.

The factorized structure extends naturally to the periodic $XYZ$ chain,
where the elliptic parametrization introduces additional features.
At even length and rational anisotropy, we have determined the overall
proportionality factor in the scalar-product formula of~\cite{SZZ}
under the stated regularity conditions. In the zero Fourier sector,
each reflection pair contributes a quadratic factor to the boundary
polynomial, while each reflection-fixed root contributes a linear one.
The reduction of the elliptic reflecting-end determinant to the even
Gaudin block establishes the normalized two-site overlap formula,
independently of the overall normalization of the Bethe vectors.

At odd length, the separation-of-variables approach allows us to
extend the analysis to arbitrary anisotropy. The two spin-parity
sectors of a regular isolated doublet share a common boundary
polynomial determined through the $TQ$ equation. Evaluating the
spectral projector between reciprocal boundary states fixes their
common normalization in terms of a ratio of Jacobian determinants
arising from the homogeneous spectral equations. Consequently, the
boundary overlaps for both spin parities can be computed directly
from the transfer-matrix eigenvalue and the boundary parameter,
without explicitly reconstructing the eigenstates.

The regular trigonometric limit of the periodic $XYZ$ chain provides
a consistency check of our results. For both even and odd lengths,
the normalized boundary overlaps reproduce the corresponding periodic
$XXZ$ formulas, illustrating how the magnetization sectors associated
with the restored $U(1)$ symmetry emerge from the elliptic model.

Several interesting questions remain open. For the even periodic
$XYZ$ chain, it would be desirable to extend the present results to
nonzero Fourier sectors and to Bethe-root configurations containing
singular roots or complete strings. Another natural question is
whether the separation-of-variables approach developed for the odd
chain can be adapted to even lengths, thereby extending the overlap
formulas to arbitrary anisotropy.

It would also be interesting to investigate the thermodynamic limit
of the determinant formulas obtained here. In particular, understanding
how the anti-periodic twist affects the extensive and subleading
contributions to the logarithm of the overlap may provide further
insight into quantum quenches in systems with broken $U(1)$ symmetry.
The exact finite-size overlaps derived in this work provide a
starting point for studying the post-quench dynamics of local
observables, correlation functions~\cite{CauxEssler,PiroliQuench}.

%======================================================================
\section*{Acknowledgments}
\addcontentsline{toc}{section}{Acknowledgments}
%======================================================================

We thank Yunfeng Jiang and Xin Zhang for helpful discussions. We acknowledge the use of ChatGPT for assistance with calculations and proofs. All statements in the manuscript have been independently verified, and the authors take full responsibility for its contents.
%======================================================================
\appendix
%======================================================================

\section{Supplementary derivations for the even \texorpdfstring{$XYZ$}{XYZ} chain}\label{app:even-xyz}

\providecommand{\ket}[1]{\lvert #1\rangle}
\providecommand{\bra}[1]{\langle #1\rvert}

\subsection{Reference scalar product and Bethe norm}\label{app:xyz-anchor}
%======================================================================

The scalar-product formula of~\cite{SZZ} determines the Bethe
norm~\eqref{eq:xyz-norm} up to the overall normalization factor
$\phi_2^{(\nu)}$. We fix this factor by comparing the on-shell
limit of the weighted scalar product with its evaluation at a suitably
chosen off-shell reference state. The latter factorizes into a product
of local spinors, allowing us to derive
Eqs.~\eqref{eq:xyz-anchorKet}--\eqref{eq:xyz-z-explicit}.

\paragraph{Scalar product and absolute normalization.}
Let $\bar u=(u_1,\ldots,u_n)$ be an on-shell solution of the Bethe
equations~\eqref{eq:xyz-bae} and $\bar w=(w_1,\ldots,w_n)$ a set of
distinct off-shell rapidities. Denoting the fixed-height scalar product
by $X_\ell(\bar w)={}_\nu\langle\bar u|\bar w\rangle^{(\ell)}$, where
$|\bar w\rangle^{(\ell)}$ is obtained from Eq.~\eqref{eq:xyz-fixed-height-ket}
by replacing $\bar u$ with $\bar w$, we introduce the weighted scalar
product~\cite{SZZ}
\begin{equation}\label{eq:xyz-y}
 Y_\nu(\bar w;0)=
 \sum_{\ell=0}^{Q-1}p_\nu^{-\ell}
 \frac{\theta_1(x+\ell\eta+U-V)}{\theta_1(x+\ell\eta)}
 X_\ell(\bar w).
\end{equation}
Here $U=\sum_{j=1}^n w_j$ and $V=\sum_{j=1}^n u_j$, as in
subsection~\ref{sec:xyz-norm}. The second argument of $Y_\nu(\bar w;0)$
specifies the value of the auxiliary Fourier parameter $r_{\rm aux}$
introduced in~\cite{SZZ}. Setting $r_{\rm aux}=0$ imposes neither
$U=V$ nor $\nu=0$.

In the diagonal Fourier sector, the scalar-product matrix at
$r_{\rm aux}=0$ is obtained by differentiating the transfer-matrix
eigenvalue~\eqref{eq:xyz-lambda} with respect to the Bethe roots.
The corresponding matrix elements and reference cofactor are
\begin{equation}\label{eq:additional-031}
T^0_{ik}
 =\rho_R^{-N}\partial_{u_i}\Lambda_\nu(w_k),\quad
W_n=\frac{\displaystyle\prod_{i<j} \theta_1(w_i-w_j)\theta_1(u_j-u_i)}
{\displaystyle\prod_{i,k}\theta_1(w_k-u_i)},\quad
 \mathcal D_{\rm ref}(\bar w)=\rho_R^{2Nn}\frac{\det T^0}{W_n}.
\end{equation}
The derivative is taken at fixed $w_k$, treating the Bethe roots as
independent variables before imposing the Bethe equations.

Provided that the corresponding cofactor system has full row rank,
the scalar-product formula of~\cite{SZZ} implies that
$Y_\nu(\bar w;0)/\mathcal D_{\rm ref}(\bar w)$ is independent of
$\bar w$. We may therefore determine this ratio by taking the on-shell
limit $\bar w\to\bar u$. In this limit, $U\to V$, and the Fourier sum in Eq.~\eqref{eq:xyz-y}
reduces to $D_\nu$ by Eqs.~\eqref{eq:xyz-fourier}
and~\eqref{eq:xyz-bilinear-pairing}. Meanwhile, the two terms in
Eq.~\eqref{eq:xyz-lambda} develop simple poles at $w_k=u_k$ whose
residues cancel by the Bethe equations. Consequently, the potential
double pole arising from differentiation for $i=k$ vanishes, while
differentiating the pole coefficient gives
\begin{equation}\label{eq:xyz-cofactor-diagonal}
\begin{aligned}
 &\lim_{w_k\to u_k}\theta_1(w_k-u_k)T^0_{ik}\\
 &\quad=\theta_1(\eta)
 \left.\partial_{u_i}\left[
 p_\nu^{-1}d(u_k)\prod_{j\ne k}f(u_k,u_j)
 -p_\nu a(u_k)\prod_{j\ne k}f(u_j,u_k)
 \right]\right|_{\text{on-shell}}\\[4pt]
 &\quad=\theta_1(\eta)p_\nu^{-1}d(u_k)
 \prod_{j\ne k}f(u_k,u_j)\,G_{ki},
\end{aligned}
\end{equation}
where the last equality follows from the definition of the Gaudin
matrix in Eq.~\eqref{eq:xyz-gaudin}.

Since $W_n\prod_{k=1}^n\theta_1(w_k-u_k)\to1$, taking the determinant
of Eq.~\eqref{eq:xyz-cofactor-diagonal} and using Eq.~\eqref{eq:xyz-cg}
gives $\mathcal D_{\rm ref}(\bar w)\to\mathcal C_G\det G/\rho_Q$.
Assuming $\mathcal C_G\det G\ne0$, we obtain by comparison with the
Bethe norm~\eqref{eq:xyz-norm}
\begin{equation}\label{eq:xyz-full-reference}
 \phi_2^{(\nu)}
 =\frac{D_\nu}{\mathcal C_G\det G}
 =\frac{Y_\nu(\bar w;0)}{\rho_Q\mathcal D_{\rm ref}(\bar w)},
\end{equation}
which holds for any regular off-shell
rapidities satisfying $\mathcal D_{\rm ref}(\bar w)\ne0$.

\paragraph{Construction of the reference ket.}
The independence of the ratio in Eq.~\eqref{eq:xyz-full-reference}
from $\bar w$ allows us to choose $w_j=\xi_{n+j}+h$, with $h=\eta/2$,
for which $d(w_j)=0$. At these rapidities, the action of the creation
operators simplifies owing to the regularity condition
$R_{\rm XYZ}(h)=P_{12}$.

Following the ordering of the creation operators in
Eq.~\eqref{eq:xyz-fixed-height-ket}, we denote by $|U_{\ell,j}\rangle$
the intermediate product state obtained after the action of
$B_n,\ldots,B_{j+1}$, with the accumulated scalar factors removed.
Explicitly,
\begin{equation}\label{eq:xyz-intermediate-ket}
|U_{\ell,j}\rangle
 ={}\bigotimes_{i=1}^{n+j}\phi(s_{\ell-j+i-1}+\xi_i)\otimes\bigotimes_{k=j+1}^{n} \phi(t_{\ell+n+j+1-k}-\xi_{n+k}),
\qquad 0\leq j\leq n.
\end{equation}
For $j=n$, the second tensor product is empty and $|U_{\ell,n}\rangle$
coincides with the reference state in Eq.~\eqref{eq:xyz-fixed-height-ket}.

Consider the action of $B_{\ell-j,\ell+j}(w_j)$ on
$|U_{\ell,j}\rangle$ in Eq.~\eqref{eq:xyz-intermediate-ket}. Since
$w_j=\xi_{n+j}+h$, the incoming auxiliary spinor in
Eq.~\eqref{eq:xyz-b-operator} is $\phi(t_{\ell+j}-\xi_{n+j})$.
Following the site ordering of the monodromy matrix~\eqref{eq:xyz-monodromy},
this spinor propagates from site $N$ to site $1$.

At each site $i>n+j$, the vertex--IRF correspondence~\cite{SZZ} raises
the auxiliary height by one and lowers the physical height by one.
After passing through these $n-j$ sites, the auxiliary spinor becomes
$\phi(t_{\ell+n}-\xi_{n+j})$. At site $n+j$, since $w_j-\xi_{n+j}=h$, the regularity condition
$R_{\rm XYZ}(h)=P_{12}$ exchanges the auxiliary and physical spinors,
leaving $\phi(t_{\ell+n}-\xi_{n+j})$ at this site and
$\phi(s_{\ell+n-1}+\xi_{n+j})$ in the auxiliary space. Across the remaining $n+j-1$ sites, the same correspondence lowers
the auxiliary height by one and raises the physical height by one at
each step. The resulting physical spinors constitute the product state
$|U_{\ell,j-1}\rangle$ in Eq.~\eqref{eq:xyz-intermediate-ket}, while
the outgoing auxiliary spinor becomes $\phi(s_{\ell-j}+\xi_{n+j})$.

Its contraction with the auxiliary covector gives
$-m_0(\xi_{n+j})/\gamma_{\ell-j}$, which, combined with the gauge
prefactor in Eq.~\eqref{eq:xyz-b-operator}, yields $\gamma_{\ell+j}$.
The product of the local vertex weights contributes $\rho_R^Na(w_j)$,
giving
\begin{equation}\label{eq:xyz-reference-step}
 B_{\ell-j,\ell+j}(w_j)|U_{\ell,j}\rangle
 =\rho_R^Na(w_j)\gamma_{\ell+j}|U_{\ell,j-1}\rangle.
\end{equation}
Iterating Eq.~\eqref{eq:xyz-reference-step} over $j=n,\ldots,1$
gives the product state $|U_{\ell,0}\rangle$ with the overall
prefactor $\rho_R^{Nn}\prod_{j=1}^n a(w_j)\gamma_{\ell+j}$,
establishing Eq.~\eqref{eq:xyz-anchorKet}.

The explicit expression for $Z_\ell$ in Eq.~\eqref{eq:xyz-z-explicit}
follows by inserting resolutions of the identity in the computational
spin basis between successive annihilation operators $\bar C_j$ in
Eq.~\eqref{eq:xyz-fixed-height-bra} and dividing the resulting scalar
product by $\prod_j a(w_j)$. The ordering of the monodromy matrix
fixes the auxiliary transition $\alpha_{j,i}\to\alpha_{j,i-1}$ and
the physical spin transition $\sigma_{j-1,i}\to\sigma_{j,i}$ at site $i$.

\paragraph{Evaluation of the reference cofactor.}
Having obtained the reference ket, it remains to evaluate the
denominator in Eq.~\eqref{eq:xyz-full-reference}. Temporarily retaining
the auxiliary parameter $r_{\rm aux}$ in the scalar-product matrix of~\cite{SZZ} and using $d(w_k)=0$, we divide column $k$ by $a(w_k)$
to obtain the reduced matrix
\begin{equation}\label{eq:additional-032}
\begin{aligned}
 \widehat T_{ik}(r_{\rm aux})
 ={}&p_\nu\prod_{j=1}^{n}f(u_j,w_k)
 \frac{\theta_1'(0)}{\theta_1(r_{\rm aux})}\\
 &\times\left[
 \frac{\theta_1(w_k-u_i+r_{\rm aux})}{\theta_1(w_k-u_i)}
 -\frac{\theta_1(w_k-u_i-\eta+r_{\rm aux})}{\theta_1(w_k-u_i-\eta)}
 \right].
\end{aligned}
\end{equation}
In the limit $r_{\rm aux}\to0$, we recover
$\widehat T_{ik}(0)=T^0_{ik}/a(w_k)$. By multilinearity of the determinant, each row contributes either
the first or the second term in Eq.~\eqref{eq:additional-032}.
Let $I\subseteq\{1,\ldots,n\}$ denote the subset of rows in which
the second term is selected. The corresponding determinant is an
elliptic Cauchy determinant with shifted rapidities
$u_i^{(I)}=u_i+\eta\mathbf{1}_{i\in I}$.

Applying the elliptic Cauchy determinant identity~\cite{Cauchy}
cancels the off-shell Vandermonde factor in $W_n$. The shifted-root
Vandermonde and the remaining mixed products, combined with the
scattering factors in Eq.~\eqref{eq:additional-032}, reproduce
$\mathcal P_I$ defined in Eq.~\eqref{eq:xyz-refproduct}. We thus obtain
\begin{equation}\label{eq:additional-033}
\begin{aligned}
 \frac{\rho_R^{2Nn}\det\widehat T(r_{\rm aux})}{W_n}
 ={}&\rho_R^{2Nn}p_\nu^n\theta_1'(0)^n\\
 &\times\sum_{I\subseteq\{1,\ldots,n\}}
 (-1)^{m_I}\mathcal P_I
 \frac{\theta_1(r_{\rm aux}+U-V-m_I\eta)}{\theta_1(r_{\rm aux})},
\end{aligned}
\end{equation}
where $m_I=|I|$.

Since every matrix element of $\widehat T(r_{\rm aux})$ remains
finite as $r_{\rm aux}\to0$, the apparent pole on the right-hand side
of Eq.~\eqref{eq:additional-033} cancels after summation over $I$.
Expanding to first order in $r_{\rm aux}$ therefore gives
\begin{equation}\label{eq:xyz-reduced-cofactor}
\mathcal D_* =\frac{\mathcal D_{\rm ref}(\bar w)}
 {\displaystyle\prod_{k=1}^n a(w_k)}=\rho_R^{2Nn}p_\nu^n\theta_1'(0)^{n-1}
 \sum_{I\subseteq\{1,\ldots,n\}}
 (-1)^{m_I}\theta_1'(U-V-m_I\eta)\mathcal P_I,
\end{equation}
establishing Eq.~\eqref{eq:xyz-denom}. Similarly, the factorized reference ket gives
$X_\ell(\bar w)/\prod_k a(w_k)=Z_\ell$. Dividing both the numerator
and denominator of Eq.~\eqref{eq:xyz-full-reference} by the common
factor $\prod_k a(w_k)$ thus establishes Eq.~\eqref{eq:xyz-phi2}
whenever $\mathcal D_*\ne0$.

\paragraph{Homogeneous limit.}
Although the homogeneous limit can be taken directly in
Eq.~\eqref{eq:xyz-reduced-cofactor}, the determinant representation in
Eq.~\eqref{eq:additional-033} allows us to identify the root configurations
for which $\mathcal D_*$ necessarily vanishes.

Setting $w_k=h+\delta_k$ and taking $r_{\rm aux}\to0$ in
Eq.~\eqref{eq:additional-032}, we extract the common factor
$p_\nu\prod_{j=1}^n f(u_j,w_k)$ from column $k$, leaving the matrix
element $\zeta(\delta_k+h-u_i)-\zeta(\delta_k-h-u_i)$, where $\zeta$
is defined in subsection~\ref{sec:xyz-kboundary}. Expanding each column in $\delta_k$, terms with repeated Taylor orders
vanish by antisymmetry of the determinant. The terms of lowest possible
total degree therefore involve the orders $0,\ldots,n-1$ and generate
the Vandermonde factor $\prod_{i<j}(\delta_j-\delta_i)$. After cancellation
against the corresponding factor in $W_n$, the homogeneous limit gives
\begin{equation}\label{eq:xyz-homogeneous-cofactor}
 \mathcal D_*
 \propto
 \det_{1\leq i,k\leq n}
 \left(
 [\delta^{k-1}]
 \big[
 \zeta(\delta+h-u_i)-\zeta(\delta-h-u_i)
 \big]
 \right),
\end{equation}
where the omitted prefactor is nonzero under the stated regularity
conditions.

By the oddness of $\zeta$, reflecting a Bethe root $u_i\mapsto-u_i$
is equivalent to replacing $\delta\mapsto-\delta$ in
Eq.~\eqref{eq:xyz-homogeneous-cofactor}. Moreover, the difference of the
logarithmic derivatives is doubly periodic in $u_i$, so that every
reflection-fixed root gives an even function of $\delta$. Consequently, in each odd-order column, the entries associated with a
reflection pair have opposite signs, while those associated with
reflection-fixed roots vanish. Following the root ordering in
Eq.~\eqref{ev:roots}, all odd-order columns therefore belong to an
$r$-dimensional subspace. Since $n=2r+k_F$, the number of odd-order columns is
$\lfloor n/2\rfloor=r+\lfloor k_F/2\rfloor$. For $k_F\geq2$, these
columns are necessarily linearly dependent, implying $\mathcal D_*=0$.

Among the configurations in Eq.~\eqref{ev:roots}, this occurs for the
three-fixed-root configuration. In this case, the normalization factor
$\phi_2^{(\nu)}$ can still be determined from Eq.~\eqref{eq:xyz-full-reference}
using a generic off-shell reference with $\mathcal D_{\rm ref}(\bar w)\ne0$.

\subsection{Gauge dependence of the Bethe norm}\label{app:xyz-gauge-proof}

We derive the gauge dependence of $\phi_2^{(\nu)}$ in
Eq.~\eqref{eq:xyz-phi2-gauge} under the regularity conditions of
Appendix~\ref{app:xyz-anchor}, with simple Bethe roots, $\det G\ne0$
and $\mathcal D_*\ne0$. We assume that the left and right Bethe states
belong to the spin sector specified by the sum rule~\eqref{eq:xyz-fourier-lift}.
Keeping the gauge of the left Bethe covector fixed, we first determine
the dependence of the right Bethe state on $x$ and $y$. The corresponding
dependence of the left Bethe state follows from crossing symmetry.

\subsubsection{Uniqueness of the Baxter function}\label{app:xyz-baxter-uniqueness}

With the integer lift $\widehat\nu$ fixed by Eq.~\eqref{eq:xyz-fourier-lift},
we define the Baxter function
$q_\nu(z)=e^{-\pi i\widehat\nu z}\prod_{j=1}^n\theta_1(z-u_j)$.
Since $e^{i\pi\eta\widehat\nu}=p_\nu$, Eq.~\eqref{eq:xyz-lambda} gives
\begin{equation}\label{eq:xyz-baxter-tq}
 \rho_R^{-N}\Lambda_\nu(z)q_\nu(z)
 =a(z)q_\nu(z-\eta)+d(z)q_\nu(z+\eta).
\end{equation}

Following the height convention of Eq.~\eqref{ev:path-heights}, we
consider a balanced path $I$ with $\ell_0=\ell_N=0$ and increments
$\epsilon_i=\ell_i-\ell_{i-1}=\pm1$. A nonzero initial height $\ell$
is incorporated through the shift $S\mapsto S+\ell\eta$. For
$S\in\mathbb C$, the corresponding Baxter product state is~\cite{SZZ}
\begin{equation}\label{eq:xyz-baxter-column}
 |\Phi_I(z;S)\rangle
 =\bigotimes_{i=1}^{N}
 \phi\bigl(S+\ell_{i-1}\eta-\epsilon_i(z-h-\xi_i)\bigr).
\end{equation}
By the triangular action of the transfer matrix~\cite{SZZ}, the projection
${}_\nu\langle\bar u|\Phi_I(z;S)\rangle$ satisfies the same Baxter
equation as $q_\nu(z)$. Using the quasi-periodicity of the spinors
\eqref{eq:xyz-spinors} and $\sum_i\epsilon_i\ell_{i-1}=-n$, its
multipliers under $z\mapsto z+1$ and $z\mapsto z+\tau$ are $\chi_z$
and $\chi_x e^{-\pi in\tau-2\pi inz+\pi i\sum_i\xi_i}$, respectively.
These coincide with those of $q_\nu(z)$ by the spin-sector sum
rule~\eqref{eq:xyz-fourier-lift}.

Within this class of degree-$n$ theta functions, the solution of
Eq.~\eqref{eq:xyz-baxter-tq} is unique up to an overall multiplicative
constant. Indeed, adding a sufficiently small multiple of another
solution to $q_\nu(z)$ continuously deforms its simple zeros while
preserving both multipliers. The unit-period multiplier fixes the
exponential prefactor, and evaluating Eq.~\eqref{eq:xyz-baxter-tq}
at the deformed zeros gives the same Bethe equations~\eqref{eq:xyz-bae}.
Since $\det G\ne0$, the roots are locally unique and remain unchanged.

Consequently, ${}_\nu\langle\bar u|\Phi_I(z;S)\rangle$ is proportional
to $q_\nu(z)$. The same argument applies to an analytic family of
solutions starting from a nonzero multiple of $q_\nu(z)$ with a fixed
unit-period multiplier, in which case the other multiplier must also
remain fixed.

\subsubsection{Dependence on the gauge parameters}

\paragraph{Projection of the reference ket.}
Consider the balanced path $I$ consisting of $n$ upward steps followed
by $n$ downward steps. For $S=x-1/2$, we write the projection as
\begin{equation}\label{eq:xyz-baxter-projection}
 {}_\nu\langle\bar u|\Phi_I(z;x-1/2)\rangle
 =c_\nu(x)q_\nu(z).
\end{equation}
Here $c_\nu(x)$ is independent of $z$.

Replacing $x$ by $x+\ell\eta$ and setting $z=h-y$ reproduces the spinor
part of the reference ket~\eqref{eq:xyz-anchorKet} at
$w_j=\xi_{n+j}+h$. Combining the gauge factors
$\prod_{j=1}^n\gamma_{\ell+j}$ with the weight of each height $\ell$
in $Y_\nu(\bar w;0)$, we collect the $x$-dependence in the Fourier sum
\begin{equation}\label{eq:xyz-gauge-trace} A_\nu(x)=\sum_{\ell=0}^{Q-1}p_\nu^{-\ell}\widetilde A_\nu(x+\ell\eta),\qquad \widetilde A_\nu(x)=\frac{\theta_1(x+U-V)c_\nu(x)}
 {\displaystyle\prod_{j=0}^{n}\theta_1(x+j\eta)},
\end{equation}
where $U=\sum_{j=1}^n w_j$ and $V=\sum_{j=1}^n u_j$.

The derivation of Eq.~\eqref{eq:xyz-full-reference} uses the left Bethe
covector only through its eigenvalue equation. We may therefore fix its
gauge and vary the parameters $x,y$ of the right ket independently.
With $\mathcal D_{\rm ref}(\bar w)=\mathcal D_*\prod_{j=1}^n a(w_j)$,
the pairing becomes
\begin{equation}\label{eq:xyz-gauge-pairing}
{}_\nu\langle\bar u|\bar u;x,y\rangle_\nu =\frac{\mathcal C_G\det G}{\rho_Q\mathcal D_*}
 \frac{Y_\nu(\bar w;0)}{\displaystyle\prod_{j=1}^n a(w_j)}=\frac{\mathcal C_G\det G}{\rho_Q\mathcal D_*}
 \rho_R^{Nn}\left(\frac{2}{\theta_2(0)}\right)^n
 q_\nu(h-y)A_\nu(x).
\end{equation}
All dependence on $y$ is contained in $q_\nu(h-y)$. It remains to
determine $A_\nu(x)$.

\paragraph{Quasi-periodicity and cancellation of poles.}
For the chosen path, $\sum_{i=1}^{N}\ell_{i-1}=n^2$. The
quasi-periodicity of the spinors and the sum rule~\eqref{eq:xyz-fourier-lift}
imply that $\widetilde A_\nu(x+1)=(-1)^{\widehat\nu}\widetilde A_\nu(x)$
and $\widetilde A_\nu(x+\tau)=e^{\pi i\widehat\nu\tau}\widetilde A_\nu(x)$,
while reindexing the Fourier sum in Eq.~\eqref{eq:xyz-gauge-trace}
gives $A_\nu(x+\eta)=p_\nu A_\nu(x)$. Since $\eta=2P/Q$ with $P$ and
$Q$ coprime, $e^{-\pi i\widehat\nu x}A_\nu(x)$ is an elliptic function
with periods $1/M_Q$ and $\tau$, where $M_Q=Q/\gcd(Q,2)$. All possible
poles arise from the zeros of $\theta_1(x+j\eta)$ and are therefore
equivalent to the origin modulo these periods. By the residue theorem,
it suffices to exclude poles of order greater than one.

Suppose that $d_0\geq2$ denominator factors in $\widetilde A_\nu(x)$
vanish simultaneously at $x=x_\star$, with $x_\star$ chosen real
modulo $\tau$. We shall show that $c_\nu(x)$ has a zero of order at
least $d_0-1$ at this point. The corresponding heights satisfy
$x_\star+j\eta\in\mathbb Z$ and are separated by $M_Q$ steps along
the ascending part of the path. Reversing the steps on any nonempty
subset of the $d_0-1$ intervening segments produces a path whose net
height displacement $E=\ell_N$ equals $-2M_Q$ times the number of
reversed segments. Since $E\eta\in2\mathbb Z$, the auxiliary gauge
closes, and the corresponding projection satisfies the Baxter
equation~\eqref{eq:xyz-baxter-tq} with its original unit-period multiplier.

Under $z\mapsto z+\tau$, however, the identity
$\sum_i\epsilon_i\ell_{i-1}=(E^2-N)/2$ implies that the multiplier
differs from that of the balanced path by
$e^{\pi i(Ex+\eta E^2/2)}=e^{\pi iE\delta}$, where $x=x_\star+\delta$.
At $\delta=0$, the reversed and balanced paths thus have the same
multipliers. If the reversed projection were nonzero, its lowest
nonvanishing Taylor coefficient in $\delta$ would therefore be
proportional to $q_\nu(z)$. Dividing out the corresponding power of
$\delta$ and applying the uniqueness argument of
subsection~\ref{app:xyz-baxter-uniqueness} would force the second
multiplier to remain fixed, contradicting its dependence on $\delta$.
Hence every reversed projection vanishes identically.

By the identities $\phi(-1-z)=\phi(z)$ and $\phi(z+2)=\phi(z)$,
reversing a segment amounts to replacing $\delta$ by $-\delta$ in
its local spinors. The alternating sum over all subsets of segment
reversals thus replaces the tensor product on each intervening segment
by the difference of its values at $\delta$ and $-\delta$. Each
difference is of order $O(\delta)$, and only the original projection
survives the summation. Consequently,
$c_\nu(x_\star+\delta)=O(\delta^{d_0-1})$, leaving at most a simple
pole in each term of the Fourier sum. The elliptic function
$e^{-\pi i\widehat\nu x}A_\nu(x)$ is therefore holomorphic and hence
constant, establishing $A_\nu(x)\propto e^{\pi i\widehat\nu x}$.

\paragraph{Gauge dependence of the Bethe norm.}
Equation~\eqref{eq:xyz-gauge-pairing} now gives the right gauge factor
$e^{\pi i\widehat\nu x}q_\nu(h-y)$. Under the crossing
transformation~\eqref{eq:xyz-crossing}, we have $x^c=x$, $y^c=\eta-y$,
$\bar u^c=-\bar u$ and $\nu\mapsto-\nu$. Since $w_k^c=\eta-w_k$, the
differences of logarithmic derivatives obtained from
Eq.~\eqref{eq:additional-032} at $r_{\rm aux}=0$ remain unchanged by
the oddness of $\zeta$, preserving the regularity of the reference
cofactor.

The crossed Baxter function evaluated at $h-y^c=y-h$ gives
$(-1)^n q_\nu(h-y)$. Thus the left gauge factor is
$e^{-\pi i\widehat\nu x}q_\nu(h-y)$ up to a multiplicative constant.
At equal gauges, the two $x$-dependent phases cancel, giving
\begin{equation}\label{eq:xyz-gauge-norm}
D_\nu\propto q_\nu(h-y)^2\propto e^{2\pi i\widehat\nu y} \prod_{j=1}^{n}\theta_1(y+u_j-h)^2.
\end{equation}
Since $\mathcal C_G$ and $\det G$ in Eq.~\eqref{eq:xyz-norm} are gauge
independent, Eq.~\eqref{eq:xyz-gauge-norm} establishes the
factorization~\eqref{eq:xyz-phi2-gauge}.

\subsection{Boundary polynomial and winding paths}\label{ev:app:zero}

We establish the boundary dependence of the overlaps in
Eq.~\eqref{ev:amplitudes} and show that only balanced height paths
contribute to the cyclic trace in Eq.~\eqref{ev:balanced-trace}.
Throughout this subsection, we consider the homogeneous chain in the
zero Fourier sector under the regularity conditions of
subsection~\ref{ev:sec:results}.

\paragraph{Projection onto closed height paths.}
Following the height convention of Eq.~\eqref{ev:path-heights}, we
consider paths with initial height $\ell_0=\ell$, increments
$\epsilon_i=\ell_i-\ell_{i-1}=\pm1$ and net height displacement
$E=\ell_N-\ell\in Q\mathbb Z$. Such paths close modulo $Q$, with $E=0$
corresponding to balanced paths.

Extending Eq.~\eqref{ev:path-data} to these configurations, we define
\begin{equation}\label{ev:app:path}
V_I(\tilde y)=\bigotimes_{i=1}^{N}
\phi(S+\ell_{i-1}\eta+\epsilon_i\tilde y),\qquad
 Y_I(z)={}_0\bra{\bu}V_I(h-z).
\end{equation}
For a balanced path, $V_I(h-z)$ coincides with the homogeneous
specialization of Eq.~\eqref{eq:xyz-baxter-column}, with the initial
height incorporated through the shift $S\mapsto S+\ell\eta$. Since $E\eta\in2\mathbb Z$, the auxiliary gauge matrices at the two
ends coincide. The triangular action of the transfer matrix~\cite{SZZ}
therefore applies to all closed paths. Writing
$\lambda(z)=\rho_R^{-N}\Lambda_0(z)$, we obtain
\begin{equation}\label{ev:app:TQ}
 \lambda(z)Y_I(z)
 =\theta_1(z+h)^N Y_I(z-\eta)
 +\theta_1(z-h)^N Y_I(z+\eta).
\end{equation}
By Eq.~\eqref{eq:xyz-lambda}, the Baxter function $q(z)$ satisfies the
same equation, both $Y_I(z)$ and $q(z)$ have period two.

\paragraph{Uniqueness along a height orbit.}
For later use in Appendix~\ref{ev:app:sos-simple}, consider an entire
$Q\eta$-periodic solution $Y(z)$ of Eq.~\eqref{ev:app:TQ} with the two
terms on the right multiplied by $p$ and $p^{-1}$, respectively, where
$p^Q=1$. Introducing the discrete Wronskian
\begin{equation}\label{ev:app:height-wronskian}
 \mathcal W(z)=
 \frac{q(z-\eta)Y(z)-p\,q(z)Y(z-\eta)}
 {\theta_1(z-h)^N},
\end{equation}
and subtracting the corresponding Baxter equations gives
$\mathcal W(z+\eta)=p\mathcal W(z)$. Using the function $\mathcal R$
introduced before Eq.~\eqref{ev:root-residues}, we further obtain
\begin{equation}\label{ev:app:orbit-quotient}
 \frac{Y(z)}{q(z)}
 -p\frac{Y(z-\eta)}{q(z-\eta)}
 =\frac{\mathcal W(z)}{\mathcal R(z-h)}.
\end{equation}
Summing Eq.~\eqref{ev:app:orbit-quotient} over $z+j\eta$, with weights
$p^{-j}$ and $j=0,\ldots,Q-1$, the left-hand side telescopes to zero
by periodicity, while the right-hand side reduces to $Qs_q\mathcal W(z)$
by Eq.~\eqref{ev:partial-fractions}.

Since $s_q\ne0$ by Eq.~\eqref{ev:gid}, we have $\mathcal W(z)=0$,
implying $Y(z)/q(z)=pY(z-\eta)/q(z-\eta)$. Any pole of this quotient
would require two zeros of $q$ separated by $\eta$, which is excluded
by the regularity conditions. The quotient is therefore entire.

\paragraph{Removal of winding paths.}
Taking $Y=Y_I$ and $p=1$, we determine the quasi-periodicity of
$Y_I(z)/q(z)$ from the local spinors in Eq.~\eqref{ev:app:path}.
Using $\sum_i\epsilon_i(\ell_{i-1}-\ell)=(E^2-N)/2$, together with
the sum rule~\eqref{eq:xyz-fourier-lift} and the spin eigenvalues
following Eq.~\eqref{eq:xyz-global-spin-operators}, we obtain
\begin{equation}\label{ev:app:orbit-multipliers}
\frac{Y_I(z+1)}{q(z+1)} =\frac{Y_I(z)}{q(z)},\qquad \frac{Y_I(z+\tau)}{q(z+\tau)} =(-1)^{E/2}e^{\pi i ES}\frac{Y_I(z)}{q(z)}.
\end{equation}
For $E=0$, the quotient is entire and doubly periodic, hence constant.
Thus every balanced projection is proportional to $q(z)$.

For $E\ne0$ and real $S$, both multipliers in
Eq.~\eqref{ev:app:orbit-multipliers} have unit modulus. The quotient
is therefore bounded and constant by Liouville's theorem. Since the
second multiplier differs from unity for generic real $S$, this constant
must vanish. Analyticity in $S$ then gives $Y_I(z)=0$ for arbitrary
complex $S$, establishing the restriction to balanced paths in
Eq.~\eqref{ev:balanced-trace}.

\paragraph{Factorization of the boundary polynomial.}
Since every balanced projection is proportional to $q(z)$, it vanishes
at each Bethe root $u_i$. Taking $\ell=0$ and choosing the step orders
$(+,-)$ and $(-,+)$ independently on each pair of sites gives the
two-site blocks $F(S+h,u_i)$ and $F(S-h,-u_i)$, respectively, where
$F(C,x)=\phi(C-x)\otimes\phi(C+x)$. By multilinearity in the individual
blocks, the overlap $ {}_0\langle\bar u|B\rangle$ therefore vanishes
whenever $\ket b$ belongs to their linear span. In terms of the Bell
coefficients defined in Eq.~\eqref{eq:bell-dict}, the Jacobi addition
formulas give
\begin{equation}\label{ev:bell-path}
 \sqrt{2}\bigl(\beta_j(F(C,x))\bigr)_{j=1}^{4}
 =
 \begin{pmatrix}
 -\theta_1(x)\theta_2(C)\\
 \theta_2(x)\theta_1(C)\\
 \theta_3(x)\theta_4(C)\\
 -\theta_4(x)\theta_3(C)
 \end{pmatrix}.
\end{equation}
In particular, the first component gives
$\det[\phi(S+x),\phi(S-x)]=\theta_1(x)\theta_2(S)$.

For each reflection pair $\{z_a,-z_a\}$, rescaling the $j$-th Bell
coefficient by $\theta_j(-h)/\theta_j(z_a)$ maps the two blocks
associated with $u_i=z_a$ to $\phi(S+\eta)\otimes\phi(S)$ and
$\phi(S-\eta)\otimes\phi(S)$, respectively. Since the two first
spinors are linearly independent for generic $S$, their linear
combinations generate all product states with second spinor $\phi(S)$.
Varying $S$ therefore generates a dense subset of the two-site states
whose coefficient matrices have rank one, owing to the nonconstant
component ratio of $\phi(S)$. In the original Bell coordinates, the
determinant defining this quadratic surface is $-\det\mathsf K_b(z_a)$
by Eq.~\eqref{eq:xyz-k-polynomial}. Hence $\det\mathsf K_b(z_a)$
divides the overlap polynomial. Distinct reflection pairs yield
nonproportional quadratic factors, since the even degree-two elliptic
function $\theta_3(z)^2/\theta_4(z)^2$ separates distinct reflection
orbits.

For each reflection-fixed root $f_j\in\FF$, the identity
$\theta_j(f_j)=0$ implies that both blocks lie in the hyperplane
$\beta_j=0$. Their first spinors have determinant
$\theta_1(h-f_j)\theta_2(S)$, which is nonzero for generic $S$ by the
regularity condition $q(h)\ne0$. As $S$ varies, the first block spans
the entire hyperplane by linear independence of the three remaining
theta functions in Eq.~\eqref{ev:bell-path}. The two blocks therefore
generate infinitely many distinct projective lines in this hyperplane.
Since a nonzero polynomial on the projective plane can have only
finitely many linear factors, the overlap must vanish identically on
$\beta_j=0$. Consequently, $\beta_j$ divides the overlap polynomial.

The quadratic and linear factors obtained above exhaust the polynomial
degree, since $2r+k_F=n$, establishing
$ {}_0\langle\bar u|B\rangle=\alpha_{\rm L}\cP_b$. For the remaining
two amplitudes, the crossing symmetry~\eqref{eq:xyz-local-crossing}
gives $t(u)^{\mathsf T}=(J^{\otimes N})^{-1}t(-u)J^{\otimes N}$.
The evenness and nondegeneracy of the transfer-matrix eigenvalue then
imply that $(\ket{\bu}_0)^{\mathsf T}J^{\otimes N}$ is proportional
to $ {}_0\bra{\bu}$. Since $J\otimes J$ acts on the four Bell
coefficients with signs $(+,-,+,-)$, we have
$\cP_{(J\otimes J)b}=\sigma_F\cP_b$. Together with the algebraic
duality convention~\eqref{eq:xyz-k-state}, this gives
$(\ket{B})^{\mathsf T}\ket{\bu}_0=\alpha_{\rm R}\cP_b$ and
$\langle B|\bu\rangle_0=\sigma_F\alpha_{\rm R}\cP_b$, completing the
proof of Eq.~\eqref{ev:amplitudes}.

\subsection{Projection onto the balanced SOS space}\label{ev:app:project}

We establish the projection identities in Eq.~\eqref{ev:projection} and
evaluate the cyclic scalar product in Eq.~\eqref{ev:SOSnorm}. The
vertex--face correspondence relates the $XYZ$ transfer matrix to a
transfer matrix acting on balanced height paths. We first establish
the simplicity of the selected eigenvalue in this space, which determines
the projected wavefunctions up to overall multiplicative constants.

\subsubsection{The face transfer matrix}

Consider an elementary face with upper heights $(d,k)$ and lower heights
$(d',k')$, where adjacent heights differ by one. The incoming and outgoing
spin configurations are $(k-k',k'-d')$ and $(d-d',k-d)$, respectively.
In the normalization of Eq.~\eqref{ev:app:TQ}, the local face weights are
\begin{equation}\label{ev:app:face-weights}
 w(k,k';d,d'\mid u-h)=
 \begin{cases}
 \theta_1(u+h),&d'\ne k,\\[5pt]
 \displaystyle\theta_1(u-h)\frac{\varpi_{k'}}{\varpi_k},
 &d'=k,\ d\ne k',\\[9pt]
 \displaystyle\frac{\theta_2(S+k\eta-(k'-k)(u-h))}{\rho_R\varpi_k},
 &d'=k,\ d=k',
 \end{cases}
\end{equation}
where $\varpi_k=\theta_2(S+k\eta)$ was introduced in
subsection~\ref{ev:sec:balanced-paths}.

Multiplying the local weights along a periodic row defines the face
transfer matrix $W(u)$. Let $V(\tilde y)$ denote the matrix whose columns
are the product states $V_I(\tilde y)$ in Eq.~\eqref{ev:app:path}, indexed
by the balanced paths $I=(\ell,X)$ of Eq.~\eqref{ev:path-heights}.
Since the auxiliary gauge matrices at the two ends coincide, the
vertex--face correspondence~\cite{SZZ} gives
$\rho_R^{-N}t(u)V(\tilde y)=V(\tilde y)W(u)$.

Direct substitution of the local weights in Eq.~\eqref{ev:app:face-weights}
gives the crossing relation
\begin{equation}\label{ev:app:face}
 w(k',k;d',d\mid -u-h)
 =-(d-d')(k-k')\frac{\varpi_k}{\varpi_{k'}}w(k,k';d,d'\mid u-h).
\end{equation}
Multiplying Eq.~\eqref{ev:app:face} along a periodic row cancels the
vertical spin signs, while the height-dependent factors combine into the
ratio of the corresponding path weights $D_I$ defined in
Eq.~\eqref{ev:path-data}. Writing $\mathsf D=\operatorname{diag}(D_I)$,
we therefore obtain $W(-u)^{\mathsf T}=\mathsf D W(u)\mathsf D^{-1}$.

\subsubsection{Simplicity of the selected eigenvalue}\label{ev:app:sos-simple}

The space of balanced height paths has dimension $Q\binom{2n}{n}$,
accounting for the $Q$ initial heights and the possible positions of
the $n$ downward steps. Since the vertex--face transformation need not
be invertible on this space, the nondegeneracy of the $XYZ$ eigenvalue
alone does not establish the simplicity of the corresponding SOS eigenvalue.
We establish this property by introducing an auxiliary twist and generic
inhomogeneities, followed by analytic continuation to the homogeneous
periodic chain.

\paragraph{Auxiliary twist and inhomogeneities.}
Introduce the inhomogeneities $\bar\xi=(\xi_1,\ldots,\xi_N)$ and an
auxiliary twist $\mathfrak z$ by assigning the weight
$\mathfrak z^{\ell_{\rm top}-\ell_{\rm bot}}$ to the vertical edge
connecting the initial heights of the upper and lower paths, where
the height difference is evaluated before reduction modulo $Q$.
The coordinate wavefunction in Eq.~\eqref{ev:coord} acquires the Fourier
factor $p_\mu^{-\ell}$, with $p_\mu=e^{i\pi\eta\mu}$ and
$\mu=0,\ldots,Q-1$, while the one-particle factor in
Eq.~\eqref{ev:coordinate-factor} becomes
\begin{equation}\label{ev:shifted-wave}
\begin{aligned}
 g_{\bar\xi}(i,d;u)
 ={}&\prod_{j<i}\theta_1(u-\xi_j+h)
 \prod_{j>i}\theta_1(u-\xi_j-h)\\
 &\times\frac{\theta_2(S+d\eta-u+\xi_i+h)}{\rho_R\varpi_d\varpi_{d+1}}.
\end{aligned}
\end{equation}
The two possible vertical height shifts,
$\ell_{\rm top}-\ell_{\rm bot}=\pm1$, multiply the two diagonal
contributions to the action of the transfer matrix on the Bethe
vector by $p$ and $p^{-1}$, respectively, where
$p=\mathfrak z p_\mu$. Dividing the transfer matrix by $\mathfrak z$
gives the twist $\mathfrak z^{-2}$ in the conventions of~\cite{lbt}.

Denote the transfer-matrix eigenvalue and the corresponding root product
along a given branch by $\widetilde\lambda(u)$ and
$\widetilde q(u)=\prod_{j=1}^n\theta_1(u-u_j)$, respectively.
Using the vacuum functions defined in Eq.~\eqref{eq:xyz-building}, we obtain
\begin{equation}\label{ev:app:twist}
 \widetilde\lambda(u)\widetilde q(u)
 =p\,a(u)\widetilde q(u-\eta)+p^{-1}d(u)\widetilde q(u+\eta).
\end{equation}
For regular roots, the Bethe equations follow by requiring the
right-hand side to vanish at each $u=u_j$.

\paragraph{Counting the eigenvalues.}
Dividing the Bethe equations by $p$ and taking $\mathfrak z\to\infty$
gives $a(u_j)\widetilde q(u_j-\eta)=0$, with a solution
$u_j=\xi_{x_j}-h$ for each $X$. For generic inhomogeneities, the
Jacobian is diagonal with nonzero entries
$a'(u_j)\widetilde q(u_j-\eta)$, so the implicit function theorem
ensures the continuation of each solution to sufficiently large
finite $\mathfrak z$.

The corresponding wavefunction has a nonzero component at the
downward-step positions $X$. Indeed, assigning the root $\xi_i-h$ to
a position beyond site $i$ produces a zero in the first product of
Eq.~\eqref{ev:shifted-wave}. Only the ordered assignment survives,
with nonzero factors for generic $S$ and $\bar\xi$.
Substituting these roots into Eq.~\eqref{ev:app:twist} gives
\begin{equation}\label{ev:app:large-twist}
 \lim_{\mathfrak z\to\infty}\frac{\widetilde\lambda(u)}{\mathfrak z}=p_\mu\prod_{i\notin X}\theta_1(u-\xi_i+h)\times\prod_{i\in X}\theta_1(u-\xi_i-h).
\end{equation}
The zeros distinguish the different subsets $X$, while the coprimality
of $P$ and $Q$ distinguishes the $Q$ Fourier phases. Thus, for
sufficiently large finite $\mathfrak z$, these joint eigenvalues exhaust
the dimension of the balanced SOS space.

\paragraph{Continuation to the periodic chain.}
We now follow the eigenvalue branches obtained in the large-$\mathfrak z$
limit to the homogeneous periodic chain and show that only one branch
can reach the selected eigenvalue $\lambda(u)=\rho_R^{-N}\Lambda_0(u)$.
Consider a holomorphic one-parameter family connecting a generic point
in the large-$\mathfrak z$ regime to $(\mathfrak z,\bar\xi)=(1,\mathbf0)$,
with $\mathfrak z\ne0$ throughout. After clearing the denominators,
the two terms in each Bethe equation acquire identical multipliers
under individual root shifts by $1$ and $Q\tau$, since $Q\eta=2P$.
The Bethe equations thus define an analytic set with roots on the
compact space $(\mathbb C/(\mathbb Z+Q\tau\mathbb Z))^n$.

Since the initial solutions are simple, the irreducible components
containing them are one-dimensional and project nontrivially onto the
parameter domain. Compactness of the root space ensures that this
projection is proper, yielding a finite branched covering after
normalization. The solutions can therefore be continued to the
homogeneous endpoint along a path avoiding isolated branch and singular
values. A generic linear combination of finitely many transfer matrices
separates the distinct joint eigenvalues at both endpoints. The
factorization of its characteristic polynomial into linear factors near
the initial point extends analytically along the branches, so that the
limiting eigenvalues are counted with their algebraic multiplicities.
The Baxter equation~\eqref{ev:app:twist} remains valid even when roots
coalesce, as follows by taking the limit away from the zeros of the
limiting root product and extending the undivided equation by analyticity.

Suppose that a branch reaches $\lambda(u)$, and denote its limiting
root product by $Y(u)$. Since $p^Q=1$ at the endpoint, the argument
following Eq.~\eqref{ev:app:orbit-quotient} implies that $Y(u)/q(u)$
is entire and satisfies $Y(u)/q(u)=pY(u-\eta)/q(u-\eta)$. The quotient
is one-periodic and acquires a constant multiplier under $u\mapsto u+\tau$.
Its Fourier expansion therefore contains a single mode, giving
\begin{equation}\label{ev:app:fourier-mode}
 Y(u)\propto e^{2\pi iju}q(u),
 \qquad p=e^{2\pi ij\eta},
 \qquad j\in\mathbb Z.
\end{equation}

The exponential factor can be removed by shifting one Bethe root by
$-j\tau$. The simultaneous replacement $p\mapsto pe^{-2\pi ij\eta}$
leaves both terms in the Baxter equation invariant after division by
the root product and reduces the adjusted phase to $\mathfrak z$ along
the branch. The remaining root representatives can then be aligned
with $\bu$ by permutations and period shifts with zero total
$\tau$-component.

All branches reaching $\lambda(u)$ thus satisfy the same local Bethe
equations at the same regular root configuration. Since $\det G\ne0$,
the implicit function theorem guarantees a unique local solution.
Two such branches would consequently coincide near the homogeneous
endpoint and, by analytic continuation, also at the initial point,
contradicting the distinctness of the initial eigenvalues. This
establishes the simplicity of the selected SOS eigenvalue.

\subsubsection{Normalization of the SOS wavefunctions}\label{ev:app:cyclic-sos-norm}

The simplicity of the selected SOS eigenvalue established above allows us
to determine the projected wavefunctions up to overall multiplicative
constants. Indeed, the coordinate wavefunctions $\mathbf a^\pm=(a_I^\pm)_I$
defined through Eq.~\eqref{ev:coord} satisfy
$W(u)\mathbf a^\pm=\lambda(u)\mathbf a^\pm$. Using the crossing relation
$W(-u)^{\mathsf T}=\mathsf D W(u)\mathsf D^{-1}$ and the evenness of
$\lambda(u)$, we obtain
\begin{equation}\label{ev:app:sos-left-eigenvalue}
 (\mathbf a^\pm)^{\mathsf T}\mathsf D W(u)
 =\lambda(u)(\mathbf a^\pm)^{\mathsf T}\mathsf D.
\end{equation}

By the vertex--face correspondence, the projected rows
${}_0\bra{\bu}V(\tilde y)$ and
$(\ket{\bu}_0)^{\mathsf T}J^{\otimes N}V(-\tilde y)$ satisfy the same
left eigenvalue equation. Since the corresponding eigenspace is
one-dimensional, these rows are proportional to
$(\mathbf a^-)^{\mathsf T}\mathsf D$ and
$(\mathbf a^+)^{\mathsf T}\mathsf D$, respectively, provided that both
coordinate wavefunctions are nonzero. This establishes the projection
identities in Eq.~\eqref{ev:projection}, with the required nonvanishing
following from the evaluation of the cyclic scalar product below.

\paragraph{Partition-function representation.}
We first express the coordinate wavefunctions in terms of SOS partition
functions to identify their normalization in the conventions of~\cite{lbt}.
Let $Z_I(\bu)$ denote the partition function of an $n\times N$ lattice
with rapidity $u_j$ assigned to the $j$-th row and local weights given by
Eq.~\eqref{ev:app:face-weights}. The lower boundary heights are
$\ell-n+i$, $i=0,\ldots,N$, while the upper boundary is specified by the
balanced path $I=(\ell,X)$. Expressing the SOS partition function as a sum
over permutations of the row rapidities~\cite{borodin} and adopting our
normalization, we obtain
\begin{equation}\label{ev:app:balanced-wave}
 Z_I(\pm\bu)=a_I^\pm\prod_{j=1}^{n}\varpi_{\ell+j}.
\end{equation}

The corresponding parameters in the permutation formula are
$2\eta_{\rm B}=\eta$, $\Lambda_i^{\rm B}=1$, $z_{\rm B}=-h$ and
$\lambda_{\rm B}=1/2-S-d\eta$, where $d$ is the upper-left height of
the face. For a row with rapidity $u$, the spectral parameter is
$w_{\rm B}=u$. Denoting the associated local face weight by $w^{\rm B}$,
direct substitution gives
\begin{equation}\label{ev:app:weight-conversion}
 w=\theta_1(u-h)(d-d')(k-k')\frac{\varpi_{k'}}{\varpi_k}\,w^{\rm B}.
\end{equation}
Within each row, the signs associated with the internal vertical edges
cancel in pairs, while the opposite signs at the two endpoints contribute
a factor of $-1$. The resulting factor $(-1)^n$ cancels the overall sign
in the permutation formula, and the height ratios telescope to
$D_I^{-1}\prod_{i=1}^{N}\varpi_{\ell-n+i}$.

The permutation formula indexes the downward-step positions from zero in
decreasing order, giving $\mu_j^{\rm B}=x_{n+1-j}-1$. Since
$\lambda_{\rm B}=1/2-S-\ell\eta$ at the upper-left corner of the lattice,
the denominator $\prod_{j=0}^{n-1}\varpi_{\ell-j}$ cancels the first $n$
factors in the numerator, leaving $D_I^{-1}\prod_{j=1}^{n}\varpi_{\ell+j}$.
Recalling that $D_I=\prod_{j=1}^{n}\varpi_{d_j}\varpi_{d_j+1}$, the
factor $D_I^{-1}$ reproduces the height-dependent denominators in
Eq.~\eqref{ev:coordinate-factor}. The remaining permutation sum then
gives the coordinate wavefunction in Eq.~\eqref{ev:coord}, establishing
Eq.~\eqref{ev:app:balanced-wave}.

\paragraph{Left and right SOS wavefunctions.}
Following the conventions of~\cite{lbt}, we set $v_j=(u_j-h)/\eta$ and
consider the zero Fourier sector $p_0=1$. Reading the face weights from
right to left, the dynamical variable associated with height $k$ is
$\widetilde s_k=-(S+1/2)/\eta-k$, so that
$\theta_1(\eta\widetilde s_k)=-\varpi_k$.

The local normalization $w/\theta_1(u+h)$ contributes the same denominator
to both partition functions $Z_I(\pm\bu)$, since $N=2n$ and
$q(-h)=\sigma_F\epsilon_{k_F}q(h)$ imply
$\prod_{j=1}^{n}\theta_1(u_j\pm h)^N=q(h)^N$. Including the
height-dependent factors and using Eq.~\eqref{ev:app:balanced-wave},
we obtain the right SOS wavefunction
\begin{equation}\label{ev:app:right-wave}
 \psi_I=\frac{Z_I(\bu)}{q(h)^N}\prod_{j=1}^{n}\frac{-\theta_1(\eta)}{\varpi_{\ell+j}}=\frac{(-1)^n}{\rho_R^n q(h)^N}a_I^+.
\end{equation}

Reflecting $Z_I(-\bu)$ exchanges the upper and lower boundaries and
reverses the row ordering. By the crossing relation~\eqref{ev:app:face},
the endpoint signs contribute an overall factor $(-1)^n$, while the
height ratios telescope to $D_I/\prod_{i=1}^{N}\varpi_{\ell-n+i}$.
The left SOS wavefunction therefore reads
\begin{equation}\label{ev:app:left-wave}
 \widetilde\psi_I=\frac{(-1)^n D_I Z_I(-\bu)}{q(h)^N\displaystyle\prod_{i=1}^{N}\varpi_{\ell-n+i}}\prod_{j=0}^{n-1}\frac{-\varpi_{\ell-j}}{\theta_1(\eta)}=\frac{\rho_R^n D_I}{q(h)^N}a_I^-.
\end{equation}
Multiplying the two expressions and summing over all balanced paths gives
$\sum_I\widetilde\psi_I\psi_I=(-1)^n\HH/q(h)^{4n}$, relating the SOS
scalar product directly to the quantity in Eq.~\eqref{ev:SOSnorm}.

\paragraph{Evaluation of the cyclic scalar product.}
The cyclic SOS scalar product is obtained by summing over
all balanced paths and averaging over the $Q$ initial heights. For even
$Q$, the shift $\ell\mapsto\ell+Q/2$ multiplies both wavefunctions by
$(-1)^n$, so that the two halves of the height sum contribute equally.

Let $\bu$ and $\bu'$ denote the on-shell and off-shell rapidities,
respectively, and set $\Delta u=\sum_{i=1}^{n}(u_i'-u_i)$. In the
determinant expansion of the fixed-height scalar product, the initial
height enters each term through the same function of $\ell-j$, where
the integer $j$ depends on the term. Since $Q\eta=2P$, reindexing the
cyclic sum gives
\begin{equation}\label{ev:app:height-sum-shift}
 \frac{1}{Q}\sum_{\ell=0}^{Q-1}\frac{\theta_2(S+(\ell-j)\eta-\Delta u)}{\varpi_{\ell-j}}
 =\frac{1}{Q}\sum_{\ell=0}^{Q-1}\frac{\theta_2(S+\ell\eta-\Delta u)}{\varpi_\ell}.
\end{equation}
The resulting height factor is therefore common to all terms and reduces
to unity in the diagonal limit $\bu'\to\bu$.

By the definition of the Gaudin matrix in Eq.~\eqref{eq:xyz-gaudin},
the logarithmic Jacobian of the Bethe equations with respect to the
rapidities $u_j$ is $-G$. The change of variables $v_j=(u_j-h)/\eta$
therefore gives the SOS Jacobian $-\eta G$.
Using $\rho_R=1/\theta_1(\eta)$ and $\mathcal A=\prod_{i\ne j}f(u_i,u_j)$,
the diagonal scalar-product formula yields
\begin{equation}\label{ev:app:scalar-norm}
\frac{(-1)^n\HH}{Qq(h)^{4n}}
 =\frac{1}{Q}\sum_I\widetilde\psi_I\psi_I=\frac{\mathcal A\det(-\eta G)}{[-\eta\rho_R\theta_1'(0)]^n}=\frac{\mathcal A\det G}{[\rho_R\theta_1'(0)]^n}.
\end{equation}
This establishes the cyclic scalar product in Eq.~\eqref{ev:SOSnorm}.

\subsection{Cyclic height trace and fusion}\label{ev:app:cyclic-fusion}

We derive the two representations of the transfer-matrix element in
Eq.~\eqref{ev:fusiontrace} using the fusion relations of the eight-vertex
model and the expansion of the cyclic height trace in terms of local
projectors. Both derivations apply to even and odd $n$.

Starting from the intertwining spinor in Eq.~\eqref{eq:xyz-spinors}, we
introduce the shifted spinor
$\phi_{\rm cyc}(x)=\phi(x+1/2)=(\vartheta_2(x),\vartheta_3(x))^{\mathsf T}$.
The Jacobi addition formula gives
\begin{equation}\label{ev:app:wedge}
 [x,z]\coloneqq\bigl(J\phi_{\rm cyc}(x)\bigr)^{\mathsf T}\phi_{\rm cyc}(z)
 =\theta_1\!\left(\frac{x+z}{2}\right)\theta_1\!\left(\frac{z-x}{2}\right),
\end{equation}
where $J$ is defined in Eq.~\eqref{eq:xyz-local-crossing}. Since
$[x-\tilde y,x+\tilde y]=\theta_1(x)\theta_1(\tilde y)$, the two spinors
$\phi_{\rm cyc}(x\pm\tilde y)$ form a basis of the local spin space for
generic $x$ and $\tilde y$. The corresponding complementary projectors are
\begin{equation}\label{ev:app:projectors}
 \Pi_\epsilon^{\rm cyc}(x;\tilde y)
 =\epsilon\,\frac{\phi_{\rm cyc}(x+\epsilon\tilde y)
 \bigl(J\phi_{\rm cyc}(x-\epsilon\tilde y)\bigr)^{\mathsf T}}
 {\theta_1(x)\theta_1(\tilde y)},
 \qquad \epsilon=\pm1,
\end{equation}
and satisfy $\Pi_+^{\rm cyc}+\Pi_-^{\rm cyc}=I_2$.

Consider the $Q$ auxiliary heights $x=S-1/2+\ell\eta$, with
$\ell=0,\ldots,Q-1$. For a two-component function $f$ of the height
variable, we define the local operator by
\begin{equation}\label{ev:app:cyclic-local}
 \bigl(L_{\rm cyc}(\tilde y)f\bigr)(x)
 =\sum_{\epsilon=\pm1}\Pi_\epsilon^{\rm cyc}(x;\tilde y)f(x+\epsilon\eta).
\end{equation}
Each term shifts the auxiliary height index by $\epsilon$ modulo $Q$
and acts on the physical spin through the corresponding projector.
Taking the trace of the ordered product of these $N$ local operators
over the auxiliary height space yields the transfer matrix
$\mathsf M(\tilde y)$ introduced in subsection~\ref{ev:sec:balanced-paths}.
The trace imposes the closure condition $\ell_N\equiv\ell\pmod Q$,
thereby summing over all closed height paths with net displacement
$E=\ell_N-\ell\in Q\mathbb Z$, as characterized in
Appendix~\ref{ev:app:zero}.

\paragraph{Finite auxiliary spaces.}
We construct a family of transfer matrices whose fusion relations
determine the eigenvalue of $\mathsf M(\tilde y)$. For each fusion index
$k\geq0$, let $\mathcal E_k$ denote the space of even entire functions
satisfying $f(x+2)=f(x)$ and $f(x+2\tau)=e^{-2\pi ik(x+\tau)}f(x)$.
For $k>0$, the quasi-periodicity determines the Fourier coefficients
modulo $2k$, while evenness identifies opposite indices, giving
$\dim\mathcal E_k=k+1$. For $k=0$, the space consists of constant
functions. Since the ratio of the two components of $\phi_{\rm cyc}(x)$
is nonconstant, the $k+1$ monomials
$\vartheta_2(x)^{k-j}\vartheta_3(x)^j$, $j=0,\ldots,k$, form a basis
of $\mathcal E_k$.

Writing $\tilde y_j=\tilde y+jh$, $j\in\mathbb Z$, and retaining the
auxiliary height shifts $x\mapsto x+\epsilon\eta$ in
Eq.~\eqref{ev:app:cyclic-local}, we define
\begin{equation}\label{ev:app:Lk}
\begin{aligned}
 (\mathcal L_k(\tilde y)f)(x)
 ={}&\sum_{\epsilon=\pm1}\frac{\epsilon}{\theta_1(x)}
 \phi_{\rm cyc}(x+\epsilon\tilde y_{-k})\\
 &\times\bigl(J\phi_{\rm cyc}(x-\epsilon\tilde y_k)\bigr)^{\mathsf T}
 f(x+\epsilon\eta).
\end{aligned}
\end{equation}
Each matrix element of $\mathcal L_k(\tilde y)$ preserves $\mathcal E_k$.
Under $x\mapsto-x$, the two summands are interchanged, ensuring evenness.
Since $2h=\eta$, their numerators acquire the common multiplier
$e^{-2\pi i(k+2)(x+\tau)}$ under $x\mapsto x+2\tau$, yielding the
required quasi-periodicity after division by $\theta_1(x)$. Moreover,
the signed sum of the numerators is odd and vanishes at $0,1,\tau,1+\tau$
by quasi-periodicity, so that all apparent poles are removable.

Let $\mathcal T_k(\tilde y)$ denote the trace over $\mathcal E_k$ of the
ordered product of $N$ local operators $\mathcal L_k(\tilde y)$. The
first two members of this family provide the initial conditions for the
fusion recurrence,
\begin{equation}\label{ev:app:initial}
 \mathcal T_0(\tilde y)=\theta_1(\tilde y)^N I_{2^N},
 \qquad
 \mathcal T_1(\tilde y)=\rho_R^{-N}t(-\tilde y).
\end{equation}
For $k=0$, the completeness of the projectors in
Eq.~\eqref{ev:app:projectors} gives
$\mathcal L_0(\tilde y)=\theta_1(\tilde y)I_2$, establishing the first
identity. For $k=1$, we use the ordered basis $(\vartheta_2,\vartheta_3)$
of $\mathcal E_1$ and introduce the auxiliary-space conjugation
$\widehat R=(J^{\mathsf T}\otimes I_2)R_{\rm XYZ}(-\tilde y)(J\otimes I_2)$.
In this basis, the local operator acts as
\begin{equation}\label{ev:app:fundamental-action}
 \bigl(\mathcal L_1(\tilde y)_{\alpha\beta}\vartheta_{j+2}\bigr)(x)
 =-\rho_R^{-1}\sum_{i=0}^{1}\vartheta_{i+2}(x)
 \widehat R_{i\alpha,j\beta},
\end{equation}
where $j,\alpha,\beta\in\{0,1\}$. Since both sides belong to
$\mathcal E_1$, it suffices to verify this identity at $x=1/2$ and
$x=1/2+\tau$, where $\vartheta_2(x)$ and $\vartheta_3(x)$ vanish,
respectively. The two coefficients then follow from
Eq.~\eqref{ev:app:wedge}. Taking the auxiliary trace eliminates the
conjugation by $J$, while the overall sign cancels for even $N$,
establishing the second identity in Eq.~\eqref{ev:app:initial}.

\paragraph{The fusion recurrence.}
For $k\geq2$, the monomial basis introduced above shows that the
diagonal restriction $F(x,z)\mapsto F(x,x)$ maps
$\mathcal E_1\otimes\mathcal E_{k-1}$ onto $\mathcal E_k$. Its kernel
has dimension $2k-(k+1)=k-1$. Since $[x,x]=0$, the functions
$F(x,z)=[x,z]g(z)$, with $g\in\mathcal E_{k-2}$, belong to the kernel
and span a subspace of the same dimension. The kernel is therefore
naturally identified with $\mathcal E_{k-2}$.

Consider the product
$\mathcal L_1(\tilde y_{1-k})\mathcal L_{k-1}(\tilde y_1)$,
with independent shifts $x\mapsto x+\epsilon\eta$ and
$z\mapsto z+\delta\eta$ in the first and second factors, respectively.
Upon setting $x=z$, the intermediate spinor contraction becomes
$[x-\epsilon\tilde y_{2-k},x+\delta\tilde y_{2-k}]$, which by
Eq.~\eqref{ev:app:wedge} vanishes for $\delta=-\epsilon$ and equals
$\epsilon\theta_1(x)\theta_1(\tilde y_{2-k})$ for $\delta=\epsilon$.
Consequently, only terms with equal height shifts survive, preserving
the diagonal restriction. Comparing with Eq.~\eqref{ev:app:Lk}, we
obtain the induced operator
$\theta_1(\tilde y_{2-k})\mathcal L_k(\tilde y)$ on the quotient
$\mathcal E_k$.

For the action on the kernel, we substitute $F(x,z)=[x,z]g(z)$ into the
same product. For each fixed $\delta=\pm1$, the summation over $\epsilon$
gives
\begin{equation}\label{ev:app:kernel}
\begin{aligned}
 &\sum_{\epsilon=\pm1}
 \frac{\epsilon\,\phi_{\rm cyc}(x+\epsilon\tilde y_{-k})}{\theta_1(x)}
 [x-\epsilon\tilde y_{2-k},z+\delta\tilde y_{2-k}]\\
 &\qquad\times[x+\epsilon\eta,z+\delta\eta]\\
 &\quad=[x,z]\theta_1(\tilde y_{-k})\phi_{\rm cyc}(z+\delta\tilde y_{4-k}).
\end{aligned}
\end{equation}
Indeed, the same quasi-periodicity argument used for
Eq.~\eqref{ev:app:Lk}, together with
$\tilde y_{-k}-\tilde y_{2-k}+\eta=0$, shows that each component of
the left-hand side belongs to $\mathcal E_1$ as a function of $x$.
Since each summand vanishes at $x=z$ and $\dim\mathcal E_1=2$, the
result is proportional to $[x,z]$. Evaluating at
$x=z+2\delta\tilde y_{2-k}$ leaves only the term $\epsilon=-\delta$,
fixing the proportionality coefficient through Eq.~\eqref{ev:app:wedge}.

Combining Eq.~\eqref{ev:app:kernel} with the remaining covector
$\bigl(J\phi_{\rm cyc}(z-\delta\tilde y_k)\bigr)^{\mathsf T}$ and
using $\tilde y_{4-k}=\tilde y_2-(k-2)h$ and
$\tilde y_k=\tilde y_2+(k-2)h$, we identify the induced operator on
the kernel as $\theta_1(\tilde y_{-k})\mathcal L_{k-2}(\tilde y_2)$.

Since the two monodromy matrices act on distinct auxiliary spaces,
their local factors commute whenever they act on different physical
sites. We may therefore group the factors site by site while preserving
their order at each site. The resulting operator is block triangular
with respect to the invariant kernel and its quotient, so that the
auxiliary trace is the sum of the traces of the two diagonal blocks.
This gives the fusion recurrence
\begin{equation}\label{ev:app:fusion}
 \mathcal T_1(\tilde y_{1-k})\mathcal T_{k-1}(\tilde y_1)
 ={}\theta_1(\tilde y_{2-k})^N\mathcal T_k(\tilde y)+\theta_1(\tilde y_{-k})^N\mathcal T_{k-2}(\tilde y_2).
\end{equation}
Together with the initial conditions in Eq.~\eqref{ev:app:initial},
this recurrence determines the entire family of fused transfer matrices.

\paragraph{Evaluation on the Bethe state.}
Denote the eigenvalue of $\mathcal T_k(-u)$ on $\ket{\bu}_0$ by
$\lambda_k^{\rm fus}(u)$. In particular, Eq.~\eqref{ev:app:initial} gives
$\lambda_1^{\rm fus}(u)=\lambda(u)=\rho_R^{-N}\Lambda_0(u)$, as in
Eq.~\eqref{ev:app:TQ}.

In terms of the Baxter function $q(u)$ and the elliptic function
$\mathcal R(u)$ introduced in subsection~\ref{ev:sec:residues}, the
solution of the fusion recurrence is
\begin{equation}\label{ev:app:fused-sum} \lambda_k^{\rm fus}(u)
 ={}q(u+(k+1)h)q(u-(k+1)h)\times\sum_{j=0}^{k}\frac{1}{\mathcal R(u+(k-2j)h)}.
\end{equation}
For $k=0,1$, Eq.~\eqref{ev:app:fused-sum} reproduces the initial
conditions~\eqref{ev:app:initial} by the Baxter equation. For the induction
step, we multiply $\lambda_{k-1}^{\rm fus}(u-h)$ by the two contributions
to $\lambda_1^{\rm fus}(u+(k-1)h)$.

The contribution proportional to $\theta_1(u+(k-2)h)^N$ generates the
terms $j=1,\ldots,k$ in Eq.~\eqref{ev:app:fused-sum}. Separating the
first summand of the other contribution gives the missing $j=0$ term and
the remainder $\theta_1(u+kh)^N\lambda_{k-2}^{\rm fus}(u-2h)$, establishing
the recurrence~\eqref{ev:app:fusion}.

\paragraph{Reduction to the cyclic trace.}
We now specialize the fusion index to $k=Q$, for which $Qh=P\in\mathbb Z$.
Since $\tilde y_{\pm Q}=\tilde y\pm P$, the quasi-periodicity of the
shifted spinor, $\phi_{\rm cyc}(x+P)=(-\sigma^z)^P\phi_{\rm cyc}(x)$,
implies that on the cyclic height orbit, $\mathcal L_Q(\tilde y)$
reduces to $(-1)^P\theta_1(\tilde y)L_{\rm cyc}(\tilde y)$ up to
conjugation by $(-\sigma^z)^P$ on the physical site.

For generic $S$, the ratio $\vartheta_2(x)/\vartheta_3(x)$ takes
distinct values at the $Q$ auxiliary heights. Polynomial interpolation
therefore ensures that the evaluation map $\mathcal E_Q\to\mathbb C^Q$,
$f\mapsto\bigl(f(S-1/2+\ell\eta)\bigr)_{\ell=0}^{Q-1}$, is surjective.
Since $\dim\mathcal E_Q=Q+1$, its kernel is one-dimensional and is
spanned by
\begin{equation}\label{ev:app:cyclic-basis}
 \prod_{\ell=0}^{Q-1}
 \theta_1\!\left(\frac{x-S+1/2-\ell\eta}{2}\right)
 \theta_1\!\left(\frac{x+S-1/2+\ell\eta}{2}\right).
\end{equation}
This function belongs to $\mathcal E_Q$ and vanishes at all $Q$
auxiliary heights. Under $x\mapsto x+\eta$, reindexing the two
products introduces identical factors $(-1)^P$, which cancel. The
resulting $\eta$-periodicity, together with the completeness of the
local projectors, implies that $\mathcal L_Q(\tilde y)$ acts on the
kernel as $(-1)^P\theta_1(\tilde y)I_2$.

For even $N$, the local signs cancel, and the conjugation on the
quotient is implemented by $U_z^P$. By the fusion recurrence,
$\mathcal T_Q(\tilde y)$ inherits the spin symmetry of the transfer
matrix and hence commutes with $U_z^P$. Combining the contributions
from the kernel and the quotient therefore gives
\begin{equation}\label{ev:app:trace}
 \mathcal T_Q(\tilde y)
 =\theta_1(\tilde y)^N\bigl(I_{2^N}+\mathsf M(\tilde y)\bigr).
\end{equation}

At $k=Q$, the two endpoint terms $j=0$ and $j=Q$ in
Eq.~\eqref{ev:app:fused-sum} each contribute $\theta_1(u)^N$, owing
to $Qh=P$ and $q(u+1)=(-1)^nq(u)$. Subtracting the kernel contribution
removes the $j=Q$ term, leaving a complete cycle of $Q$ summands.
Setting $u=-\tilde y$, we obtain
\begin{equation}\label{ev:app:trace-action}
 \mathsf M(\tilde y)\ket{\bu}_0
 =\frac{q(-\tilde y+h)q(-\tilde y-h)}{\theta_1(-\tilde y)^N}
 \,Qs_q\ket{\bu}_0,
\end{equation}
where we have used the cyclic summation identity
\begin{equation}\label{ev:app:cyclic-sum}
 \sum_{j=0}^{Q-1}\frac{1}{\mathcal R(u-j\eta)}=Qs_q.
\end{equation}
Indeed, the logarithmic derivative terms in the partial fraction
expansion~\eqref{ev:partial-fractions} telescope under successive
shifts by $\eta=2h$, leaving only the constant contribution $Qs_q$.
Together with the reflection property $q(-x)=\sigma_F\epsilon_{k_F}q(x)$,
this establishes the first equality in Eq.~\eqref{ev:fusiontrace}.

The second equality follows by expanding the cyclic trace in terms of
the local projectors. As established in Appendix~\ref{ev:app:zero},
all paths with nonzero winding vanish upon contraction with the Bethe
states. For each remaining balanced path, the $n$ downward steps
contribute the sign $(-1)^n$, while
$\theta_1(S-1/2+\ell\eta)=-\varpi_\ell$ reproduces the height-dependent
denominator $D_I$. This yields Eq.~\eqref{ev:balanced-trace}, from
which the desired result follows using the projection identities and
cyclic scalar product established in Appendix~\ref{ev:app:project}.

\subsection{Elliptic reflecting-end determinant}\label{ev:app:ref}

The preceding analysis determines the ratio
$c_{\rm L}^{\rm proj}c_{\rm R}^{\rm proj}/D_0$.
The remaining normalization in Eq.~\eqref{ev:coeff-alt} can be obtained
from the alternating height path specified by $\ell=0$ and $x_j=2j$.
For this configuration, we derive an elliptic reflecting-end determinant
representation of the permutation sum $\cY_n$ and evaluate the boundary
polynomial $\cP_{F(S+h,x)}$.

\paragraph{Elliptic interpolation.}
Consider $n$ generic rapidities $\bu=(u_1,\ldots,u_n)$ and auxiliary
variables $\bar\delta=(\delta_1,\ldots,\delta_n)$. By
Eq.~\eqref{ev:app:wedge}, we have $[2x,2v]=\theta_1(v+x)\theta_1(v-x)$.
The function $d_{\rm ref}(x,v)$ introduced after
Eq.~\eqref{ev:delta-reg} thus admits the representation
$d_{\rm ref}(x,v)=[2x,2(v+h)][2x,2(v-h)]$.

We define the reflecting-end partition function by
\begin{equation}\label{ev:app:reflecting-partition}
 Z_n(\bu;\bar\delta)
 =\frac{\displaystyle\det_{1\leq i,j\leq n}
 \left(\prod_{k\ne j}d_{\rm ref}(\delta_i,u_k)\right)}
 {\displaystyle\prod_{i<j}[2u_j,2u_i][2\delta_i,2\delta_j]}.
\end{equation}
As a function of $\delta_n$, $Z_n(\bu;\bar\delta)$ is an even theta
function of degree $2n-2$, with removable poles at $\delta_n=\pm\delta_i$
since the corresponding rows coincide. Its values at the $n$ generic
points $\delta_n=u_j+h$ therefore determine it uniquely. A convenient
interpolation basis is given by $\prod_{i\ne j}[2\delta_n,2(u_i+h)]$,
$j=1,\ldots,n$, each element vanishing at all interpolation points
except the $j$-th one.

\paragraph{Recurrence for the permutation sum.}
At the interpolation point $\delta_n=u_j+h$, only the $j$-th entry
in the last row of the determinant in Eq.~\eqref{ev:app:reflecting-partition}
is nonzero. Moving $u_j$ to the last position in the denominator
introduces a sign $(-1)^{n-j}$, which cancels the cofactor sign
$(-1)^{n+j}$. Dividing by the value of the $j$-th interpolation basis
function at this point leaves the scattering factor
\begin{equation}\label{ev:app:reflecting-scattering}
 \frac{[2(u_j+h),2(u_i-h)]}{[2u_j,2u_i]}
 =\frac{\theta_1(u_i-u_j-\eta)}{\theta_1(u_i-u_j)}
 =f(u_j,u_i),\qquad i\ne j.
\end{equation}

In row $i$ of the minor, the factor ${[2\delta_i,2(u_j+h)]}$ in
$d_{\rm ref}(\delta_i,u_j)$ cancels against the denominator, leaving
${[2\delta_i,2(u_j-h)]}$. In the homogeneous limit $\bar\delta\to\mathbf0$,
the product of these $n-1$ remaining factors gives
$\theta_1(u_j-h)^{2n-2}$, while the $j$-th interpolation basis function
gives $\prod_{i\ne j}\theta_1(u_i+h)^2$. The interpolation formula
therefore yields
\begin{equation}\label{ev:app:reflecting-recurrence}
 Z_n(\bu;\mathbf0)
 =\sum_{j=1}^{n}\theta_1(u_j-h)^{2n-2}\,
 Z_{n-1}(\bu\setminus\{u_j\};\mathbf0)
 \prod_{i\ne j}\theta_1(u_i+h)^2 f(u_j,u_i).
\end{equation}

After division by $\prod_{i=1}^{n}\theta_1(u_i-h)^{2n-2}$, this
recurrence agrees with the one obtained by grouping the terms in the
permutation sum~\eqref{ev:reflect} according to their first rapidity
$u_{\pi(1)}$. Since $Z_1=\cY_1=1$, induction gives
\begin{equation}\label{ev:app:reflecting-sum}
 \cY_n=\frac{Z_n(\bu;\mathbf0)}{\prod_{i=1}^{n}\theta_1(u_i-h)^{2n-2}}.
\end{equation}

For the alternating height path $I$, we substitute this expression
into Eq.~\eqref{ev:alternating-coordinate} and use the SOS
normalization~\eqref{ev:app:balanced-wave}. The SOS and reflecting-end
partition functions are thus related by
\begin{equation}\label{ev:app:reflecting-sos}
 \frac{D_I Z_I(\bu)}{\prod_{j=1}^{n}\varpi_j}
 =D_I a_I^+
 =\frac{(-1)^n q(-h)\Theta}{\rho_R^n}\,Z_n(\bu;\mathbf0),
\end{equation}
where we used $\prod_{i=1}^{n}\theta_1(u_i+h)=(-1)^n q(-h)$ and
$\Theta=\prod_{i=1}^{n}\theta_2(S+h-u_i)$.

\paragraph{Homogeneous and paired-root limits.}
We first evaluate the homogeneous limit $\bar\delta\to\mathbf0$ for
generic rapidities and subsequently impose the reflection symmetry of
the Bethe roots. After extracting the common factor
$\prod_{k=1}^{n}d_{\rm ref}(\delta_i,u_k)$ from row $i$ of the
determinant in Eq.~\eqref{ev:app:reflecting-partition}, we expand the
remaining matrix elements as
$1/d_{\rm ref}(\delta_i,u_j)=\nobreak\sum_{k=1}^{\infty}c_k(u_j)\delta_i^{2k-2}$,
with $c_k(v)$ defined in Eq.~\eqref{ev:ref-coefficients}.

By multilinearity of the determinant, all contributions with repeated
Taylor orders vanish because the corresponding coefficient rows coincide.
The leading contribution therefore arises from the distinct orders
$0,2,\ldots,2n-2$, giving the Vandermonde determinant
$\prod_{i<j}(\delta_j^2-\delta_i^2)$ multiplied by
$\det[c_i(u_j)]_{i,j=1}^{n}$. Since
$[2\delta_i,2\delta_j]\sim\theta_1'(0)^2(\delta_j^2-\delta_i^2)$,
the Vandermonde factors in the numerator and denominator cancel, leaving
a factor $\theta_1'(0)^{n(n-1)}$ in the denominator. Restoring the
extracted row factors and using
$d_{\rm ref}(0,u_j)=\theta_1(u_j+h)^2\theta_1(u_j-h)^2$, we obtain
from Eq.~\eqref{ev:app:reflecting-sum}
\begin{equation}\label{ev:app:reflecting-homogeneous}
 \cY_n
 =\frac{\det[c_i(u_j)]_{i,j=1}^{n}
 \displaystyle\prod_{j=1}^{n}\theta_1(u_j+h)^{2n}\theta_1(u_j-h)^2}
 {\theta_1'(0)^{n(n-1)}\displaystyle\prod_{i<j}[2u_j,2u_i]}.
\end{equation}

We now specialize the rapidities to the root configurations in
Eq.~\eqref{ev:roots}. For each reflection pair $\{z_a,-z_a\}$, the
evenness of $c_i(v)$ implies that columns $a$ and $r+a$ coincide in
the paired-root limit, while the corresponding factor
$\theta_1(u_a+u_{r+a})$ in the denominator vanishes. Keeping $u_a=z_a$
fixed and subtracting column $a$ from column $r+a$, we resolve this
indeterminacy through
\begin{equation}\label{ev:app:reflecting-pair-limit}
 \lim_{u_{r+a}\to-z_a}
 \frac{c_i(u_{r+a})-c_i(z_a)}{\theta_1(u_{r+a}+z_a)}
 =\frac{c_i'(-z_a)}{\theta_1'(0)}.
\end{equation}

Applying this procedure to all $r$ reflection pairs produces the
derivative columns of $C_{\rm ref}$ and the additional factor
$\theta_1'(0)^r$ in the denominator. The remaining product obtained by
removing the $r$ vanishing factors from $\prod_{i<j}[2u_j,2u_i]$ is
precisely $\Delta_{\rm reg}$ defined in Eq.~\eqref{ev:delta-reg}.
Since distinct reflection-fixed roots never sum to a period, their
columns remain unchanged. Substituting these results into
Eq.~\eqref{ev:app:reflecting-homogeneous} establishes the reflecting-end
determinant representation~\eqref{ev:reflect}.

\paragraph{Evaluation of the boundary polynomial.}
It remains to evaluate the boundary polynomial for the two-site block
$F(C,x)$ defined after Eq.~\eqref{ev:alternating-state}. Substituting
its Bell coefficients~\eqref{ev:bell-path} into
Eq.~\eqref{eq:xyz-k-polynomial} and applying the Jacobi addition formulas
gives
\begin{equation}\label{ev:app:reflecting-boundary}
\begin{aligned}
 \det\mathsf K_{F(C,x)}(v)
 &=\frac{\theta_1(v-x)\theta_1(v+x)\theta_1(h+v)\theta_1(h-v)}
 {\theta_1(2v)^2}\\
 &\quad\times\theta_2(C+v)\theta_2(C-v).
\end{aligned}
\end{equation}

At $C=S+h$, multiplying Eq.~\eqref{ev:app:reflecting-boundary} over the
reflection-pair representatives $v=z_a$ gives the factor
$(-1)^r q_p(x)q_p(h)/W_z$, together with the contribution of the
reflection pairs to $\Theta$. Including the linear factors
$\beta_j(F(S+h,x))$ associated with the fixed roots $j\in J_F$
establishes Eq.~\eqref{ev:alt}.

The two specializations $x=h\pm\tilde y$ supply the boundary polynomials
entering Eq.~\eqref{ev:coeff-alt}, leaving the reduction of the
reflecting-end determinant to the even Gaudin block, carried out in
subsection~\ref{ev:sec:gaudin-reduction}.

\subsection{Periodic \texorpdfstring{$XXZ$}{XXZ} limit}
\label{sec:xyz-k-xxz}

We derive the periodic $XXZ$ limit of Eqs.~\eqref{ev:paired}--\eqref{ev:triple}
by taking $\tau=iT$, $T\to\infty$, at fixed real anisotropy $\eta$ and
fixed two-site boundary ket $\ket b$. The eight-vertex weights
\eqref{eq:xyz-r-weights} reduce to
\begin{equation}\label{ev:tr:weights}
 (a_R,b_R,c_R,d_R)\ \longrightarrow\
 \left(\frac{\sin\pi(u+h)}{\sin(\pi\eta)},
       \frac{\sin\pi(u-h)}{\sin(\pi\eta)},1,0\right),
\end{equation}
giving the periodic six-vertex model with $R_{\rm XXZ}(h)=P_{12}$.
The gauge-dependent normalization factors cancel in
Eq.~\eqref{eq:xyz-pairweight}, while the boundary states
\eqref{eq:xyz-k-state} remain unchanged.

Assume that all reflection pairs have regular finite limits. Following
the root ordering in Eq.~\eqref{ev:roots}, let $\bar u_{\rm fin}$ denote
the $M$ roots that remain finite, with $M=n$ for $k_F=0,1$ and $M=n-2$
for $k_F=3$. We suppress their dependence on $T$. The limiting Gaudin
matrix $G_{\rm tr}$ and its nonsingular parity blocks $G_{\rm tr}^{\pm}$
follow from Eqs.~\eqref{eq:xyz-gaudin}, \eqref{eq:xyz-gaudin-kernel}
and \eqref{eq:xyz-fixed} by restricting the root sums to the finite
roots and replacing $\zeta(x)$ by $\pi\cot(\pi x)$, keeping the chain
length $N$ unchanged.

Using $\theta_1(x)\sim2\eps^{1/4}\sin(\pi x)$,
$\theta_2(x)\sim2\eps^{1/4}\cos(\pi x)$ and $\theta_{3,4}(x)\to1$,
with $\eps=e^{-\pi T}$, we obtain
\begin{equation}\label{ev:tr:U}
 U_{\rm tr}(x)=\lim_{T\to\infty}U(x)
 =\frac{\sin\pi(x+\eta)\sin\pi(x-\eta)}{\sin^2(\pi x)},
\end{equation}
\begin{equation}\label{ev:tr:Db} D_b(z)=\lim_{T\to\infty}\det\mathsf K_b(z)=\frac12\left[
 -\beta_1^2\frac{\sin^2(\pi h)}{\sin^2(\pi z)}
 +\beta_2^2\frac{\cos^2(\pi h)}{\cos^2(\pi z)}
 -\beta_3^2+\beta_4^2\right].
\end{equation}
The contribution of the reflection pairs in Eq.~\eqref{ev:pairfactor}
therefore becomes
\begin{equation}\label{ev:tr:product}
 \lim_{T\to\infty}\mathcal B_r(b)
 =\prod_{a=1}^{r}\frac{D_b(z_a)^2}{U_{\rm tr}(2z_a)}.
\end{equation}
We retain the signs of the Gaudin determinants and the algebraic
squares of the boundary factors throughout the derivation.

\subsubsection{Zero or one reflection-fixed root}

For $k_F=0,1$, all Bethe roots remain finite and $s_*=s_q$. In the
trigonometric limit of Eq.~\eqref{ev:star}, the powers of
$2\eps^{1/4}$ cancel since $N=2n$. The resulting cyclic average
remains independent of $w$, allowing us to evaluate it by taking
$\operatorname{Im}w\to+\infty$. Writing $x=w+\ell\eta$, we obtain
for each summand
\begin{equation}\label{ev:tr:orbit}
 \frac{\sin^N(\pi x)}
 {\displaystyle\prod_{j=1}^{n}\sin\pi(x-h-u_j)\sin\pi(x+h-u_j)}
 \ \longrightarrow\ e^{-2\pi i\sum_{j=1}^{n}u_j}.
\end{equation}
The limiting value of $s_q$ is therefore determined entirely by the
reflection-fixed roots, since the contributions from each reflection
pair cancel in the sum of rapidities.

For $N=4m$, all Bethe roots form reflection pairs, so that
$\sum_j u_j=0$ and $s_q\to1$. Combining the limiting boundary factors
with the Gaudin determinant ratio, we reduce Eq.~\eqref{ev:paired} to
\begin{equation}\label{ev:pairwt}
 \lim_{T\to\infty}W_B
 =\frac{\det G_{\rm tr}^+}{\det G_{\rm tr}^-}
 \prod_{a=1}^{m}\frac{D_b(z_a)^2}{U_{\rm tr}(2z_a)}.
\end{equation}

For $N=4m+2$ with one reflection-fixed root $f_\mu$, $\mu=1,2$, the
sum of rapidities becomes $\sum_j u_j=f_\mu$, giving
$s_q\to(-1)^{\mu-1}=\sigma_F$. The factor $\sigma_F$ in the numerator
of Eq.~\eqref{eq:xyz-k-gamma} consequently cancels against the limiting
value of $s_*$, yielding
\begin{equation}\label{ev:tr:gamma}
 \Gamma_0\ \longrightarrow\
 -\frac{\sin^2\pi(h-f_\mu)}{2\pi\sin(\pi\eta)}
 \prod_{a=1}^{m}\frac{1}{U_{\rm tr}(2z_a)}.
\end{equation}
Substituting this limit into Eq.~\eqref{eq:xyz-k-weight} gives
$\lim_{T\to\infty}W_B=\nobreak\mathcal W_{\rm fin}(\bar u_{\rm fin};b)$.
Since the same finite-root contribution also appears in the three-fixed-root
configuration, we define it for $r$ reflection pairs and one fixed root
$f_\mu$ by
\begin{equation}\label{ev:finwt}
 \mathcal W_{\rm fin}(\bar u_{\rm fin};b)
 =-\frac{\beta_\mu^2\sin^2\pi(h-f_\mu)}{2\pi\sin(\pi\eta)}
 \frac{\det G_{\rm tr}^+}{\det G_{\rm tr}^-}
 \prod_{a=1}^{r}\frac{D_b(z_a)^2}{U_{\rm tr}(2z_a)}.
\end{equation}
In the present case, $r=m$, and the dependence on the fixed root enters
through the Bell coefficient $\beta_\mu$, selecting the antisymmetric
combination $b_{01}-b_{10}$ for $\mu=1$ and the symmetric combination
$b_{01}+b_{10}$ for $\mu=2$.

\subsubsection{Three reflection-fixed roots}

For $k_F=3$, the two fixed roots $f_3=(1-\tau)/2$ and $f_4=\tau/2$
diverge in the trigonometric limit, leaving $M=n-2$ finite roots
consisting of $m-1$ reflection pairs and a single fixed root $f_\mu$.
In the Bethe equations~\eqref{eq:xyz-bae}, the scattering factors
associated with the two diverging roots combine into ratios of shifted
$\theta_3\theta_4$ products that tend to unity. The remaining roots
therefore satisfy the $M$-magnon periodic $XXZ$ Bethe equations on
$N$ sites.

The finite roots have precisely the structure considered in the
preceding subsection. The additional contribution from $f_3$ and $f_4$,
however, requires a separate evaluation, since both $\det G^+$ and
$s_q$ may vanish in the limit. We therefore evaluate their ratio
using the column-replacement identity~\eqref{ev:cramer} with $v=f_4$,
assuming $\sin(\pi\eta)\cos(\pi\eta)\ne0$.

\paragraph{Limit of the Gaudin determinant.}
The constant contributions from the Jacobi half-period shifts cancel
in the differences of logarithmic derivatives entering the Gaudin
matrix. Consequently, the two diverging roots decouple from the finite
roots, while their mutual interaction remains finite, with
$K(f_4-f_3)=K(1/2)\to K_\infty=2\pi\tan(\pi\eta)$. Replacing the last
column of $G^+$ by the vector $\mathbf w$ defined in
Eq.~\eqref{ev:residue-direct}, we obtain
\begin{equation}\label{ev:tr:column}
 G^+_{[f_4]}\ \longrightarrow\
 \begin{pmatrix}
 G_{\rm tr}^+&0&\mathbf w_{\rm fin}\\
 0&-K_\infty&1\\
 0&K_\infty&1
 \end{pmatrix},
 \qquad G^-\longrightarrow G_{\rm tr}^-,
\end{equation}
where $\mathbf w_{\rm fin}=(\sqrt2\,\mathbf1_{m-1}^{\mathsf T},1)^{\mathsf T}$.
The block triangular structure immediately gives
$\det G^+_{[f_4]}\to-2K_\infty\det G_{\rm tr}^+$.

\paragraph{Limit of the residue.}
The remaining quantity required by the column-replacement identity is
the residue $\rho_{f_4}$. Its dependence on the two diverging roots
can be isolated using the Jacobi half-period identities
\begin{equation}\label{ev:tr:theta-shifts}
\begin{aligned}
 \theta_1(f_4+x)&=i\eps^{-1/4}e^{-\pi ix}\theta_4(x),\\
 \theta_1(f_4-f_3+x)&=-\eps^{-1}e^{-2\pi ix}\theta_2(x).
\end{aligned}
\end{equation}
For the present root configuration, the spin-sector sum rule gives
$\chi_x=(-1)^{\mu-1}=-\sigma_F$. Substituting the above identities
into the expression for $\rho_{f_4}$ and using $N=2M+4$ together with
$\sum_{j=1}^{M}u_j=f_\mu$, we find
\begin{equation}\label{ev:tr:res}
\begin{aligned}
 \rho_{f_4}
 &=\frac{\chi_x\eps\,\rho_R\theta_4(h)^N}
 {\theta_1'(0)\theta_2(0)\theta_2(\eta)}
 \prod_{j=1}^{M}\frac{1}{\theta_4(-u_j)\theta_4(\eta-u_j)}\\[3pt]
 &\longrightarrow\frac{\chi_x}{16\pi\sin(\pi\eta)\cos(\pi\eta)}.
\end{aligned}
\end{equation}
Combining the limiting determinant and residue through the
column-replacement identity gives
\begin{equation}\label{ev:tr:gaudin-scale}
 \frac{\det G^+}{s_q}
 =-\frac{2}{\rho_{f_4}}\det G^+_{[f_4]}
 \ \longrightarrow\ 128\chi_x\pi^2\sin^2(\pi\eta)\det G_{\rm tr}^+.
\end{equation}

\paragraph{Limit of the boundary overlap.}
The remaining theta-function prefactor in Eq.~\eqref{ev:triple} satisfies
\begin{equation}\label{ev:tr:scales}
 \frac{\eps\,\rho_R^3\theta_\mu(h)^2\theta_3(h)^2\theta_4(h)^2}
 {8\theta_1'(0)^3}
 \ \longrightarrow\ \frac{\sin^2\pi(h-f_\mu)}{128\pi^3\sin^3(\pi\eta)}.
\end{equation}
Combining this limit with the determinant ratio and using
$\sigma_F=-\chi_x$, we recover the finite-root contribution in
Eq.~\eqref{ev:finwt}, multiplied by an additional boundary factor
associated with the two diverging roots,
\begin{equation}\label{ev:trlim}
 \lim_{T\to\infty}W_B
 =-2(\beta_3\beta_4)^2\,\mathcal W_{\rm fin}(\bar u_{\rm fin};b)=-\frac{(b_{00}^2-b_{11}^2)^2}{2}\,\mathcal W_{\rm fin}(\bar u_{\rm fin};b).
\end{equation}
Here $r=m-1$. Thus, the two diverging roots decouple from the limiting
Bethe equations but retain a nontrivial contribution to the boundary
overlap.

\subsubsection{Comparison with the \texorpdfstring{$XXZ$}{XXZ} overlap}

We compare the trigonometric limits derived above with the periodic
$XXZ$ overlap formulas in~\cite{qianzhang}, which determine the
normalized boundary amplitudes up to an overall sign. Although this
ambiguity disappears upon squaring, the product of the left and right
boundary amplitudes in Eq.~\eqref{eq:xyz-pairweight} may acquire an
additional sign from the algebraic duality convention~\eqref{eq:xyz-k-state}.

For real $u$, the transfer matrix is real and satisfies
$t(u)^{\mathsf T}=t(-u)$, so that a nondegenerate eigenstate with a
reflection-even eigenvalue can be represented by a real unit vector
$\ket\psi$. Since $J^{\otimes N}=U_xU_z$ acts on this state with
eigenvalue $\sigma_F=(-1)^k$, where $k$ is defined in
Eq.~\eqref{eq:xyz-fourier-lift}, we obtain
$W_B=\sigma_F\langle\psi|B\rangle^2$. We therefore compare the
physical squared overlaps $|W_B|=|\langle\psi|B\rangle|^2$.

\paragraph{Boundary and Gaudin determinant factors.}
Adopting the $XXZ$ conventions, we set $\lambda=i\pi z$ and
$\gamma=i\pi\eta$. The boundary parameters $(\alpha,\beta,\theta)$
determine the two-site coefficients through $b_{00}=e^\theta$,
$b_{11}=-e^{-\theta}$ and
\begin{equation}\label{ev:tr:boundary-parameters}
 b_{01}-b_{10}=\frac{2\sinh\alpha\cosh\beta}{\sinh(\gamma/2)},\qquad
 b_{01}+b_{10}=-\frac{2\cosh\alpha\sinh\beta}{\cosh(\gamma/2)}.
\end{equation}
Substituting these expressions into Eq.~\eqref{ev:tr:Db} and using
the hyperbolic double-angle identities, we recover the boundary-dependent
factor $y_l(\alpha,\beta,\lambda)$ associated with each reflection pair,
\begin{equation}\label{ev:tr:qz}
\begin{aligned}
 D_b(z)&=
 \left(1-\frac{\sinh^2\alpha}{\sinh^2\lambda}\right)
 \left(1+\frac{\sinh^2\beta}{\cosh^2\lambda}\right),\\[5pt]
 y_l(\alpha,\beta,\lambda)
 &=\frac{\sinh^2(2\lambda)D_b(z)^2}
 {\sinh(2\lambda+\gamma)\sinh(2\lambda-\gamma)}=\frac{D_b(z)^2}{U_{\rm tr}(2z)}.
\end{aligned}
\end{equation}

The rapidity rescaling relates the full Gaudin matrices by
$G_{\rm QZ}=G_{\rm tr}/(i\pi)$, where $G_{\rm QZ}$ denotes the Gaudin
matrix in the $XXZ$ conventions. In the absence of reflection-fixed
roots, the two parity blocks have equal dimensions, so the rescaling
cancels in their determinant ratio. In the presence of one fixed root
$f_\mu$, which we place first in $G_{\rm tr}^+$, the even block has
one additional dimension. Moreover, relative to the orthonormal basis
in Eq.~\eqref{eq:xyz-gaudin-parity}, the corresponding row and column
of $\bar G_{\rm QZ}^+$ each acquire a factor $1/\sqrt2$. Together,
these factors give
\begin{equation}\label{ev:tr:jac}
 \frac{|\det\bar G_{\rm QZ}^+|^2}{|\det G_{\rm QZ}|}
 =\frac{1}{4\pi}
 \left|\frac{\det G_{\rm tr}^+}{\det G_{\rm tr}^-}\right|.
\end{equation}

We now consider the three regular root configurations separately.
In what follows, $\ket{\bar u_{\rm fin}}$ denotes the normalized
periodic $XXZ$ eigenstate associated with the finite Bethe roots,
with $\lambda_j=i\pi z_j$.

\paragraph{No reflection-fixed roots.}
For $k_F=0$, all $M=n=2m$ rapidities form reflection pairs
$\{\pm\lambda_1,\ldots,\pm\lambda_m\}$. Taking the squared modulus
of the corresponding overlap formula and using Eq.~\eqref{ev:tr:qz},
we obtain
\begin{equation}\label{ev:tr:comparison-paired}
 |\langle\bar u_{\rm fin}|B\rangle|^2
 =\left|\frac{\det G_{\rm QZ}^+}{\det G_{\rm QZ}^-}\right|
 \prod_{j=1}^{m}|y_l(\alpha,\beta,\lambda_j)|
 =\left|\frac{\det G_{\rm tr}^+}{\det G_{\rm tr}^-}\right|
 \prod_{j=1}^{m}\frac{|D_b(z_j)|^2}{|U_{\rm tr}(2z_j)|}
 =\left|\lim_{T\to\infty}W_B\right|,
\end{equation}
in agreement with Eq.~\eqref{ev:pairwt}.

\paragraph{One reflection-fixed root.}
For $k_F=1$, the $M=n=2m+1$ rapidities consist of $m$ reflection
pairs and one fixed root $\lambda_0=i\pi f_\mu$. In terms of the
Bell coefficients, the additional boundary factor satisfies
$|2\sinh(\alpha+\lambda_0)\cosh(\beta-\lambda_0)|^2
=2|\beta_\mu|^2\sin^2\pi(h-f_\mu)$.
Combining this identity with the determinant normalization~\eqref{ev:tr:jac},
we find
\begin{equation}\label{ev:tr:comparison-single}
\begin{aligned}
 |\langle\bar u_{\rm fin}|B\rangle|^2
 ={}&\frac{|2\sinh(\alpha+\lambda_0)\cosh(\beta-\lambda_0)|^2}
 {|\sinh\gamma|}
 \frac{|\det\bar G_{\rm QZ}^+|^2}{|\det G_{\rm QZ}|}\\
 &\times\prod_{j=1}^{m}|y_l(\alpha,\beta,\lambda_j)|\\[5pt]
 ={}&\frac{|\beta_\mu|^2\sin^2\pi(h-f_\mu)}{2\pi|\sin(\pi\eta)|}
 \left|\frac{\det G_{\rm tr}^+}{\det G_{\rm tr}^-}\right|
 \prod_{j=1}^{m}\frac{|D_b(z_j)|^2}{|U_{\rm tr}(2z_j)|}\\[5pt]
 ={}&|\mathcal W_{\rm fin}(\bar u_{\rm fin};b)|
 =\left|\lim_{T\to\infty}W_B\right|,
\end{aligned}
\end{equation}
where $\mathcal W_{\rm fin}$ is given by Eq.~\eqref{ev:finwt} with $r=m$.

\paragraph{Three reflection-fixed roots.}
For $k_F=3$, the two diverging roots leave $M=n-2$ finite roots
consisting of $m-1$ reflection pairs and one fixed root $f_\mu$.
Assuming that the limiting doublet remains isolated, the spin-reversal
eigenvalue $\chi_x$ selects the normalized combination
$\ket{\psi_{\rm XXZ}}=(\ket{\bar u_{\rm fin}}+\chi_x U_x\ket{\bar u_{\rm fin}})/\sqrt2$.

Since $n-M=2$, the first boundary amplitude acquires the additional
factor $e^{(n-M)\theta}=b_{00}^2$. The second amplitude follows by
applying $U_x$ to the boundary state, which interchanges
$b_{00}\leftrightarrow b_{11}$ and $b_{01}\leftrightarrow b_{10}$.
Under this transformation, $D_b(z)$ remains invariant, while
$\beta_\mu\mapsto-\chi_x\beta_\mu$. The two amplitudes therefore
combine into the factor $(b_{00}^2-b_{11}^2)/\sqrt2$. Using the same
finite-root contribution as above with $r=m-1$, we obtain
\begin{equation}\label{ev:tr:comparison-triple}
 |\langle\psi_{\rm XXZ}|B\rangle|^2
 =\frac{|b_{00}^2-b_{11}^2|^2}{2}
 |\mathcal W_{\rm fin}(\bar u_{\rm fin};b)|
 =\left|\lim_{T\to\infty}W_B\right|,
\end{equation}
in agreement with Eq.~\eqref{ev:trlim}.

Thus, for all three regular root configurations, the trigonometric
limit of the $XYZ$ overlap reproduces the physical squared overlap
of the periodic $XXZ$ chain. The isolation assumption enters only in
identifying the limiting eigenstate for $k_F=3$, while the determinant
limit holds independently of this assumption. Homogeneity and continuity
extend the comparison to arbitrary two-site boundary states. For a
normalized boundary ket, the physical squared overlap is
$|W_B|/(b^\dagger b)^n$.

%======================================================================
\section{Periodic \texorpdfstring{$XXZ$}{XXZ} limit of the odd \texorpdfstring{$XYZ$}{XYZ} chain}\label{app:odd-xyz}\label{app:odd-xxz-limit}

We show that the trigonometric limit of the odd-chain $XYZ$ overlap
formula~\eqref{od:result} reproduces the physical squared overlaps of
the periodic $XXZ$ chain for both spin parities. The restoration of
$U(1)$ symmetry determines the dependence on the boundary parameter,
while the limiting Baxter functions allow us to evaluate the prefactor
and the determinant ratio separately.

\subsection{Magnetization and spin parity}\label{app:odd-magnetization-parity}

We set $\tau=iT$ and let $\eps=e^{-\pi T}\to0$ at fixed real
$\eta\notin\mathbb Z$. In this limit, the normalized local operator
$L(u)/\theta_1(\eta)$ reduces to the six-vertex matrix $R_{\rm XXZ}(u)$
with weights~\eqref{ev:tr:weights}. The one-site boundary states
remain unchanged.

Assume that the doublet remains isolated in the limit, with a simple
eigenvalue in each spin-parity sector. Since the periodic $XXZ$ transfer
matrix conserves the magnon number $M$, each limiting eigenstate has
a definite magnetization and spin parity $(-1)^M$. The global spin
reversal $U_x$ interchanges the two members of the doublet, whose
complementary magnon numbers are therefore
\begin{equation}\label{od:xxz:counts}
 M_+=2d,\qquad M_-=N-2d,\qquad 0\le d\le m .
\end{equation}

Let $\ket{D_j}$ denote the normalized equal superposition of all spin
configurations with $j$ down spins. Expanding the boundary state
according to the magnon number gives
\begin{equation}\label{od:xxz:boundary-expansion}
 \ket{B(a)}=\sum_{j=0}^N a^j\sqrt{\binom Nj}\,\ket{D_j}.
\end{equation}
For the limiting eigenstate $\ket{\Lambda,M_\chi}$, only the term
with $j=M_\chi$ contributes to the overlap. Choosing the real unit
eigenstates continuously and using $U_x\ket{D_j}=\ket{D_{N-j}}$,
we obtain a common real coefficient $A_\Lambda$ for both parities,
\begin{equation}\label{od:xxz:limiting-amplitude}
 \lim_{T\to\infty}\langle\Lambda,\chi|B(a)\rangle
 =a^{M_\chi}A_\Lambda,\qquad
 A_\Lambda=\sqrt{\binom{N}{M_\chi}}\,
 \langle\Lambda,M_\chi|D_{M_\chi}\rangle .
\end{equation}
By the transpose convention in Eq.~\eqref{eq:xyz-odd-boundary}, the
dual amplitude carries the same power of $a$. Writing
$\mathcal D_M=\binom NM\langle\Lambda,M|D_M\rangle^2$ for the squared
coefficient in the $M$-magnon sector, we find
\begin{equation}\label{od:xxz:weight}
 \lim_{T\to\infty} W_{\Lambda,\chi}(a)=a^{2M_\chi}\mathcal D_{M_\chi},
 \qquad \mathcal D_{M_+}=\mathcal D_{M_-}=A_\Lambda^2 .
\end{equation}

\paragraph{Comparison with the periodic $XXZ$ overlaps.}
At $a=1$, the squared modulus of either boundary amplitude reduces to
$A_\Lambda^2$, allowing us to identify this coefficient directly from
the periodic $XXZ$ overlap formulas in~\cite{qianzhang}, independently
of their overall sign.

In the corresponding conventions, the spectral parameter and anisotropy
are $i\pi u$ and $\gamma=i\pi\eta$, respectively. For a regular
selected eigenstate, the rapidities consist of $r$ reflection pairs
$\{\pm z_j\}_{j=1}^{r}$ and, for odd $M$, an additional fixed root
$z_0=i\pi/2$. With the boundary-dependent factor
$y(z)=\tanh^2 z\,\tanh(z+\gamma/2)\tanh(z-\gamma/2)$, the two
magnetization sectors give
\begin{align}
 \mathcal D_{2r}
 &=\left|\frac{\det G^+}{\det G^-}\right|
    \prod_{j=1}^{r}|y(z_j)|, \label{od:xxz:even}\\
 \mathcal D_{2r+1}
 &=\frac{4|\cosh(\gamma/2)|^2}{|\sinh\gamma|}
   \frac{|\det\bar G^+|^2}{|\det G|}
   \prod_{j=1}^{r}|y(z_j)| . \label{od:xxz:odd}
\end{align}
Here $G$ denotes the full $XXZ$ Gaudin matrix and $G^\pm$ its parity
blocks for paired rapidities. For odd $M$, we place the fixed root
first and construct $\bar G^+$ by adding each $-z_j$ column to its
partner, retaining the first $r+1$ rows and columns and halving the
first row. Empty products and determinants are understood to equal one.

The one-magnon sector provides a direct check of the relative sign.
Before taking the modulus, the fixed-root contribution to the amplitude
is $-2i\cosh(\gamma/2)/\sqrt{\sinh\gamma}$. Since
$G=-2N\tanh(\gamma/2)$ and $\bar G^+=G/2$, the minus sign arising
from the square of this factor cancels that in the Gaudin matrix,
yielding $\mathcal D_1=[-4\cosh^2(\gamma/2)/\sinh\gamma]\,G/4=N$,
as expected.

\subsection{Limit of the prefactor and determinant ratio}\label{app:odd-prefactor-limit}

We now recover the magnetization-dependent overlap~\eqref{od:xxz:weight}
directly from the two factors in the $XYZ$ overlap formula~\eqref{od:result}.
Writing $P_\Lambda(s)=\sum_{j=0}^m p_j s^j$ and comparing the
coefficients of $a^{2j}$ in the positive-parity amplitude with
Eq.~\eqref{od:xxz:limiting-amplitude}, we obtain
$C_\Lambda P_\Lambda(s)\to A_\Lambda s^d$ for fixed $s$. In particular,
$C_\Lambda p_d\to A_\Lambda$, although the all-up amplitude $C_\Lambda$
vanishes in the limit for $d>0$.

The reference points $s_\star$ and $s_\star^{-1}$, however, depend on
$\eps$ and approach infinity and zero, respectively. The fixed-$s$
limit alone is therefore insufficient to determine the prefactor.
For $A_\Lambda\ne0$ and $\sin[(N-2M_+)\pi h]\ne0$, we shall establish
\begin{equation}\label{od:xxz:prefactor}
 \mathcal F_d
 :=\lim_{\eps\to0}
 \frac{4^m p_d^2}{P_\Lambda(s_\star)P_\Lambda(s_\star^{-1})}
 =\frac{(-4)^m\sin^N(\pi h)}{\sin[(N-2M_+)\pi h]} .
\end{equation}

\paragraph{Trigonometric limit of the Baxter functions.}
Among the four eight-vertex weights, only $d_R=O(\eps)$ changes the
total magnon number on the two legs, by two units. Consequently,
after taking the auxiliary trace, a transfer-matrix element between
the $2k$- and $2j$-magnon sectors is of order $O(\eps^{|j-k|})$.

Choosing a linear combination of transfer matrices that isolates the
selected eigenvalue in its parity sector at $\eps=0$, we obtain the
same bound for the corresponding spectral projector. Indeed, the
unperturbed resolvent preserves the magnon number, while the orders
in $\eps$ add along successive transitions in the resolvent expansion.
Projecting the limiting $2d$-magnon eigenstate and normalizing therefore
gives $C_\Lambda p_j=O(\eps^{|j-d|})$, with coefficients analytic near
$\eps=0$.

Using the asymptotic behavior $\vartheta_2(u)\sim2\sqrt{\eps}\cos(\pi u)$
for generic $u$ and $\vartheta_3(u)\to1$ in the two elliptic Baxter
functions, we introduce their trigonometric limits
\begin{equation}\label{od:xxz:baxter}
 Q_+(u)=\lim_{\eps\to0}
 \frac{\widehat Q_\Lambda(u)}{A_\Lambda(2\sqrt{\eps})^{M_+}},
 \qquad
 Q_-(u)=\lim_{\eps\to0}
 \frac{Q_\Lambda(u)}{A_\Lambda(2\sqrt{\eps})^{M_-}}.
\end{equation}
The coefficient bound derived above eliminates the terms with $j>d$
in $Q_+(u)$ and those with $j<d$ in $Q_-(u)$, while the term $j=d$
fixes both leading coefficients to unity. Thus $Q_\pm(u)$ are monic
polynomials in $\cos(\pi u)$ of degrees $M_\pm$, respectively.
In particular, $Q_+(u)$ is even and $Q_-(u)$ is odd in this variable.

\paragraph{Wronskian and determinant ratio.}
After division by $\theta_1(\eta)^N$, both Baxter equations reduce
to the same trigonometric $TQ$ equation. Eliminating their common
transfer-matrix eigenvalue, we find that the discrete Wronskian
\begin{equation}\label{od:xxz:wronskian}
 W(u)=Q_+(u+h)Q_-(u-h)-Q_+(u-h)Q_-(u+h)
\end{equation}
satisfies $\sin^N(\pi(u-h))W(u+h)=\sin^N(\pi(u+h))W(u-h)$.
Consequently, $W(u)/\sin^N(\pi u)$ has period $\eta$. Its only
possible poles are at integers, which are mapped to nonintegers
under translation by $\eta$, so the quotient is entire. Moreover,
it is one-periodic and bounded as $|\operatorname{Im}u|\to\infty$
since $M_++M_-=N$. The quotient is therefore constant, and comparing
the coefficients of $e^{i\pi Nu}$ fixes its sign and normalization,
\begin{equation}\label{od:xxz:constant}
 W(u)=2(-1)^m\sin[(N-2M_+)\pi h]\,\sin^N(\pi u).
\end{equation}

At the reference point $u_\star=1/2+h$, the opposite parities of the
two polynomials in $\cos(\pi u)$ imply
$Q_+(u_\star)Q_-(u_\star)=-W(1/2)/2$. On the other hand, evaluating
Eq.~\eqref{od:xxz:baxter} at the same point and using
$C_\Lambda p_d\to A_\Lambda$, we obtain
\begin{equation}\label{od:xxz:special-product}
 Q_+(u_\star)Q_-(u_\star)=
 \bigl(-\sin(\pi h)\bigr)^N\lim_{\eps\to0}
 \frac{P_\Lambda(s_\star)P_\Lambda(s_\star^{-1})}{p_d^2}.
\end{equation}
Since $N$ is odd, the minus sign in $-W(1/2)/2$ cancels that from
$\cos^N(\pi u_\star)$, yielding the prefactor $\mathcal F_d$ in
Eq.~\eqref{od:xxz:prefactor}. Multiplying the normalization
formula~\eqref{od:reference-scale} by $p_d^2$ and taking the
trigonometric limit then gives
\begin{equation}\label{od:xxz:ratio}
 \lim_{T\to\infty}\frac{\det K_\Lambda}{\det J_\Lambda}
 =\frac{A_\Lambda^2}{\mathcal F_d}.
\end{equation}

\paragraph{Comparison of the boundary overlaps.}
The prefactor and the limiting determinant ratio carry the same sign,
so their product reduces to $A_\Lambda^2$. Substituting
$P_\Lambda(s)/p_d\to s^d$ into the two parity sectors of
Eq.~\eqref{od:result}, we recover
\begin{equation}\label{od:xxz:algebraic-limit}
 \lim_{T\to\infty} W_{\Lambda,\chi}(a)
 =a^{2M_\chi}\mathcal F_d
 \lim_{T\to\infty}\frac{\det K_\Lambda}{\det J_\Lambda}
 =a^{2M_\chi}\mathcal D_{M_\chi}.
\end{equation}
For complex $a$, the algebraic overlap retains the phase of
$a^{2M_\chi}$. The physical squared overlap is
\begin{equation}\label{od:xxz:physical-limit}
 \lim_{T\to\infty}\bigl|W_{\Lambda,\chi}(a)\bigr|
 =\bigl|\langle\Lambda,M_\chi|B(a)\rangle\bigr|^2
 =|a|^{2M_\chi}\mathcal D_{M_\chi}.
\end{equation}

With $\mathcal D_{M_+}$ and $\mathcal D_{M_-}$ given by
Eqs.~\eqref{od:xxz:even} and~\eqref{od:xxz:odd}, respectively,
the trigonometric limit of the odd $XYZ$ overlap formula thus
reproduces the physical squared overlaps of the periodic $XXZ$
chain for both spin parities. For a normalized boundary ket,
the corresponding squared overlap is divided by $(1+|a|^2)^N$.
Singular or degenerate limits require separate analysis.

%======================================================================

\end{document}